\documentclass[11pt,a4paper]{article}
\usepackage[T1]{fontenc}
\usepackage[utf8]{inputenc}
\usepackage{lmodern}
\usepackage[margin=27mm]{geometry}
\usepackage{amsmath,amssymb,mathtools,bm}
\usepackage{slashed}
\usepackage{microtype}
\usepackage{graphicx}
\usepackage{tikz}
\usepackage{pgfplots}
\pgfplotsset{compat=1.18}
\usepackage[numbers,sort&compress]{natbib}
\usepackage[hidelinks]{hyperref}
\providecommand{\doi}[1]{doi:\ \href{https://doi.org/#1}{\nolinkurl{#1}}}
\usepackage[capitalize,noabbrev]{cleveref}
\hypersetup{pdftitle={QED Corrections to Photon Polarisation in Kerr Scattering},
 pdfauthor={Claudio Coriano and Leonardo Torcellini},
 pdfsubject={Spin-odd massive TJJ observables, source matching and Kerr exterior limits}}
\allowdisplaybreaks[1]
\newcommand{\dd}{\mathrm d}

\newcommand{\Ord}{\mathcal O}
\newcommand{\M}{\mathcal M}
\newcommand{\Pol}{\mathcal P}
\newcommand{\id}{\mathbb{I}_2}
\newcommand{\ve}[1]{\boldsymbol{#1}}
\newcommand{\ep}{\epsilon}
\newcommand{\MSbar}{\overline{\mathrm{MS}}}

\usetikzlibrary{decorations.pathmorphing,decorations.markings,arrows.meta,patterns.meta}
\tikzset{
  qedphoton/.style={decorate,decoration={snake,amplitude=.7pt,segment length=4pt},line width=.5pt},
  qedgraviton/.style={decorate,decoration={snake,amplitude=.9pt,segment length=4.5pt},double=white,double distance=.8pt,line width=.4pt},
  qedfermion/.style={line width=.6pt,postaction={decorate},decoration={markings,mark=at position .55 with {\arrow{Stealth}}}},
  qedheavy/.style={line width=1pt,postaction={decorate},decoration={markings,mark=at position .55 with {\arrow{Stealth}}}},
  qeddot/.style={circle,fill=black,inner sep=1.4pt}
}

\newcommand{\TJJTrianglePanel}[4]{%
\begin{tikzpicture}[scale=0.78,font=\scriptsize,baseline=(current bounding box.south)]
 \coordinate (H) at (-.7,0);\coordinate (U) at (.65,.75);\coordinate (D) at (.65,-.75);
 \draw[qedfermion] (H)--(D) node[midway,below left] {$#4$};
 \draw[qedfermion] (D)--(U) node[midway,right] {$l$};
 \draw[qedfermion] (U)--(H) node[midway,above left] {$#3$};
 \draw[qedgraviton] (H)--(-1.75,0) node[left] {$k$};
 \draw[qedphoton] (1.65,1.25)--(U) node[pos=0,above] {$#1$};
 \draw[qedphoton] (1.65,-1.25)--(D) node[pos=0,below] {$#2$};
 \node[qeddot] at (H) {};\node[qeddot] at (U) {};\node[qeddot] at (D) {};
 \node[above] at (-1.4,.12) {$\mu\nu$};
\end{tikzpicture}%
}
\newcommand{\TJJBubblePanel}[3]{%
\begin{tikzpicture}[scale=0.78,font=\scriptsize,baseline=(current bounding box.south)]
 \coordinate (H) at (-.6,0);\coordinate (R) at (.7,0);
 \draw[qedfermion] (R)..controls(.7,.95) and (-.6,.95)..(H);
 \draw[qedfermion] (H)..controls(-.6,-.95) and (.7,-.95)..(R);
 \node[above] at (.05,.72) {$l$};\node[below] at (.05,-.72) {$#3$};
 \draw[qedgraviton] (H)--(-1.7,.9) node[above] {$k;\mu\nu$};
 \draw[qedphoton] (-1.7,-.9)--(H) node[pos=0,below] {$#1$};
 \draw[qedphoton] (1.7,0)--(R) node[pos=0,right] {$#2$};
 \node[qeddot] at (H) {};\node[qeddot] at (R) {};
 \path (-1.85,-1.25) rectangle (1.9,1.25);
\end{tikzpicture}%
}

\newcommand{\TJJLoopDiagrams}{%
\begin{figure}[t]
\centering
\begin{minipage}[b]{.40\linewidth}\centering
\TJJTrianglePanel{p,\alpha}{\bar p,\beta}{l+p}{l-\bar p}
\par\footnotesize (a) Direct triangle
\end{minipage}\hspace{.05\linewidth}
\begin{minipage}[b]{.40\linewidth}\centering
\TJJTrianglePanel{\bar p,\beta}{p,\alpha}{l+\bar p}{l-p}
\par\footnotesize (b) Exchanged triangle
\end{minipage}
\par\vspace{8pt}
\begin{minipage}[b]{.30\linewidth}\centering
\TJJBubblePanel{p,\alpha}{\bar p,\beta}{l-\bar p}
\par\footnotesize (c) Direct bubble
\end{minipage}\hfill
\begin{minipage}[b]{.30\linewidth}\centering
\TJJBubblePanel{\bar p,\beta}{p,\alpha}{l-p}
\par\footnotesize (d) Exchanged bubble
\end{minipage}\hfill
\begin{minipage}[b]{.30\linewidth}\centering
\begin{tikzpicture}[scale=0.78,font=\scriptsize,baseline=(current bounding box.south)]
 \draw[qedgraviton] (0,0)--(-1.4,0) node[left] {$k;\mu\nu$};
 \draw[qedphoton] (1.2,.8)--(0,0) node[pos=0,above] {$p,\alpha$};
 \draw[qedphoton] (1.2,-.8)--(0,0) node[pos=0,below] {$\bar p,\beta$};
 \draw[line width=.6pt] (0,0) circle(.1);
 \draw[line width=.6pt] (-.07,-.07)--(.07,.07) (-.07,.07)--(.07,-.07);
 \node[above] at (0,.4) {$\delta Z_3$};
 \path (-1.85,-1.25) rectangle (1.85,1.25);
\end{tikzpicture}\par\footnotesize (e) Maxwell counterterm
\end{minipage}
\caption{Complete charged-fermion correction to the graviton--photon--photon vertex. Straight arrows denote fermions, single wavy lines photons and double wavy lines the graviton. The photon momenta $p,\bar p$ enter and $k=p+\bar p$ leaves the insertion. Panels (a)--(d) show both triangles and both mixed contact bubbles explicitly; they combine with the counterterm (e) in \cref{eq:TJJ_graph_sum}. The mixed vertices are fixed by the same action as the triangle stress vertices.}
\label{fig:TJJ_diagrams}
\end{figure}%
}

\newcommand{\KerrExchangeDiagram}{%
\begin{figure}[t]
\centering
\begin{tikzpicture}[font=\small]
 \coordinate (S) at (0,1);\coordinate (V) at (0,-1);
 \draw[qedheavy] (-2.5,1)--(S) node[pos=0,above] {$p_1$};
 \draw[qedheavy] (S)--(2.5,1) node[pos=1,above] {$p_3$};
 \node[above] at (0,1.18) {$\displaystyle -i\frac{\kappa}{2}\mathcal S^{\mu\nu}$};
 \draw[qedgraviton] (V)--(S);
 \node[qeddot,inner sep=2.4pt] at (S) {};
 \draw[-{Stealth},thin] (.32,-.35)--(.32,.35) node[midway,right] {$q$};
 \node[left] at (-.2,0) {$\displaystyle\frac{iP}{t+i0}$};
 \draw[qedphoton] (-2.5,-1)--(V) node[pos=0,below] {$p_2,\lambda$};
 \draw[qedphoton] (V)--(2.5,-1) node[pos=1,below] {$p_4,\lambda'$};
 \fill[white] (V) circle(.2);
 \draw[line width=.6pt,pattern={Lines[angle=45,distance=2.2pt,line width=.45pt]}] (V) circle(.2);
 \node[below] at (0,-1.22) {$\displaystyle -i\frac{\kappa}{2}(t_{13}+\Gamma_R)$};
\end{tikzpicture}
\caption{One-graviton exchange between the conserved rotating-source matrix element and the photon vertex. The source transfers $q=p_3-p_1=p_2-p_4$; at the lower vertex the incoming photon momenta are $p=p_2$ and $\bar p=-p_4$. The hatched insertion denotes the tree Maxwell tensor plus the renormalised diagrams of \cref{fig:TJJ_diagrams}. Setting $\Gamma_R=0$ gives the Born amplitude. The source line represents an effective heavy state with mass and spin. Graph positions are schematic; the physical momentum directions are specified in \cref{fig:geometry}.}
\label{fig:Kerr_exchange}
\end{figure}%
}

\title{\bfseries\boldmath QED Corrections to Photon Polarisation\\in Kerr Scattering}
\author{Claudio Corian\`o$^{1,2}$ and Leonardo Torcellini$^1$\\[5pt]
\small $^1$Dipartimento di Matematica e Fisica, Universit\`a del Salento\\
\small and INFN, Sezione di Lecce, Via Arnesano, 73100 Lecce, Italy\\
\small $^2$CNR--Nanotec, Lecce, Italy}
\date{}

\begin{document}
\maketitle
\begin{abstract}
We compute the charged-fermion one-loop contribution to coherent elastic photon scattering from a specified point-monopole and spin-dipole source, at one graviton exchange and leading recoil. Interference between helicity-preserving and helicity-flip amplitudes gives a spin-odd circular-response coefficient proportional to the difference between the mass-density and spin-current flip responses. With independent source-stress contacts set to zero, this coefficient vanishes in the one-loop massless and heavy-fermion limits. Its higher-order gravitational and electromagnetic uncertainties are estimated by power counting, without a calculated error bound. At fixed impact parameter, a positive spectral representation connects the short-distance conformal splitting to the inverse-mass tidal phase, independently checked from curvature. Through quadratic spin, matching the Kerr tree amplitude fixes a leading mixing kernel whose conformal exterior correction depends on tree contact data. The corresponding massive correction persists through the mass transition and is threshold suppressed at large mass-distance product. Tree-invisible stresses preserve this leading eikonal kernel but can affect finite-angle coefficients. The calculation identifies radiative mechanisms and matching requirements for a coherent response; it does not supply an astrophysical polarimetry prediction.
\end{abstract}

\noindent\textbf{Keywords:} rotating sources; Kerr black holes; photon polarisation; massive QED; conformal poles; eikonal scattering.

\newpage
\section{Introduction}\label{sec:intro}

Photon scattering from a rotating source has a well-defined classical baseline. The Kerr geometry and its mass and current multipoles fix the exterior field \cite{Kerr1963,Hansen1974,Thorne1980}, while the separated electromagnetic perturbation equation provides a wave description \cite{Teukolsky1972,Teukolsky1973}. Rotation already distinguishes the two incident photon helicities at tree level: this effect is present in the Born treatment of rotating matter \cite{Guadagnini2002,Barbieri2005} and in black-hole wave scattering \cite{Mashhoon1973,Dolan2008,Leite2019}. Long-range spin interactions have also been studied in massive-particle gravitational amplitudes \cite{HolsteinRoss2008}. A radiative calculation must establish what is added to the classical photon response before assigning a polarisation asymmetry to the charged-matter loop.

The required photon vertex is also an established ingredient. QED corrects the photon stress tensor through both a Maxwell structure and independent helicity-flip structures \cite{Berends1976,Milton1977}. In the massless theory these include the anomaly pole and traceless pole terms \cite{Giannotti2009,Armillis2010}; the trace identity alone does not determine the full amplitude. Earlier semiclassical studies applied the corrected vertex to photon scattering and lensing in spherical backgrounds \cite{Coriano2015,CorianoLensing2015}. For a massive charged field its low-transfer limit is the local curvature--photon action \cite{Drummond1980,Shore2002}, including propagation on a rotating background \cite{DanielsShore1996}. These results supply the starting point and the normalisations of the present calculation.

Our purpose is to determine what the charged-matter loop adds to the \emph{coherent polarisation response of a specified rotating source}. We retain the full two-by-two photon amplitude before forming intensities. The finite-angle result in \cref{eq:spin_odd_stokes} comes from interference of the tree helicity-preserving amplitude with the loop helicity-flip amplitude: placing the spin current in either factor leaves the difference between the mass-density and spin-current responses, $r_{\rm M}-r_{\rm J}$. It is a theoretical response coefficient, conditional on the coherent elastic photon channel. For normal spin the tree circular response vanishes, while the massive one-loop coefficient is nonzero for coherent linear incidence. It cancels for the one-loop massless Dirac vertex and decouples for a heavy fermion, selecting transfers near the charged-particle mass. These statements use the minimal source in \cref{eq:heavy_source}; the finite-angle coefficient can change if independent source contact data are admitted.

The loop form factors and their nonrotating applications are established results \cite{Armillis2010,Coriano2015}, and the stress-index projection is an organisation of the same vertex \cite{CorianoAnomaly2026}. The new finite-angle calculation combines them with the source spin current before taking intensities. The action-derived tidal limit is a normalisation check, while the source-contact comparison identifies information needed to continue the tree-matched rotating amplitude through the matter loop. Independent spectral and tensor contractions test the massive coefficient, without supplying higher-loop or higher-exchange corrections.

The comparison with tree level is made throughout, at the amplitude level and with the same photon bases. For spin in the scattering plane, tree scattering already produces circular polarisation; \cref{eq:V} gives its radiative change. The normalised ratio removes the common diagonal correction, while an absolute massless cross section still needs an external-photon infrared prescription. These distinctions matter physically: the presence of a loop amplitude does not by itself identify an infrared-finite observable, and an unpolarised cross section does not retain all of the interference information. The vertex construction, its renormalisation and its trace relation are kept explicit for this reason \cite{CorianoMaglio2018,CorianoAnomaly2026}.

At fixed impact parameter, the same amplitude answers a different question: how the vacuum changes the relative phase of photon polarisations along a ray. We obtain the full mass dependence through a positive spectral representation and recover the local inverse-mass tidal phase independently from curvature. Dispersive photon self-stress methods \cite{Bellazzini2022} and covariant anomaly-induced or nonlocal actions \cite{Riegert1984,DonoghueAnomaly2015,DonoghueNonlocal2015} provide complementary descriptions of this physics. Here the rotating-source calculation shows how the common tree displacement acts on the massive polarisation matrix, and where that simple translation ceases to be sufficient. It also makes the physical scale transparent: the conformal splitting is a short-distance asymptote, while the massive exterior response is tidally suppressed. Frequency-dependent propagation outside the local regime requires the full nonlocal operator \cite{Hollowood2008}.

Beyond the spin dipole, the main issue is the source information needed by the loop. Amplitude descriptions relate Kerr multipoles to spin exponentiation and the complex-shift construction \cite{Vines2018,Guevara2019,ArkaniHamed2020,Chung2019,Bautista2023}, while conserved distributional sources give another representation of the same exterior moments \cite{Bianchi2025,Israel1970,Balasin1994}. Minimal-coupling constructions also recover the classical Kerr--Newman stress tensor \cite{Chung2020}; that classical electromagnetic self-stress is distinct from the charged-fermion vacuum vertex considered here. These descriptions need not agree on finite-angle contact terms. We compare a harmonic representative with a pressureless disk and match the known on-axis Kerr tree amplitude before inserting the matter loop. A local tree contact difference becomes an exterior quadratic-spin $1/b^2$ mixing correction in the massless one-loop sector. Its massive continuation remains nonlocal through the mass transition and becomes threshold suppressed at large $mb$, leaving the common inverse-mass tidal tail. This is a distinction between the conformal and massive domains, even when the classical exterior multipoles coincide. Conversely, conserved stresses invisible to the matched forward tree amplitude drop out of the leading mixing kernel. This identifies which matching information the leading loop needs and which residual freedom affects only finite-angle or subleading terms. It complements the use of wave matching to constrain contact and horizon response in amplitude constructions \cite{Bautista2023II,Saketh2022}.

Keeping the polarisation operator also resolves the interpretation of the first wavelength corrections. The subleading scalar and mixing entries depend on the chosen flux and momentum representation. The leading spin-linear helicity coefficient instead survives geometrically matched changes of photon frame; with specified endpoint axes it contributes a central-ray rotation. A finite-width beam still requires the packet and its polarisation connection. This separates the charged-matter effect from classical gravitational polarisation transport and spin optics \cite{Chen2022,Frolov2011,Oancea2020}, and relates it to the phase and delay questions studied for curvature--photon couplings \cite{AccettulliHuber2020,Camanho2016,Goon2017}.

The scope is one graviton exchange, one charged-fermion loop and leading source recoil. Quantum gravitational corrections to light bending \cite{Bjerrum2015} and higher gravitational exchanges in the eikonal generator \cite{Akhoury2021} are separate contributions. For a black hole, $a\le GM$ also ties a fixed-spin multipole expansion to the weak-field expansion: a quadratic-spin one-exchange term is not a complete prediction at the corresponding order in $GM/b$. Our classical wave and geodesic checks test the tree and propagation limits, not the normal-spin loop coefficient. The estimates in \cref{sec:parameter_domains} expose the uncomputed higher-order terms and the severe counting and environmental obstacles to observing this coefficient. No quantum horizon response or astrophysical emission model is supplied.

Section~\ref{sec:action} fixes the action and vertices. Sections~\ref{sec:tree} and~\ref{sec:loop} establish the finite-angle tree comparison and coherent polarisation observables, and \cref{sec:eikonal} gives their leading fixed-impact-parameter transform. Section~\ref{sec:massive} retains the fermion mass and matches the tidal limit. Sections~\ref{sec:extensions_spin} and~\ref{sec:bhpt} then address source matching, subleading wavelength terms and the independent classical checks. The dimensionless expansion parameters and quantities held fixed are stated where each approximation is introduced.

\section{QED action and gravitational vertices}\label{sec:action}

The photon vertex is most conveniently defined by varying the same covariant action that fixes its contact terms and counterterms. This avoids assigning independent normalisations to the Maxwell vertex, the fermion triangle and the mixed graviton--photon--fermion interaction. We retain a fermion mass $m$ in the construction and take the conformal limit only after imposing the Ward identities. The perturbative organisation follows the $TJJ$ analyses of Refs.~\cite{Armillis2010,CorianoAnomaly2026}, with all rules below expressed in our $+---$ signature and the interaction convention $-\kappa h_{\mu\nu}T^{\mu\nu}/2$.

\subsection{Covariant action and its linear expansion}

For one Dirac fermion the action is
\begin{align}
 S&=S_{\rm EH}+S_{\rm QED}+S_{\rm gf}+S_{\rm ct}+S_{\rm K},\nonumber\\
 S_{\rm EH}&=-\frac{2}{\kappa^2}\int\dd^4x\,\sqrt{-g}\,R,\nonumber\\
 S_{\rm QED}&=\int\dd^4x\,\sqrt{-g}\left[
   -\frac14g^{\mu\rho}g^{\nu\sigma}F_{\mu\nu}F_{\rho\sigma}
   +\frac{i}{2}\bar\psi e_a{}^\mu\gamma^a
                    \overleftrightarrow{\mathcal D}_\mu\psi
   -m\bar\psi\psi\right].
 \label{eq:covariant_action}
\end{align}
Here $\kappa^2=32\pi G$ and $S_{\rm K}$ denotes the separate heavy-source action, whose conserved matrix element is specified in \cref{sec:source,sec:quadrupole}. The spinor derivative is
\begin{equation}
 \mathcal D_\mu\psi
  =\left(\partial_\mu+\frac14\omega_{\mu ab}\gamma^{ab}
                            +ieA_\mu\right)\psi,
 \qquad \gamma^{ab}=\frac12[\gamma^a,\gamma^b],
 \label{eq:spinor_derivative}
\end{equation}
with the opposite connection and charge on $\bar\psi$. The curvature convention in \cref{eq:covariant_action} is
\begin{equation}
 R^\rho{}_{\sigma\mu\nu}
   =\partial_\mu\Gamma^\rho_{\nu\sigma}
      -\partial_\nu\Gamma^\rho_{\mu\sigma}
      +\Gamma^\rho_{\mu\lambda}\Gamma^\lambda_{\nu\sigma}
      -\Gamma^\rho_{\nu\lambda}\Gamma^\lambda_{\mu\sigma}.
\end{equation}
We use a canonically normalised graviton and the symmetric tetrad gauge. The weak-field Taylor expansion is in the dimensionless components $\gamma_{\mu\nu}=\kappa h_{\mu\nu}$. Here $\Ord(\gamma^2)$ denotes terms quadratic in that perturbation, at fixed derivatives and matter fields.
\begin{align}
 g_{\mu\nu}&=\eta_{\mu\nu}+\kappa h_{\mu\nu},\qquad
 g^{\mu\nu}=\eta^{\mu\nu}-\kappa h^{\mu\nu}+\Ord(\gamma^2),\qquad
 \nonumber\\
 \sqrt{-g}&=1+\frac\kappa2h+\Ord(\gamma^2),\qquad
 e_a{}^\mu=\delta_a{}^\mu-\frac\kappa2h_a{}^\mu+\Ord(\gamma^2).
 \label{eq:metric_expansion}
\end{align}
The Hilbert tensor convention is
\begin{equation}
 T_{\mu\nu}=\frac{2}{\sqrt{-g}}\frac{\delta S_{\rm QED}}{\delta g^{\mu\nu}},
 \qquad
 S_{\rm QED}=S_{\rm QED}^{(0)}
       -\frac\kappa2\int\dd^4x\,h_{\mu\nu}T^{\mu\nu}
       +\Ord(\gamma^2).
 \label{eq:Hilbert_definition}
\end{equation}
Variation of the spin connection supplies the Belinfante completion; it cannot be replaced by variation of the determinant alone.

The quadratic Einstein--Hilbert density and the de Donder fixing term are, up to total derivatives,
\begin{align}
 \mathcal L_{\rm FP}
  &=\frac12\partial_\rho h_{\mu\nu}\partial^\rho h^{\mu\nu}
    -\partial_\mu h^{\mu\nu}\partial^\rho h_{\rho\nu}
    +\partial_\mu h^{\mu\nu}\partial_\nu h
    -\frac12\partial_\rho h\partial^\rho h,\nonumber\\
 \mathcal L_{{\rm gf},h}
  &=\left(\partial_\mu h^{\mu\nu}-\frac12\partial^\nu h\right)
    \left(\partial^\rho h_{\rho\nu}-\frac12\partial_\nu h\right).
 \label{eq:FP_action}
\end{align}
Their sum gives the gauge-fixed quadratic density and propagator,
\begin{align}
 \mathcal L_{\rm FP}+\mathcal L_{{\rm gf},h}
   &=\frac12\partial_\rho h_{\mu\nu}\partial^\rho h^{\mu\nu}
      -\frac14\partial_\rho h\partial^\rho h,\nonumber\\
 D_{\mu\nu,\rho\sigma}(k)&=\frac{iP_{\mu\nu,\rho\sigma}}{k^2+i0},
\end{align}
where $P$ is the trace-reversal tensor used below. A covariant photon fixing term may also be included in $S_{\rm gf}$,
\begin{equation}
 S_{{\rm gf},A}=-\frac1{2\xi_{\rm gf}}\int\dd^4x\,\sqrt{-g}\,
                                          (\nabla_\mu A^\mu)^2.
\end{equation}
Here $\xi_{\rm gf}$ is the photon gauge-fixing parameter, distinct from the source-spin phase used below. Its metric variations do not contribute between the transverse on-shell photon states considered here. At the charged-fermion loop order there are no internal photon or graviton propagators in the vertex correction.

\subsection{Stress tensors and elementary vertices}\label{sec:elementary_vertices}

In flat space, variation of \cref{eq:covariant_action} gives
\begin{align}
 T_A^{\mu\nu}
   &=-F^{\mu\rho}F^\nu{}_{\rho}
                         +\frac14\eta^{\mu\nu}F_{\rho\sigma}F^{\rho\sigma},
   \nonumber\\
 T_{\psi,0}^{\mu\nu}
   &=\frac{i}{4}\bar\psi
       (\gamma^\mu\overleftrightarrow\partial^{\nu}
        +\gamma^\nu\overleftrightarrow\partial^{\mu})\psi
       -\eta^{\mu\nu}\left(
          \frac{i}{2}\bar\psi\overleftrightarrow{\slashed\partial}\psi
                                 -m\bar\psi\psi\right),\nonumber\\
 T_{\psi,A}^{\mu\nu}
   &=-\frac e2\bar\psi
       (\gamma^\mu A^\nu+\gamma^\nu A^\mu
                       -2\eta^{\mu\nu}\slashed A)\psi.
 \label{eq:flat_stress_tensors}
\end{align}
The last line follows from both covariant derivatives and the $-\eta^{\mu\nu}\mathcal L_\psi$ term. In particular, the trace term must be kept before the fermions inside a loop are put on shell.

With an incoming fermion momentum $l$ and outgoing momentum $l'$, the rules obtained by multiplying the interaction coefficients by $i$ are
\begin{align}
 V_A^\alpha&=-ie\gamma^\alpha,\nonumber\\
 V_{h\bar\psi\psi}^{\mu\nu}(l',l)
  &=-\frac{i\kappa}{8}\left[
      \gamma^\mu(l'+l)^\nu+\gamma^\nu(l'+l)^\mu
      -2\eta^{\mu\nu}(\slashed l'+\slashed l-2m)\right],\nonumber\\
 V_{hA\bar\psi\psi}^{\mu\nu\alpha}
  &=\frac{i\kappa e}{4}\left[
       \eta^{\mu\alpha}\gamma^\nu+\eta^{\nu\alpha}\gamma^\mu
                              -2\eta^{\mu\nu}\gamma^\alpha\right].
 \label{eq:fermion_rules}
\end{align}
The coefficient of the last trace term is fixed by varying the full Hermitian action. An immediate check is the momentum-shift identity
\begin{equation}
 p_\alpha V_{hA\bar\psi\psi}^{\mu\nu\alpha}
 =-e\left[V_{h\bar\psi\psi}^{\mu\nu}(l'+p,l+p)
                  -V_{h\bar\psi\psi}^{\mu\nu}(l',l)\right].
 \label{eq:mixed_vertex_identity}
\end{equation}
Together with the ordinary fermion Ward identity, this relation fixes the contact diagrams needed to complete the triangle. Equations~\eqref{eq:flat_stress_tensors}--\eqref{eq:mixed_vertex_identity} specify the off-shell rules used here, rather than rules simplified with external-fermion equations of motion.

For photon momenta $p,\bar p$ both incoming, define the transverse two-photon tensor
\begin{equation}
 u^{\alpha\beta}(p,\bar p)
    =(p\cdot\bar p)\eta^{\alpha\beta}-\bar p^\alpha p^\beta.
 \label{eq:u}
\end{equation}
Here $\alpha,\beta$ label the Lorentz indices of the two photon legs. Inserting the two plane-wave field strengths into $T_A^{\mu\nu}$, including the cross term in $F^2$, gives
\begin{align}
  V_{hAA}&=-\frac{i\kappa}{2}\,t_{13},\nonumber\\
  t_{13}^{\mu\nu\alpha\beta}
  &=(p^\mu\bar p^\nu+p^\nu\bar p^\mu)\eta^{\alpha\beta}
    +(p\cdot\bar p)(\eta^{\alpha\nu}\eta^{\beta\mu}
                         +\eta^{\alpha\mu}\eta^{\beta\nu})
    -\eta^{\mu\nu}u^{\alpha\beta}\nonumber\\
  &\quad-(\eta^{\beta\nu}p^\mu+\eta^{\beta\mu}p^\nu)\bar p^\alpha
       -(\eta^{\alpha\nu}\bar p^\mu+\eta^{\alpha\mu}\bar p^\nu)p^\beta.
 \label{eq:maxwell}
\end{align}
The two photon Ward identities hold without imposing $p^2=\bar p^2=0$. The graviton Ward identity becomes homogeneous between on-shell transverse photons. In $d$ dimensions the trace is
\begin{equation}
 \eta_{\mu\nu}t_{13}^{\mu\nu\alpha\beta}
                       =(4-d)u^{\alpha\beta}.
 \label{eq:maxwell_d_trace}
\end{equation}
It vanishes in four dimensions, but its product with the photon counterterm pole has a finite limit. This is the origin of the renormalised trace contribution discussed in \cref{sec:TJJ_construction}.

The spin-independent source rule can likewise be checked by varying the real scalar action
\begin{equation}
 S_\Phi=\frac12\int\dd^4x\,\sqrt{-g}\left(
       g^{\mu\nu}\partial_\mu\Phi\partial_\nu\Phi-M^2\Phi^2\right).
\end{equation}
Its term linear in the graviton gives
\begin{equation}
 V_{h\Phi\Phi}^{\mu\nu}(p_3,p_1)
 =-\frac{i\kappa}{2}\left[
      p_1^\mu p_3^\nu+p_1^\nu p_3^\mu
                 -\eta^{\mu\nu}(p_1\cdot p_3-M^2)\right].
 \label{eq:scalar_rule}
\end{equation}
This fixes the monopole external-state normalisation. The source spin dipole and the Kerr multipoles remain separate conserved-source data; a scalar Lagrangian does not supply them.

\section{Conserved source and tree-level amplitude}\label{sec:tree}

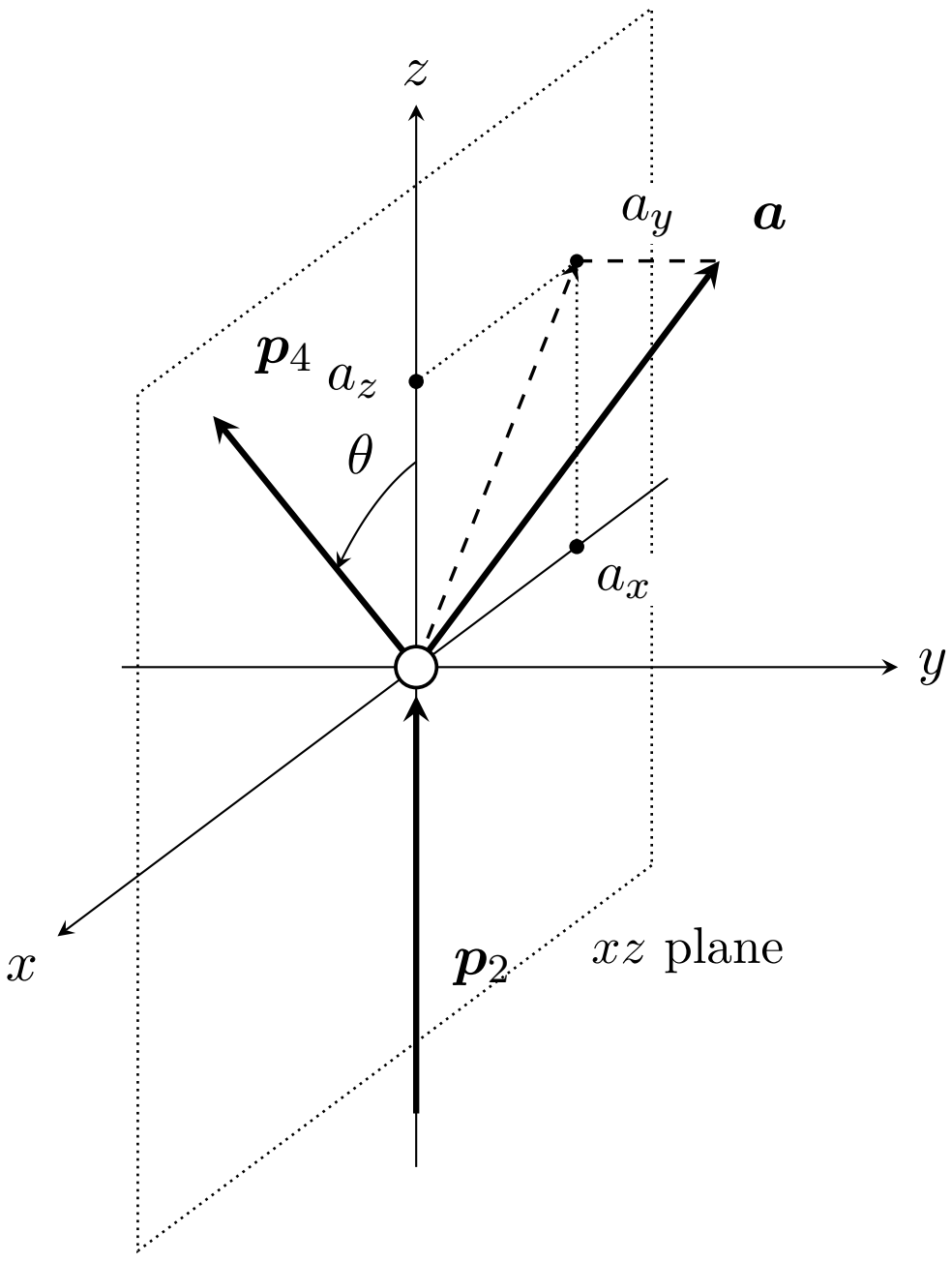
\begin{figure}[t]
\centering
\begin{tikzpicture}[>=stealth,scale=1.22,
 x={(-.6cm,-.45cm)},y={(1cm,0cm)},z={(0cm,1cm)},
 guide/.style={densely dotted,line width=.5pt},
 projection/.style={dashed,line width=.65pt}]
 \def\th{40}
 \def\ax{-1.5}\def\ay{.8}\def\az{1.6}
 \draw[guide] (-2.2,0,-2.1)--(2.6,0,-2.1)--(2.6,0,2.7)--(-2.2,0,2.7)--cycle;
 \node[font=\small,anchor=north west] at (-1.45,0,-2.0) {$xz$ plane};
 \draw[->,thin] (0,0,-2.8)--(0,0,3.15) node[above] {$z$};
 \draw[->,thin] (-2.35,0,0)--(3.35,0,0) node[below left] {$x$};
 \draw[->,thin] (0,-1.65,0)--(0,2.7,0) node[right] {$y$};
 \draw[very thick,->] (0,0,-2.5)--(0,0,-.16) node[pos=.35,right=3pt] {$\ve p_2$};
 \draw[very thick,->] (0,0,0)--({2.95*sin(\th)},0,{2.95*cos(\th)}) node[above right=4pt] {$\ve p_4$};
 \draw[->] plot[domain=0:\th,samples=30,variable=\t] ({1.15*sin(\t)},0,{1.15*cos(\t)});
 \node at ({1.52*sin(\th/2)},0,{1.52*cos(\th/2)}) {$\theta$};
 \draw[projection,->] (0,0,0)--(\ax,0,\az);
 \draw[projection] (\ax,0,\az)--(\ax,\ay,\az) node[midway,above=3pt,fill=white,inner sep=1.5pt] {$a_y$};
 \draw[guide] (\ax,0,\az)--(\ax,0,0) (\ax,0,\az)--(0,0,\az);
 \fill (\ax,0,0) circle(1.2pt) node[below right=2pt,fill=white,inner sep=1.5pt] {$a_x$};
 \fill (0,0,\az) circle(1.2pt) node[left=3pt] {$a_z$};
 \fill (\ax,0,\az) circle(1.1pt);
 \draw[very thick,->] (0,0,0)--(\ax,\ay,\az) node[above right=2pt] {$\ve a$};
 \node[circle,draw,fill=white,line width=.7pt,minimum size=.28cm,inner sep=0pt] at (0,0,0) {};
\end{tikzpicture}
\caption{Fixed-angle momentum geometry in an oblique view of the source rest frame. The incident direction is $+\hat z$ and the outgoing momentum lies in the $xz$ plane. The dashed construction resolves the spin into its projection on this plane and its normal component $a_y$; dotted guides identify $a_x$ and $a_z$. The illustrated spin has $a_x<0$, $a_y>0$, $a_z>0$. Momentum arrows specify directions, not a ray through the source. Figure~\ref{fig:eikonal_plane} uses the same axes, view and spin orientation to show a physical impact parameter.}
\label{fig:geometry}
\end{figure}

We consider $p_1+p_2\to p_3+p_4$, where $p_1,p_3$ are the source momenta and $p_2,p_4$ are the photon momenta. The process is depicted in \cref{fig:Kerr_exchange}, which shows the one-graviton exchange between the source and the photon, while \cref{fig:geometry} shows the scattering geometry in the rest frame of the source. The transfer to the source is
\begin{equation}
 q=p_3-p_1=p_2-p_4,\qquad t=q^2<0.
\end{equation}
We use $\eta_{\mu\nu}=\operatorname{diag}(1,-1,-1,-1)$, $\ep^{0123}=-1$, $\kappa^2=32\pi G$ and $\hbar=c=1$. Thus $\omega$ denotes photon energy as well as angular frequency. Restoring SI units, the spin length is $a=J/(Mc)$ and $a\omega$ denotes $aE/(\hbar c)$.

Sections~\ref{sec:tree} and~\ref{sec:loop} work at fixed finite scattering angle, at one graviton exchange, at leading order in the source recoil and at linear order in the source spin:
\begin{equation}
 GM\omega\ll1,\qquad \omega/M\ll1,\qquad a\omega\ll1.
 \label{eq:finite_angle_regime}
\end{equation}
The electromagnetic expansion is through first order in $\alpha=e^2/(4\pi)\ll1$, retaining the corresponding coherent interference. The first condition in \cref{eq:finite_angle_regime} defines the finite-angle Born domain. The spin enters the source through $\ve a\times\ve q$ with $|\ve q|\le2\omega$, so $a\omega$ controls the multipole expansion; its angular form is discussed in \cref{sec:helicity}. Recoil and source spin are independent for a general rotating body. For a black hole the dimensionless spin satisfies
\begin{equation}
 j=a/(GM)\le1,\qquad a\omega=j\,GM\omega\le GM\omega,
 \label{eq:Kerr_spin}
\end{equation}
so the third condition in \cref{eq:finite_angle_regime} follows from the first.

\KerrExchangeDiagram

\subsection{Source tensor and physical photon vertex}\label{sec:source}

For the monopole and spin dipole, expand in $aQ_t\ll1$, with $Q_t=\sqrt{-t}=2\omega\sin(\theta/2)$ at leading recoil. The bound $aQ_t\le2a\omega$ gives uniform spin control away from the backward zero of the nonrotating amplitude. A convenient covariant completion of the source vertex is
\begin{align}
 T_{\rm K}^{\mu\nu}&=-\frac{i\kappa}{2}\,\mathcal S^{\mu\nu},\label{eq:source_vertex}\\
 \mathcal S^{\mu\nu}
 &=p_1^\mu p_3^\nu+p_1^\nu p_3^\mu
   -\eta^{\mu\nu}(p_1\cdot p_3-M^2)\nonumber\\
 &\quad-\frac{i}{2}\left[
       E^\mu(p_1+p_3)^\nu+E^\nu(p_1+p_3)^\mu\right]+\Ord(M^2(aQ_t)^2),
 \qquad
 E^\mu=\ep^{\mu\alpha\beta\gamma}a_\alpha p_{1\beta}p_{3\gamma}.
 \label{eq:source}
\end{align}
Here $a\cdot p_1=0$ and $a^\mu=(0,\ve a)$ in the initial rest frame. The scalar part fixes the external-state normalisation; the dipole fixes the universal linear-spin coupling at zero transfer. Kerr-specific higher multipoles first enter beyond the spin order retained here. Equation~\eqref{eq:source} supplies the conserved tensor needed for the present calculation.

The on-shell conditions $p_1^2=p_3^2=M^2$ imply
\begin{equation}
 q_\mu\mathcal S^{\mu\nu}=0,\qquad
 \mathcal S^\mu{}_{\mu}=2M^2+t+\Ord(M^2(aQ_t)^2).
 \label{eq:source_identities}
\end{equation}
Indeed, $q\cdot(p_1+p_3)=q\cdot E=(p_1+p_3)\cdot E=0$ and $p_1\cdot p_3=M^2-t/2$. The vanishing trace of the dipole will be important when the anomalous photon vertex is inserted. At leading order in recoil the source becomes
\begin{equation}
 \mathcal S^{\mu\nu}
 =M^2\left(2v^\mu v^\nu+v^\mu w^\nu+w^\mu v^\nu\right),
 \quad v^\mu=(1,\ve0),\quad
 w^\mu=(0,i\ve a\times\ve q),
 \label{eq:heavy_source}
\end{equation}
with corrections suppressed by $\omega/M$ and terms of second order in spin understood. The Fourier current in this convention is imaginary. At fixed finite angle, the omitted translational current is suppressed by $Q_t/M$, the spin-independent kinematic spatial stress by $Q_t^2/M^2$, and the spatial part of the covariant spin dipole by $Q_t/M$ relative to its retained current. These are recoil corrections. Independent intrinsic stresses and finite-size form factors are separate source data and are set to zero in this reference point-source model. For a body of size $L$, neglecting their derivative corrections requires $Q_tL\ll1$ or explicit matching. A Kerr scaling $L\sim GM$ relates this condition to the Born expansion; conservation alone does not impose the reference source convention.

The graviton propagator in de Donder gauge is $iP_{\mu\nu,\rho\sigma}/(t+i0)$, where
\begin{equation}
 P_{\mu\nu,\rho\sigma}
 =\frac12\left(\eta_{\mu\rho}\eta_{\nu\sigma}
             +\eta_{\mu\sigma}\eta_{\nu\rho}
             -\eta_{\mu\nu}\eta_{\rho\sigma}\right).
\end{equation}
The physical photon vertex is the metric variation of the Maxwell tensor derived in \cref{eq:maxwell}. Its four-dimensional trace vanishes between transverse photons, whereas the loop trace must be retained before contracting with the graviton propagator.

Writing the first helicity index for the incoming photon and the second for the outgoing photon, our convention for the invariant tree amplitude is
\begin{equation}
 \M^{\rm tree}_{\lambda\lambda'}
 =-\frac{\kappa^2}{4t}\,
 \mathcal S^{\mu\nu}P_{\mu\nu,\rho\sigma}
 t_{13}^{\rho\sigma\alpha\beta}(p_2,-p_4)
 \ep_\alpha(p_2,\lambda)\ep^*_\beta(p_4,\lambda').
 \label{eq:tree_contraction}
\end{equation}
The Feynman-diagram expression is $i\M$. We define the eikonal from the invariant amplitude $\M$, giving a positive forward tree amplitude and the attractive gravitational phase.

\subsection{Kinematics and helicity response}\label{sec:helicity}

The initial source is at rest, the incident photon travels along $+z$, and the outgoing photon lies in the $xz$ plane, as shown in \cref{fig:geometry}:
\begin{align}
 p_2&=\omega(1,0,0,1), & p_4&=\omega'(1,\sin\theta,0,\cos\theta),\nonumber\\
 p_1&=(M,0,0,0), & p_3&=p_1+p_2-p_4,\nonumber\\
 \omega'&=\frac{\omega}{1+2(\omega/M)\sin^2(\theta/2)}.
 \label{eq:kinematics}
\end{align}
Expanding the recoil in $\omega/M\ll1$ at fixed $\theta$ gives
\begin{equation}
 t=-4\omega\omega'\sin^2\frac\theta2,\qquad
 q^0=\omega-\omega'=\frac{2\omega^2}{M}\sin^2\frac\theta2
       +\Ord(\omega^3/M^2).
\end{equation}
We use the helicity vectors
\begin{equation}
 \ep_\lambda(p_2)=\frac1{\sqrt2}(0,1,i\lambda,0),\qquad
 \ep_\lambda(p_4)=\frac1{\sqrt2}(0,\cos\theta,i\lambda,-\sin\theta),
 \qquad \lambda=\pm1.
 \label{eq:polarisations}
\end{equation}
Their relative phases also specify the coherent superpositions used for linear polarisation; rephasing them requires rephasing the state coefficients.

Introduce the real quantities
\begin{align}
 A(\theta)&=\frac{\kappa^2 M^2}{4}\cot^2\frac\theta2,\nonumber\\
 \delta_h(\theta)&=2\omega\sin^2\frac\theta2
             \left(a_z+a_x\tan\frac\theta2\right), &
 \eta_y(\theta)&=2\omega a_y\tan\frac\theta2.
 \label{eq:Adeta}
\end{align}
Contracting \cref{eq:tree_contraction} gives, at leading order in recoil and linear order in $\ve a$,
\begin{equation}
 \M^{\rm tree}_{\lambda\lambda}=A(1-\lambda \delta_h-i\eta_y),\qquad
 \M^{\rm tree}_{\lambda,-\lambda}=0.
 \label{eq:tree_helicity}
\end{equation}
The term proportional to $a_y$ is a common phase at this order, whereas the components in the scattering plane change the helicity-dependent magnitude. The result agrees with the linear-spin expansion of the photon amplitude in Ref.~\cite{Bautista2023}. The form \eqref{eq:tree_helicity} also avoids attributing higher-spin accuracy to a source whose derivation has retained only its dipole.

For a fixed incident helicity, with the final helicity summed, the lab-frame cross section has the normalisation
\begin{equation}
 \frac{\dd\sigma_\lambda}{\dd\Omega}
 =\frac1{64\pi^2M^2}\left(\frac{\omega'}\omega\right)^2
   \sum_{\lambda'}|\M_{\lambda\lambda'}|^2.
 \label{eq:cross_section}
\end{equation}
Thus the nonrotating tree result is
\begin{equation}
 \frac{\dd\sigma_0}{\dd\Omega}
 =G^2M^2\cot^4\frac\theta2,
 \label{eq:sigma0}
\end{equation}
and the incident-helicity asymmetry is
\begin{equation}
 \Pol\equiv
 \frac{\dd\sigma_+/\dd\Omega-\dd\sigma_-/\dd\Omega}
      {\dd\sigma_+/\dd\Omega+\dd\sigma_-/\dd\Omega}
 =-2\delta_h
 =-4\omega\sin^2\frac\theta2
       \left(a_z+a_x\tan\frac\theta2\right).
 \label{eq:P}
\end{equation}
At tree level this is also the circular polarisation produced from an initially unpolarised beam, because the amplitude is diagonal. Expanding in $\theta\ll1$ at fixed $a\omega$, while retaining only the spin dipole, gives
\begin{equation}
 \Pol=-a_z\omega\theta^2-\frac12a_x\omega\theta^3
       +\Ord(a\omega\theta^4).
\end{equation}
The vectors in \cref{eq:polarisations} have helicity $\lambda$, i.e.\ photon spin projection $\lambda$ along their propagation direction, with plane waves proportional to $e^{-i\omega t}$. Thus a positive source-spin component $a_z$ gives $\Pol<0$ in this convention: the $\lambda=+1$ cross section is smaller. The polarisation-averaged tree cross section has no term linear in $\ve a$.

The relative expansion in \cref{eq:tree_helicity} requires $|\delta_h|,|\eta_y|\ll1$ in addition to $\omega/M\ll1$. For a transverse spin component, the factors $\tan(\theta/2)$ make this expansion nonuniform close to backward scattering, where $A$ vanishes. This is a limitation of expanding relative to the vanishing nonrotating amplitude; increasing the source mass does not remove it. At finite scattering angle the one-exchange result is a Born approximation. Its interpretation as a black-hole wave cross section requires the corresponding weak-coupling or long-wavelength regime, rather than only a small recoil parameter.

\section{Structure of the TJJ vertex and polarisation observables}\label{sec:loop}

We now construct the charged-fermion correction to the photon vertex, with $\alpha=e^2/(4\pi)$, at one loop, $\alpha\ll1$, in the regime \eqref{eq:finite_angle_regime}. The mass $m$ is retained in the graph and Ward-identity construction; the polarisation observables of this section then use its conformal limit $m=0$. The calculation concerns the charged-matter correction at one graviton exchange. Graviton loops, radiative corrections to the source and absorption by the black hole are outside this approximation. The photon vertex uses the all-incoming momentum assignment
\begin{equation}
 p=p_2,\qquad \bar p=-p_4,\qquad k=p+\bar p=q,\qquad
 p^2=\bar p^2=0,\qquad t=k^2.
 \label{eq:TJJ_photon_routing}
\end{equation}
Its photon-index dependence is organised by the transverse two-photon tensor
\begin{align}
 u^{\alpha\beta}(p,\bar p)
       &\equiv(p\cdot\bar p)\eta^{\alpha\beta}
                             -\bar p^\alpha p^\beta,\nonumber\\
 p_\alpha u^{\alpha\beta}&=0,\qquad
 \bar p_\beta u^{\alpha\beta}=0.
 \label{eq:u_TJJ}
\end{align}
The Greek indices $\alpha$ and $\beta$ are the Lorentz indices of the two electromagnetic currents. This tensor is bilinear in the photon momenta and supplies the two-photon matrix element of the field-strength operator in the trace identity.

\subsection{Loop construction, Ward identities and renormalisation}\label{sec:TJJ_construction}

The notation $TJJ$ denotes the metric response of the photon two-point function, including its coincident-point variations. It is not the triangle diagram alone. The fermion effective action is
\begin{equation}
 \mathcal W_f[g,A]
    =-i\operatorname{Tr}\log\!\left(i e_a{}^\mu\gamma^a\mathcal D_\mu-m\right).
\end{equation}
Its term linear in the graviton and quadratic in the background photon field defines the amputated tensor by
\begin{equation}
 \mathcal W_f\big|_{hAA}
   =-\frac\kappa4\int\dd^4x\,\dd^4y\,\dd^4z\,
      h_{\mu\nu}(x)A_\alpha(y)A_\beta(z)
                         \Gamma^{\mu\nu\alpha\beta}(x;y,z).
 \label{eq:TJJ_functional_definition}
\end{equation}
The electromagnetic current and the resulting loop Feynman vertex are therefore normalised as
\begin{equation}
 J^\alpha=e\bar\psi\gamma^\alpha\psi,\qquad
 V_{hAA,\,\rm loop}^{\mu\nu\alpha\beta}
                    =-\frac{i\kappa}{2}\Gamma^{\mu\nu\alpha\beta}.
\end{equation}
The electric coupling is included in $\Gamma$. The photon momenta enter the fermion subdiagram with the routing in \cref{eq:TJJ_photon_routing}; the stress insertion carries their sum. This is the same assignment used when the photon legs are crossed to the scattering process.

In dimensional regularisation we use $d=4-2\epsilon_{\rm UV}$ and the fermion propagator
\begin{equation}
 S_F(l)=\frac{i(\slashed l+m)}{l^2-m^2+i0}.
\end{equation}
The vertices in \cref{eq:fermion_rules} then give
\begin{align}
 \mathcal V_\triangle^{\mu\nu\alpha\beta}(p,\bar p)
 &=-\mu^{2\epsilon_{\rm UV}}\int\frac{\dd^dl}{(2\pi)^d}
   \operatorname{tr}\Big[
      V_{h\bar\psi\psi}^{\mu\nu}(l-\bar p,l+p)
      S_F(l+p)V_A^\alpha S_F(l)V_A^\beta S_F(l-\bar p)
   \Big],\nonumber\\
 \mathcal V_B^{\mu\nu\alpha\beta}(p,\bar p)
 &=-\mu^{2\epsilon_{\rm UV}}\int\frac{\dd^dl}{(2\pi)^d}
   \operatorname{tr}\Big[
      V_{hA\bar\psi\psi}^{\mu\nu\alpha}
                   S_F(l)V_A^\beta S_F(l-\bar p)
   \Big],\qquad V_A^\alpha=-ie\gamma^\alpha.
 \label{eq:TJJ_loop_integrals}
\end{align}
The first fermion argument of the metric vertex is outgoing and the second incoming. The trace is written in matrix order: reading the propagators from right to left follows the fermion flow in \cref{fig:TJJ_diagrams}. At the photon vertices the momenta change from $l-\bar p$ to $l$ and from $l$ to $l+p$; at the metric vertex the emitted momentum is $k=p+\bar p$. The bubble has the same flow through its ordinary photon vertex. These relations fix the relative arrow directions and momentum labels without relying on a choice of loop orientation.

The minus signs are the closed-fermion-loop signs. The renormalised loop vertex is their sum with the two photon-exchanged graphs and the metric variation of the photon counterterm. The direct and exchanged triangles, the direct and exchanged bubbles and the counterterm are depicted in \cref{fig:TJJ_diagrams} and combine as
\begin{equation}
 -\frac{i\kappa}{2}\Gamma_R
   =\mathcal V_\triangle(p,\bar p)
      +\mathcal V_\triangle^{\alpha\leftrightarrow\beta}(\bar p,p)
      +\mathcal V_B(p,\bar p)
      +\mathcal V_B^{\alpha\leftrightarrow\beta}(\bar p,p)
      -\frac{i\kappa}{2}\delta Z_3\,t_{13}.
 \label{eq:TJJ_graph_sum}
\end{equation}
\TJJLoopDiagrams
The contact terms follow from the gauge field inside the covariant stress tensor. Their role can be checked before performing the loop integration. Contracting a photon vertex uses
\begin{equation}
 p_\alpha V_A^\alpha
       =e\,[S_F^{-1}(l+p)-S_F^{-1}(l)].
\end{equation}
The adjacent propagators then cancel pairwise. The remaining difference of stress vertices is precisely cancelled by \cref{eq:mixed_vertex_identity} in the bubble graphs. Dimensional regularisation preserves the loop-momentum shifts in this argument. Consequently
\begin{equation}
 p_\alpha\Gamma_R^{\mu\nu\alpha\beta}=0,\qquad
 \bar p_\beta\Gamma_R^{\mu\nu\alpha\beta}=0,
 \qquad
 \Gamma_R^{\mu\nu\alpha\beta}(p,\bar p)
       =\Gamma_R^{\mu\nu\beta\alpha}(\bar p,p).
 \label{eq:TJJ_vector_Ward}
\end{equation}

The stress Ward identity has a different form off shell. Define the renormalised vacuum polarisation tensor by
\begin{equation}
 \Pi_R^{\alpha\beta}(p)
     =(p^2\eta^{\alpha\beta}-p^\alpha p^\beta)\Pi_R(p^2).
 \label{eq:vacuum_polarisation_tensor}
\end{equation}
In these conventions its metric Ward identity is \cite{Armillis2010}
\begin{align}
 k_\mu\Gamma_R^{\mu\nu\alpha\beta}(p,\bar p)
   &=\eta^{\nu\alpha}p_\rho\Pi_R^{\rho\beta}(\bar p)
     +\eta^{\nu\beta}\bar p_\rho\Pi_R^{\alpha\rho}(p)\nonumber\\
   &\quad-p^\nu\Pi_R^{\alpha\beta}(\bar p)
          -\bar p^\nu\Pi_R^{\alpha\beta}(p).
 \label{eq:TJJ_gravitational_Ward}
\end{align}
The right-hand side consists of two-point contact terms. It vanishes after the photon legs are put on shell and contracted with transverse polarisations. The homogeneous gravitational Ward identity used in the source contraction is therefore a statement about the physical on-shell vertex, rather than an off-shell tensor constraint imposed on every term separately.

For generic $p^2,\bar p^2,k^2$, the two vector identities allow an expansion in thirteen tensors,
\begin{equation}
 \Gamma_R^{\mu\nu\alpha\beta}(p,\bar p)
   =\sum_{i=1}^{13}F_i(k^2,p^2,\bar p^2;m^2)
                             t_i^{\mu\nu\alpha\beta}(p,\bar p).
 \label{eq:TJJ_thirteen}
\end{equation}
Their explicit polynomial definitions and Bose pairs are given in \cref{app:TJJ_basis}. The stress identity relates their coefficients to the photon two-point function. A scalar form factor can be extracted by contracting the tensor amplitude with this basis and inverting its Gram matrix at generic virtualities. The on-shell limit must be taken after this reduction: the Gram matrix loses rank when $p^2=\bar p^2=0$. Terms proportional to $p^\alpha$ or $\bar p^\beta$ then disappear between physical photon states. Bose symmetry gives $F_5=F_3$, and the on-shell stress identity gives $F_7=-4F_3$, reducing the surviving amplitude to the three structures $t_1$, $t_3+t_5-4t_7$ and $t_{13}$ appearing below. This reduction retains an independent transverse traceless form factor as well as the trace form factor \cite{Armillis2010,CorianoAnomaly2026}.

Only $F_{13}$ requires an ultraviolet counterterm in this polynomial basis. The relevant local functional is
\begin{equation}
 S_{\rm ct}=-\frac{\delta Z_3}{4}\int\dd^dx\,\sqrt{-g}\,F_{\rho\sigma}F^{\rho\sigma},
 \qquad
 \delta Z_3^{\MSbar}=-\frac{e^2}{12\pi^2}\frac1{\bar\epsilon_{\rm UV}},
 \quad \frac1{\bar\epsilon_{\rm UV}}=\frac1{\epsilon_{\rm UV}}-\gamma_E+\log4\pi.
 \label{eq:TJJ_counterterm}
\end{equation}
Its photon and metric variations renormalise the $JJ$ and $TJJ$ functions together. In particular, the evanescent trace in \cref{eq:maxwell_d_trace} gives the finite contribution
\begin{equation}
 \lim_{\epsilon_{\rm UV}\to0}(4-d)\delta Z_3\,u^{\alpha\beta}
                       =-\frac{e^2}{6\pi^2}u^{\alpha\beta}.
 \label{eq:evanescent_anomaly}
\end{equation}
This displays the connection between the single photon-field counterterm and the anomaly pole \cite{CorianoMaglio2018}. Tracing only after setting $d=4$ would discard this term. A finite change of $\delta Z_3$ shifts the Maxwell form factor but does not change the one-loop anomaly residue. In the massive case the additional condition $f_m(0)=0$ fixes the finite photon-field subtraction used in \cref{sec:massive}.

\subsection{Scalar and spin-two form factors}\label{sec:vertex}

Between physical on-shell photons the massless correlator can be expressed as \cite{Armillis2010}
\begin{equation}
 \Gamma^{\mu\nu\alpha\beta}
 =\sum_{i=1,3,5,7}F_i t_i^{\mu\nu\alpha\beta}
   +f_R(t)t_{13}^{\mu\nu\alpha\beta},
 \qquad
 V^{\mu\nu\alpha\beta}=-\frac{i\kappa}{2}
       \left(t_{13}^{\mu\nu\alpha\beta}+\Gamma^{\mu\nu\alpha\beta}\right).
 \label{eq:loop_vertex}
\end{equation}
The relevant tensors and form factors are
\begin{align}
 t_1^{\mu\nu\alpha\beta}
   &=(t\eta^{\mu\nu}-k^\mu k^\nu)u^{\alpha\beta},\nonumber\\
 t_3^{\mu\nu\alpha\beta}&=-4p^\mu p^\nu u^{\alpha\beta},\qquad
 t_5^{\mu\nu\alpha\beta}=-4\bar p^\mu\bar p^\nu u^{\alpha\beta},\nonumber\\
 t_7^{\mu\nu\alpha\beta}
   &=\left[\frac t2\eta^{\mu\nu}
          -2(\bar p^\mu p^\nu+p^\mu\bar p^\nu)\right]u^{\alpha\beta},
 \label{eq:loop_tensors}\\
 F_1&=-\frac{e^2}{18\pi^2t},\qquad
 F_3=F_5=\frac{F_1}{8},\qquad F_7=-4F_3.\label{eq:Fi}
\end{align}
The $t_{13}$ term has the tensor structure of the tree Maxwell vertex and only rescales it. The remaining terms, which all carry $u^{\alpha\beta}$, form the physical photon-helicity-flip vertex, denoted $\Gamma_{\rm flip}$. The label ``flip'' refers to the photon helicities after crossing; it specifies neither the stress-index spin projection nor the source spin. At $m=0$ they consist of the pole terms, labelled pole. We denote the renormalised Maxwell form factor by $f_R=F_{13,R}$. In the massless subtraction convention used for the on-shell expression in Ref.~\cite{Armillis2010},
\begin{equation}
 f_R(t)=-\frac{e^2}{144\pi^2}
       \left[12\log\frac{-t}{\mu^2}-35\right].
 \label{eq:fR}
\end{equation}
This is a renormalised amputated vertex coefficient, not by itself an infrared-finite exclusive scattering observable. With exactly massless charged fermions the on-shell external-photon residue has a collinear singularity associated with $\gamma\to f\bar f$. A minimal ultraviolet subtraction does not supply the finite on-shell photon normalisation: an external-leg residue, or a specified collinear-inclusive definition, is still needed. The tree gravitational amplitude contains no power of $e$, so its scale dependence cannot cancel the explicit $\log\mu^2$ in $f_R$ at this order by running the electric coupling.

For $m>0$, unit residue of the renormalised photon propagator and the condition $f_m(0)=0$ fix the finite subtraction \cite{Coriano2015}. Its high-transfer logarithm is then the physical collinear mass logarithm $\log(Q_t^2/m^2)$ in \cref{eq:massive_F13_high}. Taking $m\to0$ after this subtraction is singular. Finite constants in the massless vertex depend on the field-normalisation convention; the pole-sector interference and the normalised polarisation ratios below do not contain this common factor at the retained order.

Only $t_1$ has a nonzero trace. Hence
\begin{equation}
 \eta_{\mu\nu}\Gamma^{\mu\nu\alpha\beta}
 =-\frac{e^2}{6\pi^2}u^{\alpha\beta},\qquad
 \Gamma_{\rm tr}^{\mu\nu\alpha\beta}
 =-\frac{e^2}{18\pi^2}
    \left(\eta^{\mu\nu}-\frac{k^\mu k^\nu}{t}\right)u^{\alpha\beta}.
 \label{eq:trace_vertex}
\end{equation}
The electromagnetic part of the renormalised trace identity, for one massless Dirac field, is
\begin{align}
 \frac{\beta(e)}{2e}&=\frac{e^2}{24\pi^2}=\frac{\alpha}{6\pi},
 \label{eq:one_fermion_beta}\\
 T^\mu{}_{\mu}
   &=\frac{\beta(e)}{2e}\,F_{\rho\sigma}F^{\rho\sigma} = \frac{\alpha}{6\pi}F_{\rho\sigma}F^{\rho\sigma}.\label{eq:trace_operator_identity}
\end{align}
Here $\beta(e)$ is the QED beta function and the displayed coefficients are at one loop. The amputated two-photon matrix element of the field-strength operator is
\begin{equation}
 \big[\langle F_{\rho\sigma}F^{\rho\sigma}\rangle_{\gamma\gamma}\big]^{\alpha\beta}
       =-4\,u^{\alpha\beta}(p,\bar p).
 \label{eq:F2_two_photon_matrix_element}
\end{equation}
The overall momentum-conserving delta function and the photon polarisation vectors are suppressed in this expression. Contracting the tensor in \cref{eq:u_TJJ} with those vectors gives the physical matrix element. Combining \cref{eq:trace_operator_identity,eq:one_fermion_beta,eq:F2_two_photon_matrix_element} reproduces the trace in \cref{eq:trace_vertex}. The subscript $\rm tr$ denotes the transverse tensor fixed by this identity; it is not the full correlator.

Using $k=p+\bar p$, the four rational pole structures combine into
\begin{equation}
 \Gamma_{\rm pole}^{\mu\nu\alpha\beta}
 =-\frac{e^2}{24\pi^2t}
       \left[t\eta^{\mu\nu}-2(p^\mu p^\nu+\bar p^\mu\bar p^\nu)\right]
       u^{\alpha\beta}.
 \label{eq:pole_vertex}
\end{equation}
This tensor is conserved on shell and has the trace in \cref{eq:trace_vertex}. Its traceless part is essential to the physical amplitude. We use ``pole sector'' for \cref{eq:pole_vertex}, reserving ``trace-anomaly pole'' for $F_1t_1$.

The origin of the two pole terms is particularly transparent in the decomposition into spin-zero and spin-two channels emphasised in Ref.~\cite{CorianoAnomaly2026}. For $t=k^2\ne0$, define
\begin{align}
 \pi_{\mu\nu}&=\eta_{\mu\nu}-\frac{k_\mu k_\nu}{t},\nonumber\\
 P^{(0)}_{\mu\nu,\rho\sigma}
    &=\frac13\pi_{\mu\nu}\pi_{\rho\sigma},\qquad
 P^{(2)}_{\mu\nu,\rho\sigma}
    =\frac12(\pi_{\mu\rho}\pi_{\nu\sigma}
             +\pi_{\mu\sigma}\pi_{\nu\rho})
                      -\frac13\pi_{\mu\nu}\pi_{\rho\sigma}.
 \label{eq:spin_projectors}
\end{align}
The projectors are idempotent and mutually orthogonal. Between conserved tensors the de Donder numerator reduces to
\begin{equation}
 P\doteq P^{(2)}-\frac12P^{(0)}.
 \label{eq:propagator_spin_reduction}
\end{equation}
Here $\doteq$ denotes equality after the conserved-source and physical-photon contractions, which remove the longitudinal terms. Under a linearised diffeomorphism, the transverse scalar metric combination is invariant:
\begin{equation}
 \delta h_{\mu\nu}=\partial_\mu\xi_\nu+\partial_\nu\xi_\mu,
 \qquad \delta\!\left(\pi_{\mu\nu}h^{\mu\nu}\right)=0.
\end{equation}
The anomaly couples to this channel without introducing an additional elementary scalar into \cref{eq:covariant_action}.

The same scalar vertex follows from the term linear in curvature in the anomaly functional \cite{Giannotti2009,Armillis2010,CorianoAnomaly2026}. In our curvature and Hilbert-tensor conventions it is
\begin{equation}
 \mathcal W_{\rm pole}^{(hAA)}
   =\frac{\beta(e)}{12e}\int\dd^4x\,
          R^{(1)}[h]\,\Box^{-1}(F_{\rho\sigma}F^{\rho\sigma}),
 \quad R^{(1)}[h]=\kappa(\partial_\mu\partial_\nu h^{\mu\nu}-\Box h).
 \label{eq:linear_anomaly_action}
\end{equation}
In momentum space the curvature and Green function become
\begin{equation}
 R^{(1)}(k)=\kappa t\pi^{\mu\nu}h_{\mu\nu}(k),\qquad
 \Box^{-1}\longrightarrow-\frac1{t+i0}.
\end{equation}
Taking the two photon derivatives gives the matrix element in \cref{eq:F2_two_photon_matrix_element}. Comparison with \cref{eq:TJJ_functional_definition} then reproduces the scalar vertex in \cref{eq:trace_vertex}. The remaining traceless vertex requires the Weyl-invariant part of the effective action. Reconstructing only \cref{eq:linear_anomaly_action} therefore does not determine the full photon response.

The sum of the photon momenta is the graviton momentum $k=q$, which $\pi^{\mu\nu}$ projects out. For on-shell photons the difference, $r_\gamma=p-\bar p=p_2+p_4$ in the scattering variables, is the remaining independent vector. It is transverse to $k$ and defines the transverse traceless stress-index tensor $B^{\mu\nu}$:
\begin{align}
 r_\gamma&=p-\bar p,\qquad k\cdot r_\gamma=0,\qquad r_\gamma^2=-t,
 \nonumber\\
 B^{\mu\nu}&=r_\gamma^\mu r_\gamma^\nu
                         +\frac t3\pi^{\mu\nu},\qquad
 t_3+t_5-4t_7=-6B^{\mu\nu}u^{\alpha\beta}.
 \label{eq:TJJ_B_tensor}
\end{align}
The three surviving physical structures then separate as
\begin{equation}
 \Gamma_{(0)}^{\mu\nu\alpha\beta}
      =tF_1\pi^{\mu\nu}u^{\alpha\beta},\qquad
 \Gamma_{(2)}^{\mu\nu\alpha\beta}
      \doteq-6F_3B^{\mu\nu}u^{\alpha\beta}
                         +F_{13,R}t_{13}^{\mu\nu\alpha\beta}.
 \label{eq:TJJ_spin_components}
\end{equation}
Thus the pole in $F_1$ belongs to the scalar channel, whereas the pole in $F_3$ belongs to a traceless spin-two channel. The trace anomaly fixes the first residue; it does not determine the second. The same decomposition applies at finite fermion mass, with the massive functions given in \cref{sec:massive}.

These statements also give simple projection formulas for an explicit loop computation. In four dimensions, with on-shell photons,
\begin{equation}
 u_{\alpha\beta}u^{\alpha\beta}=\frac{t^2}{2},\qquad
 B_{\mu\nu}B^{\mu\nu}=\frac{2t^2}{3},\qquad
 u_{\alpha\beta}t_{13}^{\mu\nu\alpha\beta}=0,\qquad
 t_{13\,\mu\nu\alpha\beta}t_{13}^{\mu\nu\alpha\beta}=2t^2.
\end{equation}
Consequently the finite renormalised tensors can be reduced using
\begin{align}
 F_1&=\frac{2}{3t^3}\,
        \eta_{\mu\nu}u_{\alpha\beta}\Gamma_R^{\mu\nu\alpha\beta},
 &F_3&=-\frac{1}{2t^4}\,
        B_{\mu\nu}u_{\alpha\beta}\Gamma_R^{\mu\nu\alpha\beta},\nonumber\\
 F_{13,R}&=\frac{1}{2t^2}\,
        t_{13\,\mu\nu\alpha\beta}\Gamma_R^{\mu\nu\alpha\beta}.
 \label{eq:TJJ_on_shell_projectors}
\end{align}
These are projectors on the physical on-shell quotient: terms proportional to $p^\alpha$ or $\bar p^\beta$ are annihilated by each contraction. Renormalisation and the $d$-dimensional Ward identities must be completed before using the four-dimensional formulas. Inserting \cref{eq:TJJ_graph_sum}, evaluating the Dirac traces and reducing the scalar integrals yields \cref{eq:Fi,eq:fR} in the conformal limit and \cref{eq:massive_F} at $m>0$.

For a conserved heavy source, \cref{eq:propagator_spin_reduction} separates the non-Maxwell scattering amplitude into
\begin{align}
 \M_{(0)}^{\alpha\beta}
   &=\frac{\kappa^2}{8}F_1\,
                           \mathcal S^\mu{}_{\mu}u^{\alpha\beta},\nonumber\\
 \M_{(2),\rm flip}^{\alpha\beta}
   &=\frac{3\kappa^2F_3}{2t}\left[
      \mathcal S_{\mu\nu}r_\gamma^\mu r_\gamma^\nu
                     +\frac t3\mathcal S^\mu{}_{\mu}\right]u^{\alpha\beta}.
 \label{eq:TJJ_source_spin_amplitudes}
\end{align}
The minus one-half multiplying $P^{(0)}$ is essential for the sign of the first expression. The source trace $\mathcal S^\mu{}_{\mu}$ contains no term linear in the source spin $\ve a$, so the spin-zero channel is independent of $\ve a$ at this order. The dependence of the loop flip amplitude on $\ve a$ therefore comes entirely from the spin-two contraction with the source. Keeping only the traced vertex would remove a contribution of the same loop order that controls the Kerr response.

Sewing two anomalous vertices instead gives, in the same normalisation,
\begin{equation}
 \M_{00}=\frac{3\kappa^2t}{8}
                  F_{1,L}(t)F_{1,R}(t)\,
                     u_L^{\alpha\beta}u_R^{\gamma\delta},\qquad
 \pi^{\mu\nu}P_{\mu\nu,\rho\sigma}\pi^{\rho\sigma}=-\frac32.
 \label{eq:two_anomalous_vertices}
\end{equation}
This is the scalar-channel sewing underlying the conformal-sector analysis in Ref.~\cite{CorianoAnomaly2026}. With two massless fermion loops its scalar coefficient is proportional to $1/t$, multiplied by both photon numerators. The present heavy-source amplitude has only one anomalous photon vertex and a traceful source at the other end. Its contact or exterior character must be determined with those external tensors retained. In particular, a radial cancellation in one scattering plane does not remove the azimuthal helicity factor analysed in \cref{sec:matching}.

In the photon convention \eqref{eq:polarisations},
\begin{equation}
 u^{\alpha\beta}(p_2,-p_4)
     \ep_\alpha(p_2,\lambda)\ep^*_\beta(p_4,\lambda')
 =\frac t2\,\delta_{\lambda',-\lambda}.
 \label{eq:u_helicity}
\end{equation}
The pole sector therefore flips physical photon helicity. This is the crossed-channel form of the equal-helicity coupling of $F^2$ to two incoming photons. In contrast, $f_Rt_{13}$ multiplies the helicity-preserving tree amplitude.

Trace reversal must be carried out before contracting \cref{eq:pole_vertex} with the source, as detailed in Appendix~\ref{app:algebra}. It gives
\begin{equation}
 \delta\M_{\rm pole}^{\alpha\beta}
 =-\frac{\kappa^2e^2}{96\pi^2t}\,u^{\alpha\beta}
       \left[\mathcal S^\mu{}_{\mu}
            +\frac2t\mathcal S_{\mu\nu}
                    (p_2^\mu p_2^\nu+p_4^\mu p_4^\nu)\right].
 \label{eq:loop_contraction}
\end{equation}
This expression is also useful with the recoil-dependent kinematics of \cref{eq:kinematics}. At leading order in recoil, inserting \cref{eq:heavy_source,eq:u_helicity} gives
\begin{equation}
 \M_{\lambda,-\lambda}=r_{\rm c}A(1-i\eta_y),\qquad
 \M_{\lambda\lambda}=(1+f_R)A(1-\lambda \delta_h-i\eta_y),\qquad
 r_{\rm c}=\frac{e^2}{24\pi^2}=\frac{\alpha}{6\pi}.
 \label{eq:full_helicity}
\end{equation}
Terms beyond one loop, second order in spin and recoil corrections are omitted. Equation~\eqref{eq:full_helicity} retains the mixed one-loop, linear-spin terms. The positive relative sign of $r_{\rm c}$ is fixed by the common vertex convention in \cref{eq:loop_vertex}, and is relevant for coherent interference.

At $a=0$, \cref{eq:full_helicity} reproduces the massless flip channel of Ref.~\cite{Coriano2015}. Its leading exclusive cross section is
\begin{equation}
 \frac{\dd\sigma_{\lambda\to-\lambda}}{\dd\Omega}
 =r_{\rm c}^2\frac{\dd\sigma_0}{\dd\Omega}
 \quad\text{at leading nonzero order in the flip channel}.
 \label{eq:flip_sigma}
\end{equation}
The $r_{\rm c}^2$ term is a well-defined leading prediction for this channel because its tree amplitude vanishes. Adding it to a total cross section does not provide a complete calculation at order $\alpha^2$, which would also require two-loop interference in the diagonal channel.

The trace-anomaly pole by itself instead yields
\begin{equation}
 \delta\M^{\rm tr}_{\lambda,-\lambda}
 =-\frac{\kappa^2e^2}{288\pi^2}(2M^2+t)
 =-\frac{\kappa^2M^2e^2}{144\pi^2}
       \left(1+\frac{t}{2M^2}\right).
 \label{eq:trace_amplitude}
\end{equation}
The $t/(2M^2)$ term in \cref{eq:trace_amplitude} is controlled by $|t|/M^2\ll1$ and records the exact source trace; it is dropped together with the other recoil corrections in all leading-recoil observables. At $\ve a=0$, the ratio of this leading trace contribution to the full conformal flip amplitude is
\begin{equation}
 \frac{\delta\M^{\rm tr}_{\lambda,-\lambda}}
      {\delta\M^{\rm pole}_{\lambda,-\lambda}}
 =-\frac23\tan^2\frac\theta2+\Ord(t/M^2).
 \label{eq:trace_fraction}
\end{equation}
The trace and traceless components therefore interfere with distinct angular weights. As $\theta\to0$ the trace fraction vanishes, so the forward helicity-flip amplitude is dominated by the traceless component, obtained by projecting with $P^{(2)}$ in \cref{eq:spin_projectors}. The trace contribution has no term linear in $\ve a$ and, in a fixed transverse basis, carries the second azimuthal harmonic $e^{\pm2i\varphi}$ of the transfer azimuth $\varphi$.

\subsection{Coherent incidence and normalised circular polarisation}\label{sec:observables}

For a photon linearly polarised at angle $\psi$ from the $x$ axis, i.e.\ from the scattering plane, the incoming polarisation vector is $\sum_{\lambda=\pm}c_\lambda\ep_\lambda(p_2)$, with coefficients and density matrix
\begin{equation}
 c_\pm=\frac{e^{\mp i\psi}}{\sqrt2},\qquad
 (\rho_{\rm in})_{\lambda\lambda'}=c_\lambda c_{\lambda'}^*
  =\frac12\begin{pmatrix}1&e^{-2i\psi}\\ e^{2i\psi}&1\end{pmatrix},\qquad
 \lambda,\lambda'=\pm.
 \label{eq:linear_state}
\end{equation}
We collect the helicity amplitudes into the Jones matrix $J_{\lambda'\lambda}=\M_{\lambda\lambda'}$, whose rows label the outgoing helicity and whose columns label the incoming one, ordered $(+,-)$. Equation~\eqref{eq:full_helicity} then reads
\begin{equation}
 J=A
 \begin{pmatrix}
 F(1-\delta_h-i\eta_y)&r_{\rm c}(1-i\eta_y)\\
 r_{\rm c}(1-i\eta_y)&F(1+\delta_h-i\eta_y)
 \end{pmatrix},\qquad F=1+f_R.
 \label{eq:Jones}
\end{equation}
The outgoing density matrix, conditional on the coherent elastic photon channel, is $J\rho_{\rm in}J^\dagger$, with $\rho_{\rm in}=\tfrac12\operatorname{diag}(1,1)$ for unpolarised incidence. Its diagonal entries are the outgoing helicity intensities, $I_{\lambda'}=(J\rho_{\rm in}J^\dagger)_{\lambda'\lambda'}$, and its trace $I_++I_-$ is the total intensity. For spacelike $t$, $f_R$ is real in the convention \eqref{eq:fR}.

Summing over outgoing helicity, we obtain the consistently one-loop result
\begin{equation}
 \frac{\dd\sigma_{\rm lin}(\psi)}{\dd\Omega}
 =\frac{\dd\sigma_0}{\dd\Omega}
      \left[1+2\operatorname{Re}f_R(t)+2r_{\rm c}\cos2\psi\right]
 \label{eq:linear_sigma}
\end{equation}
through first order in $\alpha$ and $a\omega$, with relative recoil corrections suppressed by $\omega/M$. At $m=0$ this absolute cross section is formal until an external-photon infrared prescription or a collinear-inclusive observable is specified. The terms linear in $\ve a$, carried by $\delta_h$ and $\eta_y$, cancel in this intensity. The common phase $\eta_y$ cancels in each interference product, while the opposite real dipole contributions cancel between the two final helicities. The polarisation-dependent modulation is $2r_{\rm c}\cos2\psi=\alpha\cos2\psi/(3\pi)$; the diagonal form factor supplies an additional polarisation-independent correction. The difference between incidence parallel and perpendicular to the scattering plane isolates the finite interference,
\begin{equation}
 \frac{\dd\sigma_{\rm lin}(0)/\dd\Omega
             -\dd\sigma_{\rm lin}(\pi/2)/\dd\Omega}
      {\dd\sigma_{\rm lin}(0)/\dd\Omega
             +\dd\sigma_{\rm lin}(\pi/2)/\dd\Omega}
 =2r_{\rm c}+\Ord(\alpha^2,(a\omega)^2).
 \label{eq:linear_asym}
\end{equation}

The relative sign can also be fixed in the linear basis underlying \cref{eq:polarisations}, $\ep_\lambda=(\ep_\parallel+i\lambda\ep_\perp)/\sqrt2$, where $\ep_\parallel$ lies in the scattering plane ($\hat x$ for the incident photon, $(\cos\theta,0,-\sin\theta)$ for the outgoing one) and $\ep_\perp=\hat y$ for both. At $\ve a=0$, direct contraction of the Maxwell and complete pole tensors gives
\begin{equation}
 \M_{\parallel\to\parallel}
    =A(1+f_R+r_{\rm c}),\qquad
 \M_{\perp\to\perp}
    =A(1+f_R-r_{\rm c}).
 \label{eq:Cartesian_interference}
\end{equation}
Thus in-plane incidence is enhanced in the stated convention. Agreement with the exclusive flip cross section alone would fix the magnitude of $r_{\rm c}$ but not this interference sign.

The circular polarisation of the scattered beam is
\begin{equation}
 \mathcal V
 =\frac{I_+-I_-}{I_++I_-},\qquad
 I_{\lambda'}=
       \left|\sum_\lambda\M_{\lambda\lambda'}c_\lambda\right|^2,\qquad
 \lambda,\lambda'=\pm.
 \label{eq:Vdefinition}
\end{equation}
Already at tree level, a linearly polarised incident photon has $\mathcal V^{\rm tree}=\Pol$. The loop-induced flip amplitude changes this existing circular polarisation. To display the effect of normalisation, these intensities give, to first order in $\ve a$,
\begin{align}
 \frac{I_++I_-}{A^2}
   &=F^2+r_{\rm c}^2+2r_{\rm c}F\cos2\psi,\nonumber\\
 \frac{I_+-I_-}{A^2}
   &=\Pol\left(F^2+r_{\rm c}F\cos2\psi\right).
 \label{eq:intensities}
\end{align}
The common kinematic factor in \cref{eq:cross_section} is suppressed in these intensity definitions. The squared one-loop terms in \cref{eq:intensities} serve to display the algebra of the truncated matrix and do not constitute a complete two-loop prediction. Expanding their ratio in $\alpha\ll1$ and $a\omega\ll1$, at leading order in $\omega/M$, gives
\begin{equation}
 \mathcal V=\Pol\left[1-r_{\rm c}\cos2\psi\right]
       +\Ord\!\left(\alpha^2a\omega,(a\omega)^2,
                         (\omega/M)a\omega\right),\qquad
 \delta\mathcal V=-r_{\rm c}\Pol\cos2\psi.
 \label{eq:V}
\end{equation}
The diagonal form factor cancels from the normalised ratio at order $\alpha a\omega$. The quantity $-r_{\rm c}\Pol\cos2\psi$ is the radiative change in $\mathcal V$, rather than the entire circular polarisation. It vanishes for a spin normal to the scattering plane and for $\psi=\pi/4$, and changes sign when the source spin is reversed. For a black hole $a\omega\le GM\omega$, \cref{eq:Kerr_spin}, so a spin-even rescattering contribution of order $\alpha GM\omega$ can be comparable to $\delta\mathcal V$; \cref{sec:massive_vertex} isolates the spin-odd part. \Cref{fig:polarisation} shows the tree asymmetry $\Pol$, which sets the size of this change, for spin aligned with and perpendicular to the incident photon.

For an incident helicity eigenstate, the flip channel enters a helicity-summed probability only quadratically in $r_{\rm c}$. The asymmetry $\Pol$ therefore has no correction at order $\alpha a\omega$ within the present approximation: the factor $1+2\operatorname{Re}f_R$ cancels in its ratio. The same holds for the outgoing circular polarisation produced from unpolarised incidence at this order. These ratios are finite at the displayed order because the common external-field and diagonal factors cancel. This does not make the exclusive massless absolute cross sections infrared finite; a physical prediction for them requires $m>0$ or a collinear-inclusive prescription.

\begin{figure}[t]
\centering
\begin{tikzpicture}
\begin{axis}[width=.66\textwidth,height=4.7cm,
 xlabel={$\theta$ (degrees)},ylabel={$\Pol/(a\omega)$},
 xmin=0,xmax=140,ymin=-10,ymax=.2,
 grid=major,grid style={black,dotted,line width=.2pt},
 legend style={at={(.03,.05)},anchor=south west,draw=none,fill=white},legend cell align=left,
 samples=120,domain=0:140]
 \addplot[black,very thick] {-4*sin(x/2)^2};
 \addlegendentry{$\ve a=a\hat z$}
 \addplot[black,thick,dashed] {-4*sin(x/2)^2*tan(x/2)};
 \addlegendentry{$\ve a=a\hat x$}
\end{axis}
\end{tikzpicture}
\caption{Ratio $\Pol/(a\omega)$ of the tree helicity asymmetry \eqref{eq:P} for spin aligned with the incident photon, $\ve a=a\hat z$ (solid), and perpendicular to it in the scattering plane, $\ve a=a\hat x$ (dashed). A spin normal to the scattering plane gives no asymmetry at this order. Multiplying either curve by $-r_{\rm c}\cos2\psi$ gives the radiative change $\delta\mathcal V$ of \cref{eq:V}. The curves are expansion coefficients: the linear truncation requires $|\delta_h|\ll1$, which for perpendicular spin reads $2a\omega\sin^2(\theta/2)\tan(\theta/2)\ll1$ and fails near backward scattering for any fixed $a\omega$. The horizontal axis is truncated at $140^\circ$ for display.}
\label{fig:polarisation}
\end{figure}

\section{Eikonal phase and transverse spin displacement}\label{sec:eikonal}

The leading eikonal isolates small-angle propagation at nonzero impact parameter. The fixed-angle calculation resolves outgoing momentum states; the impact-parameter calculation Fourier transforms those amplitudes into a phase for a specified ray or photon packet. Figures~\ref{fig:geometry} and~\ref{fig:eikonal_plane} use the same laboratory axes and differ in what is held fixed. Exponentiating the one-exchange phase generates its eikonal iterations; higher-exchange corrections to the generator remain a separate calculation. Write $\ve Q$ for the transverse components of the source transfer, $Q=|\ve Q|$, and $\ve b$ for their Fourier-conjugate coordinate. The heavy-source approximation $\omega/M\ll1$ suppresses recoil, while $\alpha\ll1$ controls the QED loop expansion. On top of these independent assumptions, the eikonal approximation requires small-angle scattering and an impact parameter large compared with the wavelength. The spin and exchange conditions of \cref{eq:finite_angle_regime} are then evaluated at the transfer $Q\sim1/b$. The spin multipoles carry powers of $aQ\le a\omega$, which become powers of $a/b$. Higher exchanges exponentiate at small angle and correct the one-exchange phase $\chi^{(1)}\sim GM\omega\log b$ by relative order $GM/b$, which takes the place of $GM\omega$. The eikonal regime is therefore
\begin{equation}
 \theta\simeq Q/\omega\ll1,\qquad \omega b\gg1,\qquad GM/b\ll1,\qquad a/b\ll1.
 \label{eq:eikonal_regime}
\end{equation}
Since $GM/b=GM\omega/(\omega b)$ and $a/b=a\omega/(\omega b)$, the last two conditions follow from \cref{eq:finite_angle_regime} once $\omega b\gg1$, so the two regimes are compatible; $GM\omega$ itself need not be small. For a black hole, \cref{eq:Kerr_spin} likewise gives $a/b=j\,GM/b\le GM/b$. At leading order in the scattering angle, $t=-Q^2$ and the spin dependence common to the diagonal and flip amplitudes is
\begin{equation}
 1+i\ve Q\cdot\ve\delta,\qquad
 \ve\delta=\ve a\times\hat z.
 \label{eq:spin_phase}
\end{equation}
In the $xz$ scattering plane, $Q_x\simeq-\omega\theta$, so \cref{eq:spin_phase} is $1-i a_y\omega\theta$, in agreement with \cref{eq:Adeta}. The real helicity-dependent term $\delta_h$ is suppressed by extra powers of $Q/\omega$ relative to this leading eikonal. We retain the displacement only through first order in $\ve a$.

\subsection{Diagonal and helicity-mixing phases}\label{sec:eikonal_matrix}

The eikonal matrix is defined by
\begin{equation}
 S_{\rm eik}(\ve b)=\exp[i\chi(\ve b)],\qquad
 \chi^{(1)}(\ve b)=\frac1{4M\omega}
  \int\frac{\dd^2Q}{(2\pi)^2}\,
        e^{i\ve Q\cdot\ve b}\,\M_{\rm lead}(\ve Q).
 \label{eq:eikonal_definition}
\end{equation}
The superscript denotes the one-exchange contribution to the phase. For spacelike transfer the retained phase is Hermitian.

The orientation of the Fourier coordinate follows from the source transfer $\ve Q=\ve p_{\rm in}-\ve p_{\rm out}$. If $\ve r_\perp$ denotes the photon position relative to the source on the undeflected ray, the Born position-space phase uses $e^{i\ve Q\cdot\ve r_\perp}$. Our inverse transform in \cref{eq:eikonal_definition} therefore has
\begin{equation}
 \ve r_\perp=-\ve b,\qquad
 \ve L_\gamma=(-\ve b)\times\omega\hat z.
 \label{eq:impact_orientation}
\end{equation}
For $\ve b=b\hat x$ and $\ve a=a\hat y$ with positive $a$, the orbital angular momentum is parallel to the source spin and the ray is prograde. Then $\ve\delta=a\hat x$ and the shifted tree deflection is $4GM/(b+a)$. Reversing the spin gives the retrograde value $4GM/(b-a)$. Reversing the definition of the physical impact vector reverses the translation sign as well. \Cref{fig:eikonal_plane} shows this orientation in the transverse plane.

\begin{figure}[t]
\centering
\begin{tikzpicture}[>=stealth,scale=1.05,
 x={(-.6cm,-.45cm)},y={(1cm,0cm)},z={(0cm,1cm)},
 guide/.style={densely dotted,line width=.4pt},
 photon/.style={very thick,->,blue!65!black},
 spin/.style={thick,->,red!70!black}]
 \def\rx{-4.5}
 \def\ax{-1.5}\def\ay{.8}\def\az{1.6}
 \fill[black!5] (-5.2,-1.4,0)--(2.7,-1.4,0)--(2.7,1.8,0)--(-5.2,1.8,0)--cycle;
 \draw[guide] (-5.2,-1.4,0)--(2.7,-1.4,0)--(2.7,1.8,0)--(-5.2,1.8,0)--cycle;
 \draw[->,thin] (0,0,-2.6)--(0,0,3.0) node[above] {$z$};
 \draw[->,thin] (-6.2,0,0)--(3.8,0,0) node[below left] {$x$};
 \draw[->,thin] (0,-1.4,0)--(0,3.8,0) node[right] {$y$};
 \draw[photon] (\rx,0,-2.6)--(\rx,0,0) node[pos=.1,right=3pt] {$\ve p_2$};
 \draw[guide] (\rx,0,0)--(\rx,0,2.2);
 \draw[photon] (\rx,0,0)--({\rx+.6},{.6*(-\ax)/(\ay-\rx)},2.2) node[above left] {$\ve p_4$};
 \fill (\rx,0,0) circle(1.6pt);
 \draw[thick,->,shorten >=.15cm] (\rx,0,0)--(0,0,0)
   node[pos=.25,above=11pt,inner sep=0pt] {$\ve b$};
 \draw[dashed,->,shorten >=2pt] (\rx,0,0)--(\ay,-\ax,0);
 \node[below right=10pt,inner sep=0pt] at (\ay,-\ax,0) {$\ve b+\ve\delta$};
 \draw[spin] (0,0,0)--(\ay,-\ax,0);
 \node[below=14pt,text=red!70!black,inner sep=0pt] at (\ay,-\ax,0) {$\ve\delta$};
 \draw[dashed,thin,red!70!black] (\ax,\ay,0)--(\ax,\ay,\az);
 \draw[spin] (0,0,0)--(\ax,\ay,0);
 \node[anchor=west,xshift=7pt,text=red!70!black,font=\small,inner sep=0pt]
   at (\ax,\ay,0) {$\ve a_\perp$};
 \draw[spin,very thick] (0,0,0)--(\ax,\ay,\az) node[above left=3pt] {$\ve a$};
 \node[circle,draw,fill=white,line width=.7pt,minimum size=.28cm,inner sep=0pt] at (0,0,0) {};
\end{tikzpicture}
\caption{Fixed-impact-parameter propagation with the axes, oblique view and spin orientation of \cref{fig:geometry}. Blue arrows denote photon momenta; red arrows denote the spin, its transverse projection and $\ve\delta=\ve a\times\hat z$. The black impact vector $\ve b=b\hat x$ points from the ray to the source as defined in \cref{eq:impact_orientation}; its translated counterpart is $\ve b+\ve\delta$. The shaded plane is transverse to $\hat z$. Positive $a_y$ is prograde, and the outgoing deflection is exaggerated.}
\label{fig:eikonal_plane}
\end{figure}

To Fourier transform the flip amplitude, the polarisation bases at different scattering azimuths must be identified. Choose the outgoing helicity vectors so that they approach the fixed incident transverse basis as $\theta\to0$:
\begin{equation}
 \ep_\lambda(\theta,\varphi)
  =\frac{e^{i\lambda\varphi}}{\sqrt2}
       (0,\hat e_\theta+i\lambda\hat e_\varphi).
 \label{eq:azimuth_basis}
\end{equation}
Then a flip from $\lambda$ to $-\lambda$ carries $e^{2i\lambda\varphi_Q}$. Since the source and photon transverse transfers differ by a sign, their azimuths differ by $\pi$, which leaves this factor unchanged. In the outgoing-row, incoming-column convention define
\begin{equation}
 H(\varphi)=
 \begin{pmatrix}0&e^{-2i\varphi}\\ e^{2i\varphi}&0\end{pmatrix}.
 \label{eq:H}
\end{equation}
We denote the identity in this two-dimensional photon-helicity space by $\id$. The amplitude matrix at leading eikonal order is therefore
\begin{equation}
 \M_{\rm lead}(\ve Q)
 =\frac{\kappa^2M^2\omega^2}{Q^2}
       \left\{[1+f_R(-Q^2)]\id+r_{\rm c}H(\varphi_Q)\right\}
       (1+i\ve Q\cdot\ve\delta).
 \label{eq:eikonal_amplitude}
\end{equation}
The azimuthal factors cannot be discarded when Fourier transforming a helicity amplitude.

Under a common azimuthal rotation the photon bases give the phase $e^{i(\lambda-\lambda\prime)\varphi}$, selecting the second harmonic in the flip sector. The angular Fourier integral therefore selects $J_2$, whose radial identity is
\[
 \int_0^\infty\frac{\dd x}{x}J_2(x)=\frac12.
\]
For $b>0$ the needed transforms are
\begin{align}
 \int\frac{\dd^2Q}{(2\pi)^2}
       \frac{e^{i\ve Q\cdot\ve b}}{Q^2}
  &=-\frac1{2\pi}\log\frac b{b_0},\nonumber\\
 \int\frac{\dd^2Q}{(2\pi)^2}
       \frac{e^{i\ve Q\cdot\ve b}e^{\pm2i\varphi_Q}}{Q^2}
  &=-\frac1{4\pi}e^{\pm2i\varphi_b}.
 \label{eq:transforms}
\end{align}
The first expression has an infrared reference length $b_0$. The nonzero angular harmonic removes the scalar infrared logarithm in the second expression; its radial Bessel integral is absolutely convergent. The loop correction proportional to the identity can be retained as
\begin{equation}
 \delta\chi_{\rm diag}(b)
 =\frac{\kappa^2M\omega}{4}
    \int\frac{\dd^2Q}{(2\pi)^2}
      \frac{e^{i\ve Q\cdot\ve b}}{Q^2}f_R(-Q^2).
 \label{eq:diagonal_phase}
\end{equation}
This leading common phase requires both a long-distance Fourier prescription and the external-photon normalisation discussed below \cref{eq:fR}. The length $b_0$ regulates the gravitational scalar transform and does not resolve the charged-fermion collinear singularity. The common phase does not split the two polarisation eigenvalues.

The nonrotating phase, including the finite off-diagonal pole contribution, is
\begin{equation}
 \chi_{\rm S}(\ve b)
 =\left[-4GM\omega\log\frac b{b_0}
             +\delta\chi_{\rm diag}(b)\right]\id
       -\frac{\alpha}{3\pi}GM\omega\,H(\varphi_b).
 \label{eq:Schwarzschild_phase}
\end{equation}
We call the term proportional to $H(\varphi_b)$ the helicity-mixing phase; it is the transverse Fourier transform of the flip amplitude. The eigenvectors of $H$ are linear polarisations parallel and perpendicular to $\ve b$, with eigenvalues $+1$ and $-1$. We denote by $\chi_\parallel$ and $\chi_\perp$ the corresponding eigenvalues of $\chi_{\rm S}$. Their pole-sector difference is
\begin{equation}
 \chi_\parallel-\chi_\perp
       =-\frac{2\alpha}{3\pi}GM\omega.
 \label{eq:phase_split}
\end{equation}
The magnitude of this splitting is independent of $b$ in the strictly massless leading approximation. The matrix itself depends on $\varphi_b$ and is therefore not spatially constant. Equation~\eqref{eq:phase_split} describes a polarisation-dependent phase delay; it does not by itself specify an observed circular polarisation without an incident state and a propagation prescription. It is a nonlocal massless-loop result, distinct from the inverse-mass expansion of the curved-space photon action.

Multiplication by \cref{eq:spin_phase} translates every retained Fourier profile. Hence
\begin{equation}
 \chi_{\rm K}(\ve b)
 =\chi_{\rm S}(\ve b)
    +(\ve\delta\cdot\ve\nabla_b)\chi_{\rm S}(\ve b)+\Ord(GM\omega(a/b)^2)
 \equiv\chi_{\rm S}(\ve b+\ve\delta)+\Ord(GM\omega(a/b)^2).
 \label{eq:shift}
\end{equation}
This is the linear-spin form of the known transverse displacement associated with Kerr eikonal scattering \cite{ArkaniHamed2020,Bautista2023}. The translated argument is shorthand for the displayed Taylor expansion; no all-spin result is inferred from it here. The tree diagonal phase is
\begin{equation}
 \chi_{\rm tree,K}(\ve b)
   =-4GM\omega\left[\log\frac b{b_0}
                    +\frac{\ve\delta\cdot\ve b}{b^2}\right]+\Ord(GM\omega(a/b)^2).
 \label{eq:tree_shifted_phase}
\end{equation}
It yields the usual mass deflection of magnitude $4GM/b$ and its spin-dependent displacement. The helicity-mixing eigenvectors follow $\ve b+\ve\delta$, as in \cref{fig:eikonal_plane}, while their splitting \eqref{eq:phase_split} is unchanged at this order. A phase gradient is sensitive to the source spin even when the corresponding plane-wave intensity has no linear-spin term.

\subsection{Trace pole, nonlocality and finite-mass matching}\label{sec:matching}

The trace pole needs separate treatment. \Cref{eq:trace_amplitude} gives its flip amplitude for transfer in the $xz$ plane, where $e^{2i\lambda\varphi_Q}=1$ for both signs of the transverse component. For a general transverse transfer, the basis \eqref{eq:azimuth_basis} multiplies it by $e^{2i\lambda\varphi_Q}$, so that at leading order in recoil and $Q/\omega$
\begin{equation}
 \delta\M^{\rm tr}_{\lambda,-\lambda}(\ve Q)
 =-\frac{\kappa^2M^2e^2}{144\pi^2}
           e^{2i\lambda\varphi_Q}.
 \label{eq:trace_azimuth}
\end{equation}
The factor $e^{\pm2i\varphi_Q}=(Q_x\pm iQ_y)^2/Q^2$ is nonanalytic at the transverse origin. Thus cancellation of a radial $t$ factor in one scattering plane does not make the amplitude a polynomial in the transferred momentum. Away from $b=0$,
\begin{equation}
 \int\frac{\dd^2Q}{(2\pi)^2}
      e^{i\ve Q\cdot\ve b}e^{\pm2i\varphi_Q}
    =-\frac{e^{\pm2i\varphi_b}}{\pi b^2},
 \label{eq:trace_transform}
\end{equation}
up to distributions supported at the origin. This follows by applying $-(\partial_{b_x}\pm i\partial_{b_y})^2$ to the scalar logarithm in \cref{eq:transforms}. The trace pole alone therefore contains an exterior $1/b^2$ polarisation kernel, with phase contribution
\begin{equation}
 \delta\chi_{\rm tr}(\ve b)
     =\frac{2\alpha GM}{9\pi\omega b^2}H(\varphi_b),\qquad b>0.
 \label{eq:trace_phase}
\end{equation}
This is smaller than the full leading pole-sector mixing phase by order $(\omega b)^{-2}$. At this subleading order, the other tensor structures and the remaining subleading kinematics must also be retained. The trace sector has no term linear in $\ve a$, so the displacement $\ve\delta$ common to the full leading amplitude cannot be attributed to this sector alone.

The massless approximation also restricts the Fourier interpretation. For a charged fermion of mass $m_f$, the conformal form factors describe spacelike transfers $Q^2\gg m_f^2$, with mass-suppressed corrections and logarithms. Their use in impact-parameter space is a short-distance asymptotic approximation rather than a pointwise equivalence between $Q$ and $1/b$. A possible overlap with a weak-field eikonal requires
\begin{equation}
 GM\ll b,\qquad \omega b\gg1,\qquad m_f b\ll1,
 \qquad |\ve a|/b\ll1,
 \label{eq:window}
\end{equation}
as well as a perturbative electromagnetic coupling and control of the spin truncation. With physical units, $m_fb\ll1$ becomes $b\ll\hbar/(m_fc)$. The diagonal logarithms require matching to the chosen coupling convention and treatment of the low-transfer region.

At $Q^2\ll m_f^2$, the full massive form factors must be used. The apparent massless poles cancel against mass-dependent terms and the matter loop admits an expansion in local curvature--photon operators, such as $RF^2/m_f^2$ and $R_{\mu\nu\rho\sigma}F^{\mu\nu}F^{\rho\sigma}/m_f^2$ \cite{Armillis2010}. Locality of these operators does not imply a contact scattering amplitude once they are coupled to a gravitational field with its own propagator. In particular, the disappearance of the unsuppressed conformal result should not be described as the absence of every finite-mass polarisation effect. For Standard Model charged particles and stellar or heavier black holes, the short-distance condition in \cref{eq:window} is incompatible with the weak-field exterior region. Restoring SI units and using the electron, the lightest charged fermion, gives \cite{CODATA2022,Prsa2016}
\begin{equation}
 r_g\equiv\frac{GM}{c^2}\simeq1.5\,\mathrm{km}\,\frac{M}{M_\odot},
 \qquad \bar\lambda_e\equiv\frac{\hbar}{m_ec}\simeq3.9\times10^{-13}\,\mathrm m.
 \label{eq:electron_gravity_scales}
\end{equation}
Already at one solar mass the two lengths differ by more than fifteen orders of magnitude, precluding $r_g\ll b\ll\bar\lambda_e$. The $b$-independent splitting in \cref{eq:phase_split} must consequently not be extrapolated to that regime.

\section{Finite fermion mass and the infrared matching}\label{sec:massive}

The restriction to a conformal charged sector can be removed at the level of the same one-graviton-exchange amplitude. We write the fermion mass as $m=m_f>0$, keep the external photons on shell, and take the leading heavy-source limit before expanding the scattering angle. The working regime is otherwise unchanged: \cref{sec:massive_vertex} works at finite angle in the regime \eqref{eq:finite_angle_regime}, and \cref{sec:massive_kernel} adds the eikonal conditions \eqref{eq:eikonal_regime}. The mass introduces no further expansion: the invariant mass dependence of the vertex is governed by $t/m^2$, and that of the kernels by $mb$. The three independent on-shell form factors are known analytically \cite{Armillis2010}. Their use in photon scattering from an external gravitational source has a direct precedent in Ref.~\cite{Coriano2015}. Their contraction with a rotating source gives both a finite-angle polarisation result and an interpolation between the massless and low-transfer propagation regimes. Dispersive representations of the photon self-stress and its gravitational phase have also been developed in Ref.~\cite{Bellazzini2022}.

\subsection{Massive vertex in the finite-angle regime}\label{sec:massive_vertex}

Put $Q_t=\sqrt{-t}$ and define the real spacelike scalar integrals
\begin{equation}
 h=\operatorname{arsinh}\frac{Q_t}{2m},\qquad
 C_0(t)=\frac{2h^2}{t},\qquad
 D_0(t)=2-2\sqrt{1-\frac{4m^2}{t}}\,h.
 \label{eq:massive_integrals}
\end{equation}
The tensor decomposition retains the same three structures,
\begin{equation}
 \Gamma=F_1t_1+F_3(t_3+t_5-4t_7)+f_m t_{13},
\end{equation}
with massive scalar coefficients
\begin{align}
 F_1(t,m)&=\frac{e^2}{\pi^2}\left[-\frac1{18t}+\frac{m^2}{3t^2}
       -\frac{m^2 C_0}{3t}\left(\frac12-\frac{2m^2}{t}\right)\right],\nonumber\\
 F_3(t,m)&=\frac{e^2}{\pi^2}\left[-\frac1{144t}-\frac{m^2}{12t^2}
       -\frac{m^2D_0}{4t^2}
       -\frac{m^2 C_0}{6t}\left(\frac12+\frac{m^2}{t}\right)\right],\nonumber\\
 f_m(t)&=\frac{e^2}{\pi^2}\left[\frac{11}{144}+\frac{m^2}{4t}
       +C_0\left(\frac{m^4}{2t}+\frac{m^2}{4}\right)
       +D_0\left(\frac{5m^2}{12t}+\frac1{12}\right)\right].
 \label{eq:massive_F}
\end{align}
Here $f_m(0)=0$ specifies the massive photon-field subtraction. All coefficients in the last bracket carry the common $e^2/\pi^2$ factor.\footnote{The last $1/12$ term of Eq.~(114) in the arXiv version of Ref.~\cite{Armillis2010} is printed without the corresponding $\pi^{-2}$. The common-factor expression \eqref{eq:massive_F} reproduces both its inverse-mass expansion, Eq.~(137) of Ref.~\cite{Armillis2010}, and its high-transfer logarithm. These two limits fix the normalisation used here.} The apparent inverse powers of $t$ cancel in the low-transfer limit; the analytic series below makes this cancellation explicit.

The scalar form factor can be derived directly from the massive trace identity, providing an independent check of the reduction. Between physical photons, the renormalised operator relation gives, at this order,
\begin{equation}
 \eta_{\mu\nu}\Gamma_R^{\mu\nu\alpha\beta}
   =\left[-\frac{e^2}{6\pi^2}+\mathcal H_m(t)\right]u^{\alpha\beta},
 \qquad T^\mu{}_{\mu}=\frac{\beta(e)}{2e}F^2
                        +m\bar\psi\psi+\Ord(e^4),
 \label{eq:massive_trace_identity}
\end{equation}
where equation-of-motion insertions have been removed by physical-state projection. The mass anomalous dimension first changes this two-photon matrix element at the next loop order. The two fermion triangles with the insertion $m\bar\psi\psi$ give
\begin{align}
 \mathcal H_m(t)
  &=\frac{e^2m^2}{2\pi^2}
     \int_0^1\dd x\int_0^{1-x}\dd y\,
                       \frac{1-4xy}{m^2-txy-i0}\nonumber\\
  &=\frac{e^2m^2}{\pi^2t}
       \left[1-\left(\frac t2-2m^2\right)C_0(t;m^2)\right].
 \label{eq:mass_insertion_parameter}
\end{align}
The second equality follows from \cref{eq:C0_parameter} and the identity over the same integration triangle,
\begin{equation}
 \int_0^1\dd x\int_0^{1-x}\dd y\,
           \frac{xy}{m^2-txy-i0}
       =\frac{-m^2C_0(t;m^2)-1/2}{t}.
\end{equation}
Only $t_1$ contributes to the non-Maxwell trace, so \cref{eq:massive_trace_identity} fixes its scalar coefficient through
\begin{equation}
 3tF_1(t,m)=-\frac{e^2}{6\pi^2}+\mathcal H_m(t).
 \label{eq:massive_trace_scalar}
\end{equation}
This reconstructs the first line of \cref{eq:massive_F}. Equivalently, subtracting the zero-transfer mass insertion before dividing by $t$ gives the finite parameter representation
\begin{equation}
 F_1(t,m)=\frac{e^2}{6\pi^2}
    \int_0^1\dd x\int_0^{1-x}\dd y\,
                   \frac{xy(1-4xy)}{m^2-txy-i0}.
 \label{eq:F1_parameter}
\end{equation}
This expression makes both limits explicit. At fixed spacelike transfer the numerator factor $xy$ cancels in the massless limit, whereas at fixed positive mass the zero-transfer mass insertion cancels the anomaly constant:
\begin{align}
 \lim_{m\to0}F_1(t,m)&=-\frac{e^2}{18\pi^2t},\qquad t<0,
 \nonumber\\
 \lim_{t\to0}\mathcal H_m(t)&=\frac{e^2}{6\pi^2},\qquad m>0.
\end{align}
Expanding \cref{eq:F1_parameter} and evaluating its moments with
\begin{equation}
 \int_0^1\dd x\int_0^{1-x}\dd y\,x^ny^n
                         =\frac{(n!)^2}{(2n+2)!}
\end{equation}
gives the low-transfer series for $F_1$ in \cref{eq:massive_low}.
The ultraviolet anomaly coefficient therefore persists in the operator identity while its apparent infrared pole decouples from the complete massive vertex. This distinction is also central to the massive anomaly-mediated analysis of Ref.~\cite{CorianoAnomaly2026}.

With the crossed photon momenta, the vector in \cref{eq:TJJ_B_tensor} becomes $r_\gamma=p_2+p_4$. The non-Maxwell part of the vertex can be written
\begin{equation}
 \Gamma_{\rm flip}^{\mu\nu\alpha\beta}
 =\left[(F_1-2F_3)(t\eta^{\mu\nu}-q^\mu q^\nu)
             -6F_3r_\gamma^\mu r_\gamma^\nu\right]u^{\alpha\beta}.
 \label{eq:massive_reduction}
\end{equation}
It remains a pure physical-helicity-flip vertex, but $F_1=8F_3$ is no longer an identity. For any conserved source its flip amplitude is
\begin{equation}
 \M_{\lambda,-\lambda}^{\rm flip}
 =\frac{\kappa^2}{8}\left[
       t\left(\frac{F_1}{2}+2F_3\right)\mathcal S^\mu{}_{\mu}
       +6F_3\mathcal S_{\mu\nu}r_\gamma^\mu r_\gamma^\nu\right]
 \label{eq:massive_general}
\end{equation}
for transfer in the $xz$ plane, where the spin-two azimuthal factor is unity for either $\varphi_Q=0$ or $\pi$. In particular, the coefficient that controls the spin-dependent current need not equal the nonrotating flip coefficient.

For the reference source \eqref{eq:heavy_source}, define two dimensionless flip responses: $r_{\rm M}$ for the mass density and $r_{\rm J}$ for the spin current. Their dependence on the fermion mass is retained exactly:
\begin{align}
 r_{\rm J}(\theta)&=-6tF_3(t,m),\nonumber\\
 r_{\rm M}(\theta)&=r_{\rm J}(\theta)
       -\frac{t^2}{8\omega^2\cos^2(\theta/2)}
                       [F_1(t,m)-8F_3(t,m)].
 \label{eq:massive_RS}
\end{align}
The difference factorises before any mass expansion:
\begin{equation}
 \mathcal D(Q_t,m)=Q_t^2[F_1(-Q_t^2,m)-8F_3(-Q_t^2,m)],\qquad
 r_{\rm M}-r_{\rm J}=-\frac12\tan^2\frac\theta2\,\mathcal D(Q_t,m).
 \label{eq:factored_response}
\end{equation}
This identity follows from $Q_t=2\omega\sin(\theta/2)$ and holds for arbitrary scalar coefficients in the retained on-shell tensor basis, at one exchange and leading recoil for the reference source. At fixed $Q_t/m$, the angular dependence of this difference is therefore entirely explicit.
For the one-loop massless Dirac vertex $F_1=8F_3$, so the second term in $r_{\rm M}$ vanishes and $r_{\rm M}=r_{\rm J}=r_{\rm c}$. For a fixed nonzero mass this equality is approached as $m^2/Q_t^2\to0$ at fixed scattering angle, away from the backward zero of the tree amplitude.
No all-order protection of this relation is established here: conservation and the trace identity do not equate the independent scalar and traceless form factors. The finite-mass extension of \cref{eq:full_helicity} is
\begin{equation}
 \M_{\lambda\lambda}=(1+f_m)A(1-\lambda \delta_h-i\eta_y),\qquad
 \M_{\lambda,-\lambda}=A(r_{\rm M}-i\eta_y r_{\rm J}).
 \label{eq:massive_amplitude}
\end{equation}
The elastic channel excludes charged-pair final states. For an unchanged stable target the exact lab threshold follows from $M^2+2M\omega_{\rm th}=(M+2m)^2$:
\begin{equation}
 \omega_{\rm th}=2m+\frac{2m^2}{M}.
 \label{eq:pair_threshold}
\end{equation}
At leading recoil, $m/M\ll1$, it is $2m$. Photon-induced pair creation in an external gravitational field is a distinct QED process \cite{Lotze1978}. At fixed masses and kinematics, a one-graviton pair-production amplitude carries one electric coupling, so its probability enters at relative electromagnetic order $\alpha$ compared with tree elastic scattering. This coupling count is not a calculated Kerr production rate. Above threshold an inclusive flux calculation must retain the pair channel; the normalised Stokes response below refers only to the selected elastic photons.

The spacelike one-exchange form factors remain real even when the incident energy exceeds this threshold. The open channel instead enters the absorptive elastic operator through the product of two pair-production amplitudes in the unitarity relation \cite{Cutkosky1960}. Since each amplitude is of order $eG$, this cut starts at order $e^2G^2$, among the two-exchange terms omitted here. Determining whether its helicity-dependent part contributes to the normal-spin, spin-odd Stokes projection requires the corresponding cut and interference calculation. Threshold opening alone determines neither a nonzero contribution nor its cancellation; any such contribution belongs to the uncomputed gravitational coefficient below.

Both $r_{\rm M}$ and $r_{\rm J}$ approach $r_{\rm c}=\alpha/(6\pi)$ at high transfer. At finite mass the Jones matrix contains $r_{\rm M}-i\eta_y r_{\rm J}$ in its off-diagonal entries. Performing the same coherent-state calculation as in \cref{sec:observables} gives
\begin{align}
 \frac{\dd\sigma_{\rm lin}}{\dd\Omega}
 &=\frac{\dd\sigma_0}{\dd\Omega}
             [1+2f_m+2r_{\rm M}\cos2\psi],\nonumber\\
 \mathcal V
 &=\Pol[1-r_{\rm M}\cos2\psi]
            -2\eta_y(r_{\rm M}-r_{\rm J})\sin2\psi
 \label{eq:massive_stokes}
\end{align}
through one loop and first order in spin. The additional term is the sum of two tree--loop interference products: the spin-dependent diagonal tree amplitude with the nonrotating loop flip, and the nonrotating tree amplitude with the loop spin-current flip. It is not a product of the two loop flip responses. It is odd under source-spin reversal. A symmetry-defined way to isolate it uses $\mathcal V_{\rm odd}$, the part of $\mathcal V$ odd under spin reversal, $\ve a\to-\ve a$, and $\mathcal V_{\rm oo}$, the part of $\mathcal V_{\rm odd}$ that is also odd under reflection of the polarisation angle, $\psi\to-\psi$:
\begin{align}
 \mathcal V_{\rm odd}(\ve a,\psi)
 &=\frac{\mathcal V(\ve a,\psi)-\mathcal V(-\ve a,\psi)}2,\nonumber\\
 \mathcal V_{\rm oo}(\ve a,\psi)
 &=\frac{\mathcal V_{\rm odd}(\ve a,\psi)
              -\mathcal V_{\rm odd}(\ve a,-\psi)}2
 =-2\eta_y(r_{\rm M}-r_{\rm J})\sin2\psi
 \label{eq:spin_odd_stokes}
\end{align}
at the displayed one-exchange and linear-spin order. For spin normal to the scattering plane, $\Pol=0$ and this is the entire retained circular response. Its massless cancellation is a statement about this one-loop, one-exchange coefficient for the reference source. Independent source stresses can alter it at finite angle, as \cref{eq:finite_angle_improvement} shows. Higher-order estimates are given in \cref{sec:parameter_domains}; they are not computed corrections or error bounds. Measuring such a projection requires a specified oriented-source comparison or equivalent symmetry-controlled preparation; reversing a black-hole spin is not an experimental control assumed here.

No absorptive part is needed for this retained response: the real spacelike form factors multiply different spin-current phases in the preserving and reversing amplitudes. Their relative phase produces circular polarisation from coherent linear incidence. A common shift of the source centre multiplies every amplitude by the same transfer phase and cancels from the intensities. It cannot remove this relative response.

A spin-independent circular response with the same $\sin2\psi$ harmonic is allowed beyond this order. For a nonrotating target, let the preserving and reversing amplitudes be $f$ and $g$. Their coherent response, \cref{eq:Vdefinition}, is
\begin{equation}
 \mathcal V_{a=0}
 =\frac{2\operatorname{Im}(fg^*)\sin2\psi}
 {|f|^2+|g|^2+2\operatorname{Re}(fg^*)\cos2\psi}.
 \label{eq:spin_even_background}
\end{equation}
A universal overall infrared Coulomb phase cancels exactly from $J\rho_{\rm in}J^\dagger$ \cite{Weinberg1965} and cannot generate this response. Finite channel-dependent rescattering can nevertheless generate a relative phase of order $GM\omega$. A scalar phase depending on impact parameter also need not factor out after transforming to fixed angle. Thus a background of order $\alpha GM\omega$ is possible even in the conformal theory. It is not determined by the present one-exchange vertex, and for $a\le GM$ it can exceed the mass-suppressed spin term. The spin-odd projection in \cref{eq:spin_odd_stokes} removes this spin-even background, but not uncomputed higher-exchange spin-odd contributions. The intensity in \cref{eq:massive_stokes} still has no linear-spin term after summing the final helicity.

For $Q_t^2/m^2\ll1$ at fixed scattering angle, the apparent massless poles cancel in the expansion:
\begin{align}
 F_1&=\frac{e^2}{\pi^2m^2}
          \left[\frac7{2160}+\frac{t}{3024m^2}+\Ord(t^2/m^4)\right],\nonumber\\
 F_3&=\frac{e^2}{\pi^2m^2}
          \left[\frac1{4320}+\frac{t}{60480m^2}+\Ord(t^2/m^4)\right],\nonumber\\
 f_m&=\frac{e^2}{\pi^2}
          \left[\frac{11t}{1440m^2}+\frac{11t^2}{20160m^4}
                                      +\Ord(t^3/m^6)\right].
 \label{eq:massive_low}
\end{align}
At the same order in $Q_t^2/m^2$, the two form factors have the nonvanishing difference
\begin{equation}
 F_1-8F_3=\frac{e^2}{720\pi^2m^2}
       +\Ord\!\left(\frac{\alpha t}{m^4}\right).
\end{equation}
The flip response is suppressed by $Q_t^2/m^2$ at a generic fixed angle. Its leading coefficients satisfy
\begin{equation}
 r_{\rm J}=\frac{\alpha Q_t^2}{180\pi m^2}+\Ord(Q_t^4/m^4),\qquad
 r_{\rm M}=r_{\rm J}\left[1-\frac12\tan^2\frac\theta2\right]
                       +\Ord(Q_t^4/m^4).
 \label{eq:RS_low}
\end{equation}
In particular, at fixed $\theta$ with $\cos(\theta/2)\ne0$, the expansion in $Q_t^2/m^2\ll1$ gives
\begin{equation}
 r_{\rm M}-r_{\rm J}=-\frac{\alpha}{360\pi}\frac{Q_t^2}{m^2}
             \tan^2\frac\theta2
       +\Ord\!\left(\alpha\frac{Q_t^4}{m^4}\tan^2\frac\theta2\right).
 \label{eq:RS_difference_low}
\end{equation}
Thus the spin-odd signal is suppressed both when the charged field is heavy compared with the transfer and, by the conformal equality, when it is effectively massless. A finite-angle flip amplitude can also change sign and cannot be represented by a universal constant multiplying the tree amplitude. In the high-transfer expansion $m^2/Q_t^2\ll1$, with logarithms retained and $\alpha|\log(Q_t^2/m^2)|\ll1$ for fixed-order perturbation theory, the Maxwell form factor becomes
\begin{equation}
 f_m(t)=-\frac{e^2}{12\pi^2}\log\frac{Q_t^2}{m^2}
                 +\frac{35e^2}{144\pi^2}
                 +\Ord\!\left(\frac{m^2}{Q_t^2}\log^2\frac{Q_t^2}{m^2}\right),
 \label{eq:massive_F13_high}
\end{equation}
which displays the matching to the massless subtraction convention explicitly. The approach of $r_{\rm M}$ to $r_{\rm c}$ is nonuniform near backward scattering. In addition to $Q_t\gg m$, its use requires
\begin{equation}
 \frac{m}{\omega\cos(\theta/2)}\log\frac{Q_t}{m}\ll1.
 \label{eq:massive_UV_uniformity}
\end{equation}
At a generic fixed angle this follows in the asymptotic high-transfer limit; it does not follow uniformly as $\theta\to\pi$.

For several perturbative Dirac species of charges $eQ_f$, each form factor and each linear loop kernel is replaced by
\begin{equation}
 X(t;m)\longrightarrow\sum_f N_c^{(f)}Q_f^2X(t;m_f).
 \label{eq:species_sum}
\end{equation}
The common conformal coefficient is multiplied by $\sum_f N_c^{(f)}Q_f^2$ only when the transfer is large compared with every mass included. At low transfer the tidal coefficient instead contains $\sum_f N_c^{(f)}Q_f^2/m_f^2$. The numerical vacuum estimate below is electron dominated. Treating quarks as free Dirac species additionally requires a perturbative strong-interaction scale; the sum is not a low-energy hadronic model.

\subsection{Massive kernels in the eikonal regime}\label{sec:massive_kernel}

\begin{figure}[t]
 \centering
 \includegraphics[width=.68\linewidth]{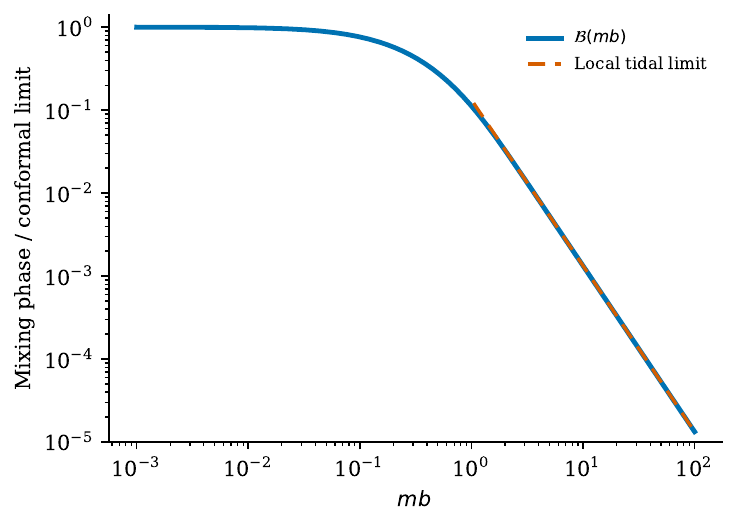}
 \caption{Massive helicity-mixing kernel $\mathcal B(mb)$ (blue solid), \cref{eq:B_kernel}, normalised to its massless value, and its inverse-mass tidal asymptote $2/[15(mb)^2]$ (orange dashed), \cref{eq:B_limits}. The curves merge in the large-$mb$ regime.}
 \label{fig:mixing_kernel}
\end{figure}

The finite-mass Fourier transform can be evaluated without replacing the transfer by a single scale $1/b$. At leading eikonal order the nonrotating mixing phase is
\begin{equation}
 \chi_{\rm mix}^{(m)}(\ve b)
 =-\frac{3\kappa^2M\omega}{4\pi}
       \int_0^\infty\dd Q\,Q F_3(-Q^2,m)J_2(Qb)H(\varphi_b).
 \label{eq:massive_hankel}
\end{equation}
A positive spectral representation removes the oscillatory integral. For $s>4m^2$, put $\beta=\sqrt{1-4m^2/s}$, $L_\beta=\log[(1+\beta)/(1-\beta)]$. Then
\begin{align}
 F_3(-Q^2,m)&=\int_{4m^2}^\infty\frac{\dd s\,\rho_3(s)}{s+Q^2},\nonumber\\
 \rho_3(s)&=\frac{e^2m^2}{24\pi^2s^2}
              [(3-\beta^2)L_\beta-6\beta].
 \label{eq:rho3}
\end{align}
The bracket is nonnegative; its threshold expansion in $\beta\ll1$ begins at $8\beta^5/15$. The sum rules
\begin{equation}
 \int_{4m^2}^\infty\dd s\,\rho_3(s)=\frac{e^2}{144\pi^2},\qquad
 \int_{4m^2}^\infty\frac{\dd s\,\rho_3(s)}s
          =\frac{e^2}{4320\pi^2m^2}
 \label{eq:rho3_moments}
\end{equation}
reproduce the conformal pole coefficient and the leading local coefficient, respectively. Using
\begin{equation}
 \int_0^\infty\dd Q\,\frac{QJ_2(Qb)}{Q^2+s}
           =\frac2{s b^2}-K_2(\sqrt s\,b),\qquad b>0,
\end{equation}
we obtain
\begin{align}
 \chi_{\rm mix}^{(m)}(\ve b)
   &=-\frac{\alpha}{3\pi}GM\omega\,\mathcal B(mb)H(\varphi_b),\nonumber\\
 \mathcal B(z)
   &=6\int_0^1\dd\beta\,\beta[(3-\beta^2)L_\beta-6\beta]
       \left[\frac2{u^2}-K_2(u)\right],\qquad
             u=\frac{2z}{\sqrt{1-\beta^2}}.
 \label{eq:B_kernel}
\end{align}
This integral supplies the interpolation, including the low-transfer part of the transform. Its limiting behaviour is
\begin{equation}
 \mathcal B(z)\longrightarrow1\quad(z\to0),\qquad
 \mathcal B(z)=\frac2{15z^2}
                  +\text{exponentially small terms}\quad(z\to\infty).
 \label{eq:B_limits}
\end{equation}
Figure~\ref{fig:mixing_kernel} shows the full kernel and its inverse-mass asymptote. Following the same reasoning as for \cref{eq:phase_split}, the splitting in the physical massive regime is
\begin{equation}
 \chi_\parallel-\chi_\perp
       =-\frac{4\alpha GM\omega}{45\pi m^2b^2}
             +\text{exponentially small terms},\qquad mb\gg1,
 \label{eq:massive_split}
\end{equation}
at leading order in $1/(\omega b)$ and $GM/b$. A local curvature--photon action therefore gives a long-range tidal phase after propagation through the gravitational field, rather than a pure source contact. This is the inverse-mass propagation regime of the curved-space QED effective action \cite{Drummond1980}. The $1/b^2$ term follows here directly from the full vertex and its spectral moment.

The eigenphase difference also determines a relative group delay at fixed $M,m$ and ray geometry \cite{AccettulliHuber2020}:
\begin{equation}
 \Delta t=\partial_\omega(\chi_\parallel-\chi_\perp)
 =\begin{cases}
 -2\alpha GM/(3\pi),&m b\ll1\quad\hbox{(conformal asymptote)},\\
 -4\alpha GM/(45\pi m^2b^2),&m b\gg1\quad\hbox{(local asymptote)}.
 \end{cases}
 \label{eq:relative_group_delay}
\end{equation}
Positivity of $\rho_3$ fixes $\mathcal B>0$ and the ordering of the parallel and perpendicular eigenphases. It does not require their difference to be positive: the mixing matrix $H$ has eigenvalues $+1$ and $-1$. Asymptotic-causality conditions concern complete delays, including the common gravitational and diagonal contributions with a specified infrared normalisation \cite{Bellazzini2022}; positivity of this spectral density alone is not a causality proof for quantum Kerr propagation. These are relative delays within their distinct asymptotic domains. The first is not a large-distance Standard-Model prediction, and a negative relative delay does not specify a causal signal front. Such a question requires the full dispersive propagation problem and its ultraviolet completion \cite{Hollowood2008,Goon2017,Camanho2016}.

The diagonal form factor is fixed by a once-subtracted spectral integral. With $y=m^2/s$,
\begin{equation}
 \rho_{13}(s)=\frac{e^2}{12\pi^2}
       [\beta(1+5y)-3y(1+2y)L_\beta],\qquad
 f_m(t)=t\int_{4m^2}^\infty
                \frac{\dd s\,\rho_{13}(s)}{s(s-t)}.
 \label{eq:rho13}
\end{equation}
Its leading exterior phase is
\begin{equation}
 \delta\chi_{\rm diag}^{(m)}(b)
 =-\frac{\kappa^2M\omega}{8\pi}
       \int_{4m^2}^\infty\frac{\dd s\,\rho_{13}(s)}s K_0(\sqrt s\,b).
 \label{eq:massive_diagonal_phase}
\end{equation}
The mass gives an infrared prescription and fixes the zero-transfer subtraction. This common phase is exponentially suppressed for $mb\gg1$. Its analytic low-transfer terms are source contacts in the leading diagonal kernel; the helicity-flip angular tensor instead leaves the tidal tail in \cref{eq:massive_split}. At first order in spin the leading kernels in \cref{eq:B_kernel,eq:massive_diagonal_phase} are translated by $\ve\delta\cdot\ve\nabla_b$ as in \cref{eq:shift}. For finite mass this translation changes the size of the mixing as well as its axes, since $\mathcal B(mb)$ depends on $b$.

\subsection{Local effective action: vertex and tidal checks}\label{sec:DH_matching}

An independent check follows from the local QED effective action in a slowly varying gravitational field (DH) \cite{Drummond1980,Shore2002}. We use
\begin{align}
 \Delta\mathcal L_{\rm DH}=\frac1{m^2}\Bigl[&
 c_R R F_{\mu\nu}F^{\mu\nu}
 +c_{\rm Ric}R_{\mu\nu}F^{\mu\lambda}F^\nu{}_{\lambda}
 +c_W R_{\mu\nu\rho\sigma}F^{\mu\nu}F^{\rho\sigma}\nonumber\\
 &+c_D(\nabla_\mu F^{\mu\lambda})(\nabla_\nu F^\nu{}_{\lambda})\Bigr],
 \label{eq:DH_action}
\end{align}
with
\begin{equation}
 c_R=-\frac{\alpha}{144\pi},\qquad
 c_{\rm Ric}=\frac{13\alpha}{360\pi},\qquad
 c_W=-\frac{\alpha}{360\pi},\qquad
 c_D=-\frac{\alpha}{30\pi}.
 \label{eq:DH_coefficients}
\end{equation}
The curvature convention is that of \cref{sec:action}. Varying the three curvature terms of \cref{eq:DH_action} once with respect to the metric and twice with respect to on-shell photon fields gives
\begin{align}
 m^2F_1(0,m)&=8c_R+2c_{\rm Ric}+\frac43c_W,
 &m^2F_3(0,m)&=-\frac13c_W,\nonumber\\
 m^2f'_m(0)&=c_{\rm Ric}+2c_W.
 \label{eq:DH_vertex_map}
\end{align}
The operator proportional to $c_D$ has no physical two-photon, one-metric vertex because one flat-space Maxwell divergence remains on an external photon. These identities reproduce all three leading coefficients in \cref{eq:massive_low}. For example the $RF^2$ term contributes $8c_Rt_1/m^2$; the Ricci term contributes $(2c_{\rm Ric}t_1+c_{\rm Ric}t\,t_{13})/m^2$. The remaining Weyl coupling supplies the spin-two part and the stated residual scalar and Maxwell terms. This comparison fixes the relative normalisation before imposing a vacuum exterior.

In a Ricci-flat region, where the Weyl tensor $C_{\mu\nu\rho\sigma}$ coincides with $R_{\mu\nu\rho\sigma}$, the geometric-optics light-cone equation is
\begin{equation}
 k^2+\frac{8c_W}{m^2}
       C_{\mu i\nu j}k^\mu k^\nu e^i e^j=0,
 \qquad \ve e\cdot\hat z=0,
 \label{eq:DH_lightcone}
\end{equation}
where $\ve e$ is a real unit screen polarisation. At first order in $GM/b\ll1$, using the impact convention of \cref{fig:eikonal_plane,eq:impact_orientation}, evaluate the curvature on the straight ray $\ve r=(-b,0,z)$, with $n_\gamma^\mu=(1,0,0,1)$, and define the optical tidal matrix
\begin{equation}
 \mathcal T_{ij}=C_{\mu i\nu j}n_\gamma^{\mu}n_\gamma^{\nu},
 \qquad i,j=x,y.
\end{equation}
Writing $k_z=\omega+\delta k_z$ in \cref{eq:DH_lightcone} gives
\begin{equation}
 \delta k_z=\frac{4c_W\omega}{m^2}\mathcal T_{ij}e^ie^j.
 \label{eq:DH_wavenumber}
\end{equation}
Write $\gamma_{\mu\nu}=g_{\mu\nu}-\eta_{\mu\nu}=\kappa h_{\mu\nu}$ for the metric perturbation. For $U=GM/\sqrt{b^2+z^2}$ the Schwarzschild field has $\gamma_{00}=-2U$ and $\gamma_{ij}=-2U\delta_{ij}$. Consequently
\begin{align}
 \mathcal T_{xx}-\mathcal T_{yy}
 &=2(\partial_x^2-\partial_y^2)U
   =\frac{6GMb^2}{(b^2+z^2)^{5/2}},\nonumber\\
 \int_{-\infty}^{\infty}\dd z\,
       (\mathcal T_{xx}-\mathcal T_{yy})&=\frac{8GM}{b^2}.
 \label{eq:DH_tidal_integral}
\end{align}
The independent phase difference is therefore
\begin{equation}
 \Delta\chi_{\rm DH}
 =\frac{32c_WGM\omega}{m^2b^2}
 =-\frac{4\alpha GM\omega}{45\pi m^2b^2}.
 \label{eq:DH_split}
\end{equation}
It agrees in sign and magnitude with \cref{eq:massive_split}. With fields proportional to $e^{-i\omega t+ik_zz}$, a positive phase derivative is a positive propagation delay. The parallel mode has the smaller QED phase and delay; this is a difference relative to the common classical propagation, not a negative total Shapiro delay.

The rotating exterior can also be checked without choosing a matter source. In harmonic coordinates the linearised Kerr mass and current multipoles generate
\begin{align}
 U&=\cos(\ve a\cdot\ve\nabla)U_0,
 &\gamma_{0i}&=-2(\ve a\times\ve\nabla)_i
       \frac{\sin(\ve a\cdot\ve\nabla)}{\ve a\cdot\ve\nabla}U_0,
 &U_0&=\frac{GM}{|\ve r|}.
 \label{eq:DH_Kerr_metric}
\end{align}
These are exterior multipole operators, with their series defined outside $|\ve r|>|\ve a|$; they give the same linearised Kerr curvature as the complex-shift construction \cite{Vines2018,DanielsShore1996}. Integrating the optical tidal matrix along $z$ removes total $z$ derivatives and yields
\begin{equation}
 \int\dd z\,\mathcal T_{ij}
   =\partial_i\partial_j\mathcal W(\ve r_\perp),
 \qquad
 \mathcal W=\int\dd z\,(2U-\gamma_{0z}).
 \label{eq:DH_optical_potential}
\end{equation}
Put $\ve\delta=\ve a\times\hat z$. After this integration the two transverse derivative operators obey
\begin{equation}
 (\ve a_\perp\cdot\ve\nabla_\perp)^2
  +(\ve\delta\cdot\ve\nabla_\perp)^2
       =a_\perp^2\nabla_\perp^2.
\end{equation}
The logarithmic seed is harmonic away from the ray's projected origin. The cosine and sine operators in \cref{eq:DH_Kerr_metric} therefore combine into a real translation:
\begin{equation}
 \mathcal W(\ve r_\perp)
 =-4GM\exp(-\ve\delta\cdot\ve\nabla_\perp)
                      \log\frac{r_\perp}{b_0}
 =-4GM\log\frac{|\ve r_\perp-\ve\delta|}{b_0}.
 \label{eq:DH_Kerr_translation}
\end{equation}
Using the Fourier impact convention $\ve r_\perp=-\ve b$ specified in \cref{eq:impact_orientation}, set $\ve b'=\ve b+\ve\delta$. Equations~\eqref{eq:DH_wavenumber} and \eqref{eq:DH_optical_potential} give the screen matrix
\begin{equation}
 \chi_{{\rm mix,K}}^{\rm DH}
 =\frac{16c_WGM\omega}{m^2}
       \frac{H(\varphi_{b'})}{b'^2}
 =-\frac{2\alpha GM\omega}{45\pi m^2}
       \frac{H(\varphi_{b'})}{b'^2}.
 \label{eq:DH_Kerr_phase}
\end{equation}
This verifies the translated tidal limit \eqref{eq:IR_allspin} directly from the vacuum Kerr curvature at fixed spin length and linear order in $GM/b$. No finite-angle contact matching follows from this exterior identity.

The local propagation expansion requires slowly varying curvature and a low-frequency QED response. Sufficient conditions in the present exterior, with $\mathfrak R$ the magnitude of the curvature along the ray, are
\begin{equation}
 mb\gg1,\qquad
 \frac{\mathfrak R}{m^2}\ll1,\qquad
 \frac{\omega\sqrt{\mathfrak R}}{m^2}\ll1,
 \qquad \mathfrak R\sim\frac{GM}{b^3},
 \label{eq:DH_validity}
\end{equation}
together with control of derivatives, for example $\omega/(m^2b)\ll1$ and $\omega\ll m$ as a conservative local regime. At higher frequencies the full curved-space propagation operator is needed \cite{Hollowood2008,Shore2002}. Near a translated source boundary $b$ is replaced by the smallest sampled exterior distance. The local regime in \cref{eq:DH_validity} and the conformal regime $mb\ll1$ are distinct limits of the same massive vertex.

\begin{figure}[t]
 \centering
 \includegraphics[width=.68\linewidth]{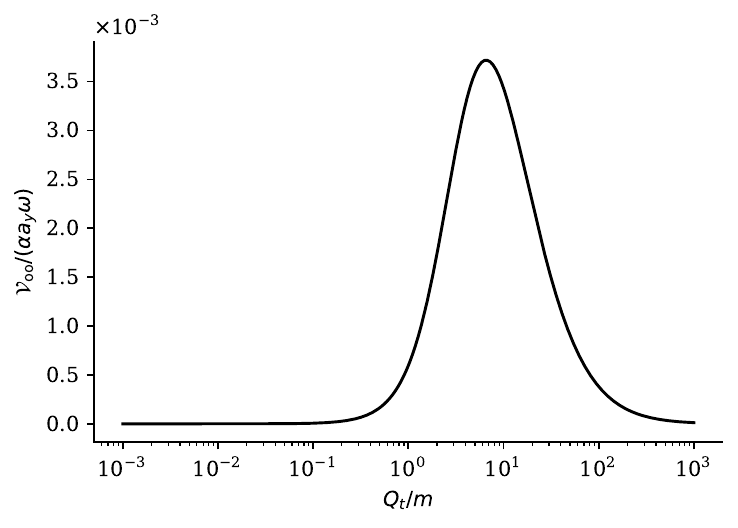}
 \caption{Spin-odd one-exchange circular-polarisation coefficient for $a_x=a_z=0$, $\theta=60^\circ$ and $\psi=45^\circ$, where $\mathcal V_{\rm oo}$ is the projection of $\mathcal V=(I_+-I_-)/(I_++I_-)$ defined in \cref{eq:spin_odd_stokes}. The energy $\omega$ varies along this fixed-angle curve, where $Q_t=\sqrt{-t}=\omega$. It is a fixed-angle expansion coefficient; each physical choice must satisfy \cref{eq:finite_angle_regime}. The coefficient tends to zero in the low-transfer and conformal limits; higher-exchange spin-even backgrounds are removed by the projection \eqref{eq:spin_odd_stokes}.}
 \label{fig:massive}
\end{figure}

\subsection{Physical scales in the two regimes}\label{sec:parameter_domains}

The finite-angle spin-odd coefficient is largest in the mass-transition region, where $Q_t$ is a few fermion masses. Define its angular coefficient and response difference by
\begin{equation}
 C(\theta,\psi,Q_t/m)=\frac{\mathcal V_{\rm oo}^{(1)}}{\alpha a_y\omega},\qquad
 \varepsilon_m(\theta,Q_t/m)=\frac{|r_{\rm M}-r_{\rm J}|}{r_{\rm c}}.
 \label{eq:benchmark_coefficients}
\end{equation}
Here $\mathcal V_{\rm oo}^{(1)}$ denotes the one-loop, one-exchange coefficient, and $C_{\rm pk}(\theta,\psi)$ is the maximum of $|C|$ over $Q_t/m$ at fixed angles. Figure~\ref{fig:massive} uses spin normal to the scattering plane and the following fully specified reference point near that broad maximum:
\begin{equation}
 \begin{aligned}
 \theta&=60^\circ,\qquad \psi=\frac\pi4,\qquad
 \frac{Q_t}{m}=\frac\omega m=6.57,\\
 C&\simeq C_{\rm pk}\simeq3.7\times10^{-3},\qquad
 \varepsilon_m\simeq3\times10^{-2}.
 \end{aligned}
 \label{eq:finite_mass_benchmark}
\end{equation}
The numerical comparison in Appendix~\ref{app:spectral} uses precisely this reference point. For an electron loop its energy is about $3.4\,\mathrm{MeV}$, approximately $3.3$ times the leading pair-production threshold $2m$ in \cref{eq:pair_threshold}. Thus this benchmark already selects elastic photons above an open inelastic threshold.

Equation~\eqref{eq:factored_response} fixes how these numbers change with angle. At fixed $Q_t/m$ and $\psi=\pi/4$, $\varepsilon_m$ scales as $\tan^2(\theta/2)$ and $C$ as $\tan^3(\theta/2)$. The maximising $Q_t/m$ is consequently common to these angles, but the corresponding $\omega/m=Q_t/[2m\sin(\theta/2)]$ is not. At $30^\circ$ and $15^\circ$, respectively, the peak coefficients are about $3.7\times10^{-4}$ and $4.4\times10^{-5}$, while $\varepsilon_m$ is about $6.5\times10^{-3}$ and $1.6\times10^{-3}$. The finite-angle benchmark is not an angle-independent sensitivity estimate.

The gravitational expansion is in $x=GM\omega\ll1$ at fixed $j_y=a_y/(GM)$ and finite angle. The electromagnetic expansion is in $\alpha/\pi$. To separate their uncomputed corrections without introducing a spurious angular dependence, normalise the latter at the level of $\mathcal D$ in \cref{eq:factored_response}:
\begin{equation}
 U_{\rm c}=\left|Q_t^2F_1(-Q_t^2,0)\right|=\frac{2\alpha}{9\pi},\qquad
 \varepsilon_D=\frac{|\mathcal D|}{U_{\rm c}}.
 \label{eq:factored_loop_scale}
\end{equation}
Power counting with dimensionless coefficients then gives
\begin{align}
 \delta_G\mathcal V_{\rm oo}&=C_G\alpha j_yx^2,\nonumber\\
 \delta_\gamma\mathcal D&=C_D\frac{\alpha}{\pi}U_{\rm c}.
 \label{eq:uncomputed_corrections}
\end{align}
Here $C_G$ can depend on the angle, $\omega/m$, finite logarithms and source matching, including any pair-cut contribution to this projection. The coefficient $C_D$ parametrises the unknown correction to the same scalar form-factor combination at fixed $Q_t/m$ and subtraction convention. Neither coefficient is calculated or bounded. Running a common electric coupling alone preserves the one-loop relation $F_1=8F_3$; a possible violation requires a genuinely new tensor coefficient.

Away from a zero of the retained response, the corresponding relative scales for these unknown contributions are
\begin{align}
 \frac{|\delta_G\mathcal V_{\rm oo}|}{|\mathcal V_{\rm oo}^{(1)}|}
       &\sim |C_G|\frac{x}{|C(\theta,\psi,Q_t/m)|},\nonumber\\
 \frac{|\delta_\gamma\mathcal V_{\rm oo}|}{|\mathcal V_{\rm oo}^{(1)}|}
       &=\left|\frac{\delta_\gamma\mathcal D}{\mathcal D}\right|
        \sim |C_D|\frac{\alpha/\pi}{\varepsilon_D}.
 \label{eq:spin_odd_hierarchy}
\end{align}
The common $\tan^2(\theta/2)$ cancels from the second ratio. At the reference transfer, $\varepsilon_D\simeq0.14$, so the factored electromagnetic diagnostic is about $0.017|C_D|$ at each angle, rather than a quantity enhanced at small angle by the kinematic suppression of $\varepsilon_m$. This number specifies the normalisation of an unknown coefficient and is not a two-loop uncertainty determination. At $60^\circ$, $x=10^{-3}$ permits a gravitational diagnostic of order $0.3|C_G|$; choosing $x=10^{-5}$ reduces it to order $3\times10^{-3}|C_G|$. At smaller angles the retained coefficient is smaller and the corresponding gravitational comparison must be made again. Reducing $x$ does not reduce the electromagnetic diagnostic. Near either limiting zero of the one-loop response, only absolute power counting is meaningful.

For normal spin one can check the known normalisation terms without adding new form factors. Write $F=1+f_m$. Using the one-loop amplitude but retaining its products gives, through linear spin,
\begin{equation}
 \left.\mathcal V_{\rm oo}\right|_{J_{\rm tree}+J_{\rm 1\,loop}}
 =\frac{-2\eta_yF(r_{\rm M}-r_{\rm J})\sin2\psi}
              {F^2+r_{\rm M}^2+2Fr_{\rm M}\cos2\psi}.
 \label{eq:normalised_truncated_vertex}
\end{equation}
These normalisation products multiply the same small difference; they are not the missing two-loop vertex. At the peak and $\psi=\pi/4$ their effect is of order $10^{-3}$ relative to \cref{eq:spin_odd_stokes}. Independent spectral integration and full tensor contractions test the coefficient and this coupling scaling, as described in Appendix~\ref{app:spectral}.

The choice $x=10^{-5}$, $j_y=0.5$ at the $60^\circ$ electron reference point in \cref{eq:finite_mass_benchmark} corresponds to a source mass of order $10^9\,\mathrm{kg}$ and a theoretical circular response of order $10^{-10}$. Even ideal counting alone is demanding. With $N_{\rm det}$ detected elastic photons distributed among the symmetry-related preparations, shot noise gives
\begin{equation}
 \sigma_{\mathcal V_{\rm oo}}\sim N_{\rm det}^{-1/2},\qquad
 N_{\rm det}\gtrsim|\mathcal V_{\rm oo}|^{-2}\sim10^{20}
 \label{eq:counting_requirement}
\end{equation}
for an order-one significance. This omits preparation, analyser and background systematics. At $\theta=60^\circ$ the tree differential cross section is only of order $10^{-36}\,\mathrm{m}^2\,\mathrm{sr}^{-1}$ for that source. As a purely idealised counting estimate, using the differential cross section at the central angle over an acceptance $\Delta\Omega=1\,\mathrm{sr}$ for an exposure $T=1$ year gives
\begin{equation}
 \begin{aligned}
 \Phi_{\rm inc}&\simeq\frac{N_{\rm det}}
 {T\Delta\Omega\,(\dd\sigma/\dd\Omega)}
 \sim5\times10^{47}\,\mathrm{m}^{-2}\,\mathrm{s}^{-1},\\
 I_{\rm inc}&=E_\gamma\Phi_{\rm inc}\sim3\times10^{35}\,\mathrm{W}\,\mathrm{m}^{-2}.
 \end{aligned}
 \label{eq:incident_flux_requirement}
\end{equation}
This estimate assumes unit detection efficiency and uses the local angular value in place of a finite-acceptance integral. It is not a feasible irradiation setup. At fixed angle, $Q_t/m$ and $j_y$, lowering $x$ raises the required counts as $x^{-2}$ and this fixed-exposure incident flux as $x^{-4}$. No experimental or analogue implementation is identified here.

For a Kerr interpretation, the radiation environment is an additional limitation. At fixed nonextremal $j$, the horizon temperature obeys \cite{Hawking1975}
\begin{equation}
 \frac{T_H}{\omega}
 =\frac{\sqrt{1-j^2}}{4\pi x[1+\sqrt{1-j^2}]}.
 \label{eq:hawking_benchmark}
\end{equation}
For the smaller-$x$ example it is of order $10\,\mathrm{GeV}$, far above the MeV probe energy; pair production is kinematically open. This is a theoretical vacuum coefficient, not an isolated-black-hole measurement proposal. A general rotating body can have independent $a$ and $GM$, but would require its own stress and finite-size matching. The fixed-nonextremal qualification matters because the temperature vanishes in the extremal limit.

At this mass, an idealised photon-only Schwarzschild blackbody evaporation estimate gives a remaining time of order $10^3$ years. This is a reference timescale, not a Kerr lifetime bound: greybody transmission, open particle species and spin evolution are needed for a quantitative lifetime \cite{Page1976a,Page1976b}. A primordial interpretation could describe a heavier initial hole in a short terminal phase; a short remaining lifetime alone does not exclude primordial origin. The instantaneous $j_y=0.5$ source is not an evolved primordial-hole model, and no such evolutionary or emission calculation is included here.

Weak-field propagation instead admits $GM\omega\gg1$ while $GM/b\ll1$ and $1/(\omega b)\ll1$. For an electron loop, a $1\,\mathrm{keV}$ photon, $M\sim10M_\odot$ and $b\sim100GM$, the local conditions \eqref{eq:DH_validity} are amply satisfied. The tidal splitting is then only
\begin{equation}
 |\chi_\parallel-\chi_\perp|\sim10^{-27}.
 \label{eq:astrophysical_benchmark}
\end{equation}
The small value follows from the factor $1/(m^2b^2)$ in \cref{eq:massive_split}; the charged-particle mass, through its very short Compton wavelength, suppresses the response. The conformal phase lacks this factor, but its short-distance condition is not met here. Classical transport, spin-optical displacement and plasma effects must be propagated with the same photon frames and detector \cite{Frolov2011,Oancea2020}. The conformal window requires
\begin{equation}
 GM\ll b\ll m^{-1},\qquad \omega b\gg1,
 \qquad\hbox{hence}\qquad GMm\ll1.
\end{equation}
It has no exterior weak-field realisation for Standard-Model charged particles around stellar or heavier black holes. Light primordial black holes (PBHs) offer a distinct mass hierarchy. The necessary electron-loop condition is
\begin{equation}
 M\ll M_e\equiv\frac{\hbar c}{Gm_e}\simeq5\times10^{14}\,\mathrm{kg},
 \qquad \frac{b}{\bar\lambda_e}=N\frac{M}{M_e},\quad b=Nr_g.
 \label{eq:PBH_window}
\end{equation}
The second relation shows that an exterior ray with $N\gg1$ imposes a stronger mass restriction. As an order-of-magnitude example, take an electron loop with
\begin{align}
 M&\sim10^{12}\,\mathrm{kg},\qquad b\sim100r_g,
       \qquad E_\gamma\sim1\,\mathrm{GeV},\nonumber\\
 \frac{r_g}{b}&\sim10^{-2},\qquad mb\simeq0.2,\qquad
       \omega b\sim4\times10^2,\qquad
       |\chi_\parallel-\chi_\perp|\sim3\times10^{-3}.
 \label{eq:PBH_benchmark}
\end{align}
The phase uses the full $\mathcal B(mb)$ in \cref{eq:B_kernel}, not its strictly massless value. These are propagation parameters: $GM\omega$ is of order four, so the finite-angle Born benchmark does not apply. This light-PBH/high-energy-photon window avoids the stellar-mass inverse-mass suppression in the one-exchange kernel. It is not yet a controlled cosmological polarimetry prediction. For $j=0.5$ the horizon temperature is of order $10\,\mathrm{MeV}$; the quantum state of the evaporating hole, the radiation environment and photon-background constraints must be included \cite{Hawking1975,Carr2010}. Moreover, the frequency--curvature parameter in \cref{eq:DH_validity} is large for this example. Additional background interactions consequently require the full nonlocal curved-space propagation problem \cite{Hollowood2008}; the displayed phase is a formal vacuum one-exchange estimate.

Throughout the massive calculation $mb$ is retained exactly except where its small- or large-$mb$ limit is stated explicitly.

\section{Conserved source models and the one-exchange kernel}\label{sec:extensions_spin}

This section keeps the finite-angle regime \eqref{eq:finite_angle_regime} and the eikonal regime \eqref{eq:eikonal_regime} but changes one truncation at a time. The spin dipole fixes a common long-distance amplitude, whereas higher multipoles require source contact data. \Cref{sec:quadrupole,sec:disk_eikonal} therefore retain the source multipoles through quadratic order in $\ve a$, that is to $(a\omega)^2$ at finite angle and to $(a/b)^2$ in the eikonal. The disk is used here as a contrasting source representative at the stated finite spin order. \Cref{sec:subleading} returns to linear order in $\ve a$ and instead goes beyond the leading eikonal, to relative order $(\omega b)^{-2}$.

The known analytic Kerr tree amplitude, checked against the wave calculation in \cref{sec:bhpt}, selects the quadratic-spin tree response of the harmonic source of \cref{sec:quadrupole} over that of the disk source within the pressureless source class, so we develop the harmonic loop kernel. Conserved spatial stresses can remain invisible to photon tree matching. Their effect must nevertheless be assessed at the retained wavelength order: the leading helicity-mixing kernel is fixed by the same source contraction as the forward tree amplitude, while the residual trace channel enters beyond that order.

For a physical Kerr black hole both truncations have limited meaning, since $j\le1$ in \cref{eq:Kerr_spin} and $\varepsilon_g=GM/b\ll1$ fix the order of each contribution. The $n$-graviton-exchange phase at order $k$ in $\ve a$ scales as
\begin{equation}
 \chi^{(n)}_{a^k}\sim\omega b\,\varepsilon_g^{\,n}\Big(\frac ab\Big)^{k}
   =\omega b\,j^k\varepsilon_g^{\,n+k},
 \label{eq:BH_spin_counting}
\end{equation}
so at fixed $j$ the weak-field order is $n+k$. The quadratic-spin one-exchange term, $(n,k)=(1,2)$, is therefore of the same order $\varepsilon_g^3$ as the linear-spin two-exchange term $(2,1)$ and the spin-independent three-exchange term $(3,0)$, which are not computed here. The separate expansion in $Q/\omega$ must also be respected. Holding $a\omega$ fixed makes $(aQ)^2$ of the same relative wavelength order as other photon-kinematic and flux corrections, treated in \cref{sec:subleading}.

\subsection{Pressureless sources and tree matching}\label{sec:quadrupole}

At stationary transfer $q^0=0$, the exterior harmonic skeleton of Ref.~\cite{Vines2018}, the harmonic source (V), is
\begin{align}
 \zeta&=\ve a\cdot\ve q,
 &C_{\rm V}&=\cosh\zeta,\qquad D_{\rm V}=\frac{\sinh\zeta}{\zeta},\quad D_{\rm V}(0)=1,
 \label{eq:canonical_functions}\\
 \mathcal S_{\rm V}^{00}&=2M^2C_{\rm V},
 &\mathcal S_{\rm V}^{0i}&=iM^2(\ve a\times\ve q)^iD_{\rm V},\qquad \mathcal S_{\rm V}^{ij}=0.
 \label{eq:canonical_source}
\end{align}
We use this skeleton at a specified finite spin order; its unregulated hyperbolic generating function is not a bounded-source Fourier prescription. A pressureless disk representative constructed in Ref.~\cite{Bianchi2025}, the disk source (B), instead has
\begin{align}
 \varrho^2&=|\ve a\times\ve q|^2=a^2|\ve q|^2-\zeta^2,
 &C_{\rm B}&=\cos\varrho,\qquad D_{\rm B}=\frac{\sin\varrho}{\varrho},\quad D_{\rm B}(0)=1,
 \label{eq:disk_functions}\\
 \mathcal S_{\rm B}^{00}&=2M^2C_{\rm B},
 &\mathcal S_{\rm B}^{0i}&=iM^2(\ve a\times\ve q)^iD_{\rm B},\qquad \mathcal S_{\rm B}^{ij}=0.
 \label{eq:disk_source}
\end{align}
The current sign agrees with \cref{eq:heavy_source}. Both sources are exactly conserved in the stationary approximation and share the exterior moments $\mathcal M_\ell+i\mathcal J_\ell=M(ia)^\ell$ \cite{Hansen1974,Thorne1980}. The disk distributions, including their regulated rim, are defined in Eqs.~(76)--(77) and (83) of Ref.~\cite{Bianchi2025}. Expanding in $aQ_t\ll1$, at fixed stationary transfer $Q_t=|\ve q|$, their difference through quadratic spin is
\begin{align}
 \mathcal S_{\rm B}^{00}&=2M^2\left(1+\frac{\zeta^2}{2}-\frac{a^2|\ve q|^2}{2}\right)+\Ord(M^2(aQ_t)^4),\nonumber\\
 \mathcal S_{\rm B}^{00}-\mathcal S_{\rm V}^{00}&=-M^2a^2|\ve q|^2+\Ord(M^2(aQ_t)^4),\qquad
 \mathcal S_{\rm B}^{0i}-\mathcal S_{\rm V}^{0i}=\Ord(M^2(aQ_t)^3).
 \label{eq:quadrupole_source}
\end{align}
The extra factor $|\ve q|^2$ cancels the classical propagator. It leaves a source-local interaction at each finite spin order, although a series of such terms can resum to an extended distribution.

For either pressureless source the amplitudes take the form
\begin{align}
 \M_{\lambda\lambda}&=(1+f_m)A[C-\lambda\delta_hD-i\eta_yD],\nonumber\\
 \M_{\lambda,-\lambda}&=A[r_{\rm M}C-i\eta_y r_{\rm J}D],
 \label{eq:allspin_generating}
\end{align}
where $A$, $\delta_h$ and $\eta_y$ are defined in \cref{eq:Adeta}, and $C$ and $D$ are the source functions in $\mathcal S^{00}$ and $\mathcal S^{0i}$, $(C,D)=(C_{\rm V},D_{\rm V})$ or $(C_{\rm B},D_{\rm B})$. At linear spin $C=D=1$ and \cref{eq:allspin_generating} reduces to \cref{eq:massive_amplitude}. To isolate the contact fixed by quadratic-spin matching, let $[\cdot]_{a^2}$ denote the complete degree-two term under $\ve a\to\varepsilon_a\ve a$ at fixed $M,\omega,\theta$, with $\varepsilon_a\to0$. Then
\begin{equation}
 \left[\M_{\lambda\lambda,\rm B}^{\rm tree}
             -\M_{\lambda\lambda,\rm V}^{\rm tree}\right]_{a^2}
 =-\frac{\kappa^2M^2a^2\omega^2}{2}\cos^2\frac\theta2.
 \label{eq:tree_contact_difference}
\end{equation}
The full difference also contains cubic-spin terms: the linear-spin dipole multiplies the quadratic part of $D_{\rm B}-D_{\rm V}$ in \cref{eq:allspin_generating}. These terms are excluded by the explicit degree-two projection, not absorbed into a uniform error relative to $A$. As in \cref{eq:tree_helicity}, such a relative expansion is nonuniform near backward scattering.
For axial incidence, $\ve a=a\hat z$, the known minimal-coupling Kerr amplitude has the exponential form \cite{Bautista2023}
\begin{equation}
 \frac{\M^{\rm tree}_{\lambda\lambda}}{A(\theta)}
   =\exp[-2\lambda a\omega\sin^2(\theta/2)].
 \label{eq:axial_tree_exponential}
\end{equation}
Its expansion in $a\omega\ll1$ fixes the tested quadratic-spin contact and agrees with the harmonic source. The independent wave comparison in \cref{sec:bhpt} checks this established classical limit, with a sensitivity limitation at the smallest angle. The result developed here is how the tree contact difference propagates into the nonlocal matter-loop mixing kernel.

Allowing spatial stress, $\mathcal S^{ij}\neq0$, leaves an additional freedom. For example, with $P(\ve q)$ a stationary scalar polynomial, the conserved contact deformation, which can be added to either source,
\begin{equation}
 \Delta\mathcal S^{00}=|\ve q|^2P,\qquad
 \Delta\mathcal S^{0i}=0,\qquad
 \Delta\mathcal S^{ij}=(q^iq^j-\delta^{ij}|\ve q|^2)P
 \label{eq:stress_contact_freedom}
\end{equation}
has zero contraction with a conserved, traceless Maxwell tree tensor: conservation removes $q^iq^jT_{ij}$ and $\sum_iT_{ii}=T_{00}$. A constant $P$ of quadratic spin order is a local example; conservation also permits a spin-independent $P_0$ unless it is excluded by source matching. Write $Q^2=|\ve q|^2=-t$. On the stationary photon shell, $q\cdot r_\gamma=0$ and $r_\gamma^2=Q^2$, which give
\begin{equation}
 \Delta\mathcal S^\mu{}_{\mu}=3Q^2P,\qquad
 \Delta\mathcal S_{\mu\nu}r_\gamma^\mu r_\gamma^\nu=Q^4P.
 \label{eq:stress_contact_contractions}
\end{equation}
Substitution in \cref{eq:massive_general} cancels the entire $F_3$ contribution, leaving
\begin{equation}
 \Delta\M_{\lambda,-\lambda}^{\rm flip}
 =-\frac{3\kappa^2}{16}Q^4F_1(-Q^2,m)P\,e^{2i\lambda\varphi_Q},
 \qquad \Delta\M_{\lambda\lambda}=0.
 \label{eq:stress_contact_flip}
\end{equation}
For a general transverse transfer the basis \eqref{eq:azimuth_basis} supplies the factor $e^{2i\lambda\varphi_Q}$, at leading order in $Q/\omega$; the scalar coefficient is exact in that plane, where the spin-two phase is unity for $\varphi_Q=0$ or $\pi$. The Maxwell part, including its loop multiplier, vanishes separately. In the conformal limit, $F_1=e^2/(18\pi^2Q^2)$, so
\begin{equation}
 \Delta\M_{\lambda,-\lambda}^{\rm flip}\big|_{m=0}
 =-\frac{\kappa^2e^2}{96\pi^2}
       (Q_x+i\lambda Q_y)^2P.
 \label{eq:stress_contact_conformal}
\end{equation}
For polynomial $P$, this is a derivative of a source-supported contact and has no exterior conformal kernel. For $m>0$, $F_1$ is analytic at $Q^2=0$ but has a pair-production cut starting at $Q^2=-4m^2$. Its exact transform therefore also contains a massive threshold tail. Appendix~\ref{app:spectral} gives its spectral representation and shows exponential suppression when $m(b-R)\gg1$ for source support of radius $R\le|\ve a|$; a polynomial contact has $R=0$. This is an asymptotic statement, and the tail need not be negligible at $m(b-R)\sim1$.

The finite-angle coefficient requires a separate qualification. The improvement coefficient in \cref{eq:stress_contact_freedom} is defined for the relativistically normalised source matrix element $\mathcal S^{00}=2M^2$. The stationary Fourier stress with unit source-state normalisation is instead
\begin{equation}
 \widetilde T_{\rm src}^{\mu\nu}=\frac{\mathcal S^{\mu\nu}}{2M},\qquad
 \widetilde T_{\rm src}^{00}=M,\qquad
 \widetilde P_0=\frac{P_0}{2M}.
 \label{eq:source_improvement_normalisation}
\end{equation}
For a spin-independent improvement $P=P_0$, the nonrotating flip response changes while the spin-current response does not:
\begin{align}
 \Delta r_{\rm M}&=-\frac34\tan^2\frac\theta2\,
                Q_t^4F_1(-Q_t^2,m)\frac{P_0}{M^2},
 &\Delta r_{\rm J}&=0,\nonumber\\
 \Delta\mathcal V_{\rm oo}
     &=-2\eta_y\Delta r_{\rm M}\sin2\psi.
 \label{eq:finite_angle_improvement}
\end{align}
In terms of the stationary stress coefficient, the same response is
\begin{equation}
 \Delta r_{\rm M}=-\frac32\tan^2\frac\theta2\,
          Q_t^4F_1(-Q_t^2,m)\frac{\widetilde P_0}{M}.
 \label{eq:physical_source_improvement}
\end{equation}
The factors $-3/4$ and $-3/2$ thus describe the same deformation with different external-source normalisations.
Writing $P_0=M^2L^2c_0$, with $c_0$ dimensionless, its one-loop massless limit is
\begin{equation}
 \Delta r_{\rm M}=-r_{\rm c}c_0(LQ_t)^2\tan^2\frac\theta2.
 \label{eq:massless_improvement}
\end{equation}
Adding this term while holding the other interactions fixed changes the source effective theory. Thus even the finite-angle massless cancellation belongs to the specified source model and does not follow from conservation alone. For $P$ of quadratic spin order the change in \cref{eq:spin_odd_stokes} first enters at cubic spin. For a Kerr matching scale $L\sim GM$ and a natural $c_0$, the spin-independent example instead has an additional $(GMQ_t)^2$ suppression and changes the fixed-angle response at order $\alpha j_yx^3$. For a general extended body $L$ is independent of $GM$. If $P_0$ stays of order unity in the heavy-source limit, its contribution instead carries the recoil suppression $Q_t^2/M^2$. Neglecting a finite-size contact in the small circular response requires $|\Delta r_{\rm M}|\ll|r_{\rm M}-r_{\rm J}|$, beyond merely controlling the unsuppressed amplitude. These conditional size estimates do not determine the source coefficient. Direct tensor contractions verify the tree cancellation and the linear-spin change in \cref{eq:finite_angle_improvement}.

The stronger condition can be quantified without an angular approximation. Combining \cref{eq:factored_response,eq:finite_angle_improvement} gives
\begin{equation}
 \left|\frac{\Delta r_{\rm M}}{r_{\rm M}-r_{\rm J}}\right|
 =\frac32\left|\frac{F_1}{F_1-8F_3}\right|
        |c_0|(Q_tL)^2.
 \label{eq:source_size_sensitivity}
\end{equation}
At the transfer benchmark in \cref{eq:finite_mass_benchmark}, the coefficient is about $6.5$. An improvement as large as the retained difference occurs at $|c_0|(Q_tL)^2\simeq0.15$. Requiring a contribution below ten percent instead needs
\begin{equation}
 Q_tL\lesssim\frac{0.12}{\sqrt{|c_0|}}.
 \label{eq:source_size_tolerance}
\end{equation}
This estimate is independent of $\theta$ at fixed $Q_t/m$ because the common angular factor cancels. It is a condition on an assumed source coefficient, not its determination by matching.

More generally, let $p^\mu=\omega(1,\hat z)$ denote the common forward null momentum. At leading eikonal order the preserving Maxwell tensor is $2p^\mu p^\nu$, and $r_\gamma^\mu r_\gamma^\nu$ in the flip sector becomes $4p^\mu p^\nu$. The tree helicity-preserving amplitude and the loop flip amplitude consequently depend on the same source contraction:
\begin{align}
 \M_{\lambda\lambda}^{\rm tree,\,lead}
 &=\frac{\kappa^2}{2Q^2}\mathcal S_{\mu\nu}p^\mu p^\nu,\nonumber\\
 \M_{\lambda,-\lambda}^{\rm flip,\,lead}
 &=3\kappa^2F_3(-Q^2,m)\mathcal S_{\mu\nu}p^\mu p^\nu
       e^{2i\lambda\varphi_Q}.
 \label{eq:tree_loop_leading_matching}
\end{align}
Equivalently,
\begin{equation}
 \M_{\lambda,-\lambda}^{\rm flip,\,lead}
 =6Q^2F_3(-Q^2,m)e^{2i\lambda\varphi_Q}
          \M_{\lambda\lambda}^{\rm tree,\,lead}.
 \label{eq:tree_loop_proportionality}
\end{equation}
The proportionality factor depends on the charged-matter vertex and the photon helicities, while all source dependence resides in the matched tree amplitude. This factorisation is a leading-eikonal statement; the subleading trace contraction need not share it.
The trace term in \cref{eq:massive_general} carries two additional powers of $Q/\omega$ in the regular forward expansion. Thus any conserved stationary deformation invisible to the matched tree amplitude at this order also leaves the leading mixing kernel unchanged, provided it has no inverse-momentum enhancement that invalidates this counting. For the quadratic contact in \cref{eq:stress_contact_freedom}, the residual \cref{eq:stress_contact_flip} is correspondingly beyond the leading eikonal order. The massless and massive leading harmonic kernels below therefore do not require vanishing spatial stress within this class of deformations. Further trace-sensitive matching is needed for finite-angle loop amplitudes and the subleading massive threshold terms, rather than for these leading kernels. This distinction preserves the separate role of contact data in a complete Kerr amplitude \cite{Bautista2023,Saketh2022}.

\subsection{Tree-matched quadratic-spin mixing kernel}\label{sec:disk_eikonal}

We suppress the one-exchange superscript on $\chi^{(1)}$ and hold $M$ and the spin length $\ve a=\ve J/M$ fixed when counting powers of $G$. The spin expansion is in $a/b\ll1$ at fixed $mb$, and equivalently in $aQ\ll1$ before transformation. Set $\ve\delta=\ve a\times\hat z$, $\xi=\ve Q\cdot\ve\delta$ and $a_\perp^2=a_x^2+a_y^2$. For transverse transfer, $\zeta^2+\xi^2=a_\perp^2Q^2$, so the harmonic source factor is
\begin{equation}
 \cosh\zeta+i\xi\frac{\sinh\zeta}{\zeta}
 =e^{i\xi}+\frac{a_\perp^2Q^2}{2}+\Ord\big((aQ)^3\big).
 \label{eq:harmonic_factor}
\end{equation}
With the Fourier convention of \cref{eq:eikonal_definition}, $e^{i\xi}$ translates $\ve b$ by $+\ve\delta$ and $Q^2$ gives $-\nabla_b^2$. For any leading nonrotating kernel $\chi_{\rm S}$ this yields
\begin{equation}
 \chi_{\rm K}^{\rm V}(\ve b)
 =\chi_{\rm S}(\ve b+\ve\delta)-\frac{a_\perp^2}{2}\nabla_b^2\chi_{\rm S}(\ve b)+\Ord(GM\omega(a/b)^3).
 \label{eq:skeleton_obstruction}
\end{equation}
The translation is retained for convenience and is understood through quadratic spin. The Laplacian acts on each matrix entry in the common Cartesian helicity frame, including its angular dependence. Writing $C_{\rm mix}=\alpha GM\omega/(3\pi)$, the massless seed is $\chi_{{\rm mix,S}}=-C_{\rm mix}H(\varphi_b)$ and $\nabla_b^2H=-4H/b^2$. The Kerr-tree-matched leading quadratic-spin result is consequently
\begin{equation}
 \chi_{{\rm mix,K}}^{\rm V}(\ve b)
 =-C_{\rm mix}\left[H(\varphi_{b'})+\frac{2a_\perp^2}{b^2}H(\varphi_b)\right]+\Ord(C_{\rm mix}(a/b)^3),
 \qquad \ve b'=\ve b+\ve\delta.
 \label{eq:harmonic_massless_mix}
\end{equation}
In contrast, the disk factor is $e^{i\xi}-a_z^2Q^2/2+\Ord\big((aQ)^3\big)$, giving
\begin{equation}
 \chi_{\rm K}^{\rm B}=\chi_{\rm S}(\ve b')+\frac{a_z^2}{2}\nabla_b^2\chi_{\rm S}+\Ord(GM\omega(a/b)^3),
 \qquad \chi_{\rm K}^{\rm B}-\chi_{\rm K}^{\rm V}=\frac{a^2}{2}\nabla_b^2\chi_{\rm S}+\Ord(GM\omega(a/b)^3).
 \label{eq:quadrupole_obstruction}
\end{equation}
Its massless bracket has $-2a_z^2H/b^2$ in place of $+2a_\perp^2H/b^2$. The different spin projections are a nonlocal loop consequence of the tree contact difference, rather than a change of the common exterior classical multipoles.

\begin{figure}[t]
 \centering
 \includegraphics[width=\linewidth]{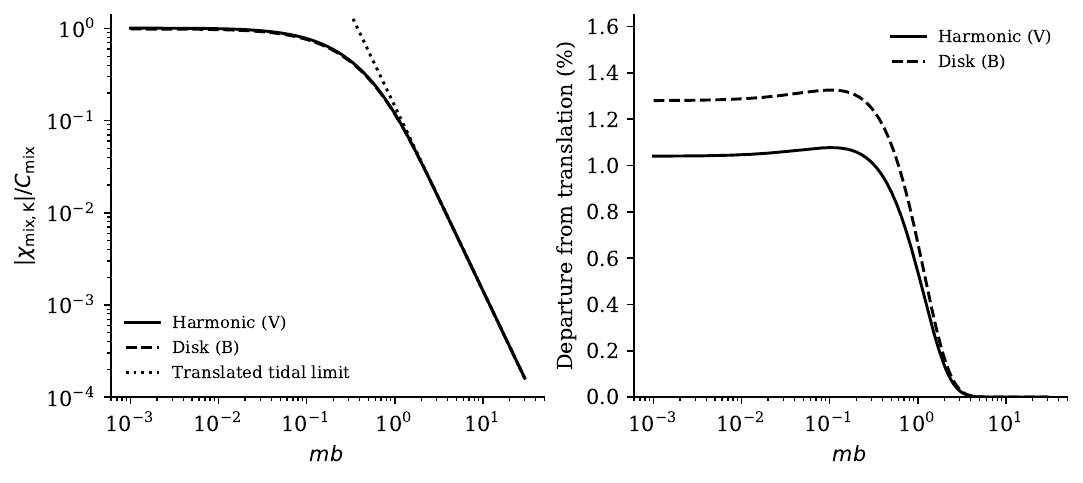}
 \caption{Quadratic-spin massive mixing kernels of the harmonic (V) and disk (B) sources at fixed $\ve b=b\hat x$ and $\ve a/b=(0.06,-0.04,0.08)$, using the axes of \cref{fig:eikonal_plane}. The negative $a_y$ gives a retrograde normal-spin component; varying $mb$ here varies the fermion mass at fixed ray and spin. The curves follow \cref{eq:massive_Laplacian,eq:positive_Laplacian} with the unexpanded translation of \cref{eq:skeleton_obstruction}. Left: an off-diagonal entry and the translated tidal limit \eqref{eq:IR_allspin}. Right: the relative deviation $\delta\chi^{\rm V,B}_{\rm rel}$ of \cref{eq:translation_deviation}, in percent.}
 \label{fig:source_matching}
\end{figure}

For finite fermion mass, insert $\chi_{{\rm mix,S}}=g_m(b)H(\varphi_b)$ with $g_m=-C_{\rm mix}\mathcal B(mb)$. The continuation follows from
\begin{equation}
 \nabla_b^2[g_m(b)H(\varphi_b)]
 =\left[g_m''(b)+\frac{g_m'(b)}b-\frac{4g_m(b)}{b^2}\right]H(\varphi_b).
 \label{eq:massive_Laplacian}
\end{equation}
The same Laplacian can be taken directly inside the positive spectral integral \eqref{eq:B_kernel}. The modified Bessel equation annihilates its harmonic $2/u^2$ part and gives
\begin{equation}
 \nabla_b^2[g_m H]
 =\frac{6C_{\rm mix}}{b^2}H(\varphi_b)
 \int_0^1\dd\beta\,\beta[(3-\beta^2)L_\beta-6\beta]\,u^2K_2(u),
 \qquad u=\frac{2mb}{\sqrt{1-\beta^2}}.
 \label{eq:positive_Laplacian}
\end{equation}
This expression is used for the curves in \cref{fig:source_matching}; no numerical differentiation of $\mathcal B$ is required. Since $u\ge2mb$, the exponential threshold suppression of the additional source correction is explicit for $mb\gg1$.

Thus replacing $a_z^2$ by $-a_\perp^2$ in the disk quadratic correction gives the harmonic result without a new form factor. Figure~\ref{fig:source_matching} compares both prescriptions at the same spin order. For an off-diagonal entry, its right panel shows the relative size of the quadratic-spin terms beyond the translation,
\begin{equation}
 \delta\chi^{\rm V,B}_{\rm rel}(\ve b)
 =\frac{|\chi^{\rm V,B}_{\rm mix,K}(\ve b)-\chi_{\rm mix,S}(\ve b')|}{|\chi_{\rm mix,S}(\ve b')|}.
 \label{eq:translation_deviation}
\end{equation}
 The radial derivatives produce a modest maximum during the mass transition. When $g_m\propto b^{-2}$ the bracket vanishes; both sources share the leading inverse-mass exterior limit
\begin{equation}
 \chi_{{\rm mix,K}}^{\rm IR}(\ve b)
 =-\frac{2\alpha GM\omega}{45\pi m^2}\frac{H(\varphi_{b'})}{b'^2},\qquad b>|\ve a|.
 \label{eq:IR_allspin}
\end{equation}
The harmonicity of $H/b^2$ makes this translation valid at every finite multipole order. The full massive kernel reaches this limit uniformly when $m(b-|\ve a|)\gg1$. The classical tree logarithm is also harmonic at $b>0$. These common limits are checked directly from the vacuum Kerr curvature in \cref{sec:DH_matching}.

\subsection{Flux-normalised expansion beyond the leading eikonal}\label{sec:subleading}

To specify the next wavelength orders, rotate the photon pair of \cref{fig:geometry} to its momentum bisector $\hat n$, keeping the physical state and its endpoint axes fixed. For the laboratory scattering plane the rotated axes are
\begin{align}
 \hat n&=(\sin(\theta/2),0,\cos(\theta/2)),\qquad
 \hat e=(-\cos(\theta/2),0,\sin(\theta/2)),\nonumber\\
 s_Q&=\frac{Q}{2\omega}=\sin\frac\theta2,\qquad
 c_Q=\sqrt{1-s_Q^2},\qquad \hat z=c_Q\hat n+s_Q\hat e.
 \label{eq:bisector_axes}
\end{align}
Thus $\hat e$ points along the source transfer. The expansion parameter is $\epsilon_Q=Q/\omega\ll1$ at fixed $Q,m,\ve a$, together with $aQ\ll1$ for the spin-dipole truncation. Fourier transformation gives the corresponding wavelength parameter $1/(\omega b)$. In components transverse and longitudinal to $\hat n$, write
\begin{equation}
 \begin{aligned}
 p_2&=(\omega,\ve Q/2,k_\parallel),\qquad
 p_4=(\omega,-\ve Q/2,k_\parallel),\qquad q=(0,\ve Q,0),\\
 k_\parallel&=\omega c_Q.
 \end{aligned}
 \label{eq:symmetric_kinematics}
\end{equation}
The two-dimensional entries denote components transverse to $\hat n$, and $a_n=\ve a\cdot\hat n$. The laboratory $\hat z$ remains the incident direction of \cref{fig:geometry,fig:eikonal_plane}. The photon bases are rotated symmetrically to the common transverse frame. Between states normalised to unit longitudinal flux, the one-exchange scattering operator contains
\begin{equation}
 \mathcal K(\ve Q)=\frac{\M(\ve Q)}{4M\sqrt{k_{\parallel,\rm in}k_{\parallel,\rm out}}}
                  =\frac{\M(\ve Q)}{4M\omega c_Q}.
 \label{eq:subleading_flux}
\end{equation}
At order $G$, with the spin length held fixed, this is the symbol of the Hermitian scattering generator. Its Fourier transform at zero mean transverse momentum is a flux-normalised Weyl kernel. This definition fixes the convention beyond the leading phase \eqref{eq:eikonal_definition}; a subleading correction cannot be obtained by extending that leading normalisation unchanged. Gravitational exchanges of the same order in a full expansion beyond the eikonal are treated in a different approximation \cite{Akhoury2021}; here the displayed operator retains exactly one exchanged graviton. The retained $(\omega b)^{-2}$ terms are distinguished from the two-exchange corrections, of relative order $GM/b$, by their dependence on $\omega$ and $\alpha$, not by size: in the weak-field macroscopic benchmark \eqref{eq:astrophysical_benchmark}, higher gravitational exchanges are parametrically much larger.

For either pressureless source, use $(C,D)$ as in \cref{eq:allspin_generating}, with $\xi=\ve Q\cdot(\ve a\times\hat n)$ and the bisector spin projection $a_n$. With $\sigma_3=\operatorname{diag}(1,-1)$, the stationary one-exchange kernel is
\begin{equation}
 \begin{aligned}
 \mathcal K(\ve Q)
 =\frac{\kappa^2M\omega}{4}\Bigg\{&
 (1+f_m)\left[\frac{c_Q C+i\xi D}{Q^2}\id
                            -\frac{a_n D}{2\omega}\sigma_3\right]\\
 &+\left[\frac{6F_3 C}{c_Q}
      -\frac{Q^2 C}{\omega^2c_Q}\left(\frac{F_1}{8}+\frac{F_3}{2}\right)
      +6i\xi F_3D\right]H(\varphi_Q)\Bigg\}.
 \end{aligned}
 \label{eq:exact_Weyl}
\end{equation}
The functions are evaluated at $t=-Q^2$. Here $\xi$ denotes the bisector phase. For the same physical source transfer, the laboratory phase of the preceding subsection, denoted here by $\xi_z$, obeys
\[
 \xi_z\equiv\ve Q\cdot(\ve a\times\hat z)=c_Q\xi,
\]
by \cref{eq:bisector_axes} and $\ve Q\parallel\hat e$. The distinction starts at relative order $\epsilon_Q^2$ and must be retained beyond the leading eikonal. With $s_Q,c_Q$ as defined in \cref{eq:bisector_axes}, put $a_e=\ve a\cdot\hat{\ve Q}$. The projection on the incident direction, $a_{\rm in}=\ve a\cdot\hat{\ve p}_2$, is
\begin{align}
 a_{\rm in}&=c_Qa_n+s_Qa_e,\qquad
 a_n=\frac{a_{\rm in}-s_Qa_e}{c_Q},\nonumber\\
 a_n&=a_{\rm in}-\frac{\epsilon_Q}{2}a_e
                 +\frac{\epsilon_Q^2}{8}a_{\rm in}
                 +\Ord(a\epsilon_Q^3).
 \label{eq:spin_frame_rotation}
\end{align}
The last line expands in $\epsilon_Q$ at fixed $\ve a$ and transfer direction. Expressing $A$ and $\delta_h$ from \cref{eq:Adeta} in these axes, their flux-normalised combination is
\begin{equation}
 -\frac{A\delta_h}{4M\omega c_Q}\sigma_3
 =-\frac{\kappa^2Ma_n}{8}\sigma_3.
 \label{eq:helicity_flux_cancellation}
\end{equation}
This gives the absence of a residual $c_Q$ in the helicity term. The current part of the flip kernel has the same cancellation.

The stationary approximation is consistent with the retained wavelength order. Restoring recoil gives
\begin{equation}
 \frac{q^0}{\omega}\simeq\frac{Q^2}{2M\omega}
       =\frac{\omega}{2M}\epsilon_Q^2.
\end{equation}
It is therefore smaller than the retained kinematic correction by the independent heavy-source parameter $\omega/M\ll1$.

At linear spin, expand at fixed $Q,m,\ve a$ through relative order $\epsilon_Q^2$ in the spin-independent entries:
\begin{equation}
 \begin{aligned}
 \mathcal K(\ve Q)=\frac{\kappa^2M\omega}{4}\Bigg\{&
 (1+f_m)\left[\left(\frac{1+i\xi}{Q^2}
                              -\frac1{8\omega^2}\right)\id
                        -\frac{a_n}{2\omega}\sigma_3\right]\\
 &+\left[6F_3(1+i\xi)
             +\frac{Q^2}{8\omega^2}(2F_3-F_1)\right]H(\varphi_Q)
                    \Bigg\}+\mathcal R_4(\ve Q).
 \end{aligned}
 \label{eq:subleading_Weyl}
\end{equation}
Within this spin-dipole truncation the omitted wavelength terms are spin independent and have the dimensionally explicit form
\begin{equation}
 \mathcal R_4=\frac{\kappa^2M\omega}{4}
 \left[\frac{1+f_m}{Q^2}\Ord(\epsilon_Q^4)\id
       +\Ord\!\left((|F_1|+|F_3|)\epsilon_Q^4\right)H(\varphi_Q)\right].
 \label{eq:subleading_remainder}
\end{equation}
Higher powers of $aQ$, recoil in $\omega/M$ and higher QED loops are truncated independently. The tree correction $-1/(8\omega^2)$ and the tree helicity dipole are polynomials in transverse momentum and give contacts at $b=0$. Thus the displayed order has no exterior helicity-dependent tree phase. This is consistent with the classical Faraday rotation arising at higher gravitational order in an asymptotic scattering setup \cite{Chen2022}; finite-wavelength spin-optical trajectories also require the packet and polarisation connection \cite{Frolov2011,Oancea2020}.

The radiative terms need not be contacts. In the conformal limit, for $b>0$, the nonrotating and spin-linear terms from \cref{eq:subleading_Weyl} are
\begin{equation}
 \delta\chi^{\rm sub}_{\rm diag}
     =-\frac{\alpha GM}{3\pi\omega b^2}\id,\qquad
 \delta\chi^{\rm sub}_{\rm mix}
     =\frac{\alpha GM}{6\pi\omega b^2}H(\varphi_b),\qquad
 \delta\chi^{\rm sub}_{\rm hel}
     =-\frac{4\alpha GM a_n}{3\pi b^2}\sigma_3.
 \label{eq:subleading_phases}
\end{equation}
The first and third expressions use the Maxwell logarithm. In these subleading entries the form factor is not accompanied by the leading propagator factor $1/Q^2$. A finite subtraction or a change of $\mu$ shifts $f_R$ only by a constant and hence changes their transform by a source contact:
\begin{equation}
 \mathcal F_2[f_R+c](\ve b)-\mathcal F_2[f_R](\ve b)
       =c\,\delta^{(2)}(\ve b).
\end{equation}
Their exterior $1/b^2$ coefficients, including the leading helicity term, depend only on the universal coefficient of $\log Q^2$ and are independent of this subtraction. The leading diagonal phase \eqref{eq:diagonal_phase} contains $1/Q^2$ and retains the infrared and field-normalisation qualifications stated there. The mixing entry is the full helicity-flip-vertex result, which differs from the isolated trace contribution in \cref{eq:trace_phase}. The scalar entry $\delta\chi^{\rm sub}_{\rm diag}$, proportional to the identity, and the mixing entry are relative $(\omega b)^{-2}$ coefficients of a specified bisector-frame symbol. Flux and momentum-coordinate changes can redistribute them, so they do not separately define new measured phases.

The spin-linear helicity entry has a different status at its own leading wavelength order. The exact cancellation in \cref{eq:helicity_flux_cancellation} leaves the radiative momentum coefficient $-\kappa^2Ma_n f_m/8$. Between geometrically matched transverse frames approaching the same Cartesian axes, flux and transfer-coordinate corrections start at $Q^2/\omega^2$, the change of spin projection starts at $aQ/\omega$, and the endpoint helicity-phase difference starts at $Q^2/\omega^2$. None can change the leading $a_n f_m\sigma_3$ coefficient; Appendix~\ref{app:frames} makes this order counting explicit. Thus the coefficient $h_{\rm hel}$ of $\sigma_3$ in $\delta\chi^{\rm sub}_{\rm hel}$ takes, at its own leading order, the value
\begin{equation}
 h_{\rm hel}^{\rm lead}(b)=-\frac{4\alpha GM a_{\rm in}}{3\pi b^2}.
 \label{eq:leading_helicity_coefficient}
\end{equation}
This coefficient is preserved at its retained order by these frame changes, with $a_n=a_{\rm in}+\Ord(aQ/\omega)$. It rotates the central-ray linear polarisation by $-h_{\rm hel}^{\rm lead}$ with matching endpoint axes. This statement concerns the leading helicity coefficient, rather than a complete finite-width beam rotation: the packet, analyser and polarisation connection still transform together. Arbitrary momentum-dependent rephasings of helicity states are covered by the full operator covariance and need not preserve an isolated Fourier coefficient. For positive mass the exterior helicity continuation is threshold-suppressed when $mb\gg1$. Translating the complete subleading profile is not justified by \cref{eq:subleading_Weyl}.

For $m>0$, the scalar and helicity contributions follow from the convergent exterior transform
\begin{equation}
 \mathcal F_2[f_m](b)
       =\frac1{2\pi}\int_{4m^2}^\infty\dd s\,\rho_{13}(s)K_0(\sqrt s\,b),
                       \qquad b>0.
\end{equation}
Their coefficients are $-\kappa^2M/(32\omega)$ and $-\kappa^2Ma_n/8$, respectively. The subleading flip contribution is the Hankel transform of $Q^2(2F_3-F_1)/(8\omega^2)$ in \cref{eq:subleading_Weyl}. These expressions retain the complete massive vertex at this kinematic order. Since $F_1$ and $F_3$ are analytic at zero transfer for $m>0$, this subleading flip integrand begins with a polynomial $(Q_x\pm iQ_y)^2$; its power-series contributions are contacts and its exterior remainder is threshold-suppressed. The massive leading tidal tail \eqref{eq:massive_split} remains. Multiple gravitational exchanges, recoil and the reconstruction of a finite-width observed beam are separate calculations, and are not included by exponentiating this first-order kernel.

\section{Independent Kerr checks in the two regimes}\label{sec:bhpt}

The classical checks separate fixed-angle wave scattering from propagation at fixed impact parameter. The wave calculation uses incidence along the spin axis and approaches the Born regime as $x=GM\omega\to0$ at fixed $j=a/(GM)$. The ray calculation uses equatorial incidence and approaches the weak-field regime as $\varepsilon_g=GM/b\to0$, again at fixed spin length for the displayed extrapolation. These are complementary tests of established classical limits. Neither calculation contains the charged-fermion loop or determines its horizon matching.

For the wave problem set $G=M=1$, take spin weight $s=-1$ and azimuthal number $m_\phi=1$, and separate the electromagnetic perturbation into radial and angular factors. With the separation eigenvalue denoted by $\lambda_{\rm T}$, the radial equation is
\begin{equation}
 \Delta R''+
 \left[\frac{K^2+i\Delta'K}{\Delta}-\lambda_{\rm T}-4i\omega r\right]R=0,
 \qquad \Delta=r^2-2r+a^2,\qquad K=(r^2+a^2)\omega-a.
 \label{eq:radial_check}
\end{equation}
The horizon solution is ingoing, while independent incoming and outgoing solutions are integrated from large radius and matched to it. The angular eigenfunctions are obtained in a spin-weighted spherical-harmonic basis. The electromagnetic phase shifts and the on-axis amplitude are \cite{Leite2019}
\begin{align}
 S_\ell^{\rm EM}
 &=(-1)^{\ell+1}\frac{\sqrt{\lambda_{{\rm T},\ell}^{\,2}+4a\omega-4a^2\omega^2}}
 {4\omega^2}\frac{R_\ell^{\rm refl}}{R_\ell^{\rm inc}},\nonumber\\
 f(\theta)&=\frac{2\pi}{i\omega}
 \sum_{\ell=1}^{\infty}{}_{-1}S_{\ell1}(0)\,
 {}_{-1}S_{\ell1}(\theta)(S_\ell^{\rm EM}-1).
 \label{eq:BHPT_sum}
\end{align}
Here $\ell$ is a multipole index, distinct from the scalar spin phase $\xi$ in \cref{sec:extensions_spin}. The classical helicity-reversing amplitude vanishes. The incident state $\ve\ep_+=(\hat x+i\hat y)/\sqrt2$ has angular momentum $J_z=+1$, so $a>0$ denotes co-rotating axial incidence. The two helicity cross sections are obtained from $\sigma_+=|f(a)|^2$ and $\sigma_-=|f(-a)|^2$.

\begin{figure}[t]
 \centering
 \includegraphics[width=\linewidth]{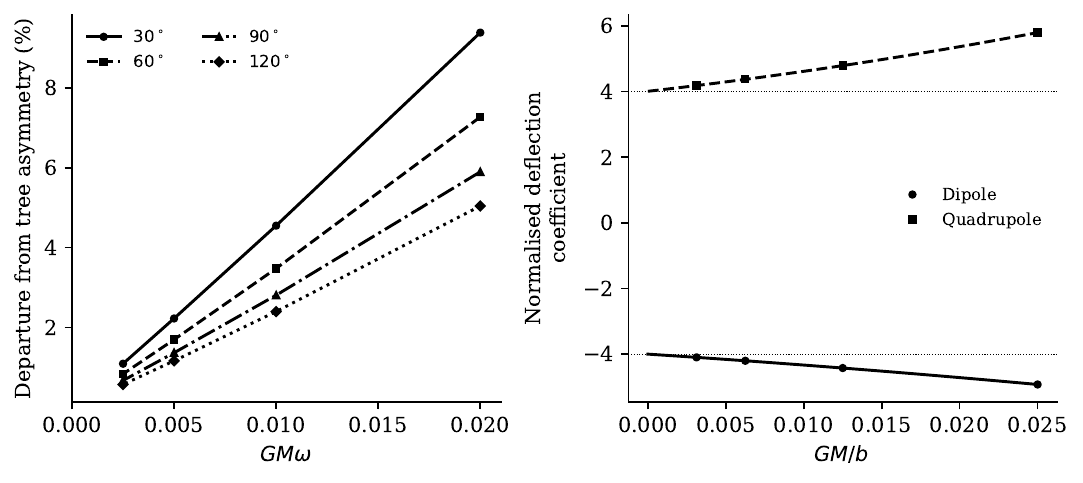}
 \caption{Complementary classical checks with $G=M=1$ and $|a|=0.5$. Left: axial wave scattering, with spin along $\hat z$; the relative departure of the helicity asymmetry from \cref{eq:P} decreases with $GM\omega$. Right: equatorial rays with spin along $\hat y$, $\ve b=b\hat x$ and the sign convention of \cref{fig:eikonal_plane}. The dipole and quadrupole combinations \eqref{eq:geodesic_limits} approach $-4$ and $4$ as $GM/b\to0$. Lines are quadratic fits; symbols show the wave or geodesic data.}
 \label{fig:BHPT}
\end{figure}

The checks use $a=\pm0.5$ and the four angles $30^\circ,60^\circ,90^\circ,120^\circ$. Extrapolating $\Pol/(a\omega)$ from $x=0.02,0.01,0.005,0.0025$ recovers the analytic tree coefficient in \cref{eq:P}. The independent zero-spin calculation at $x=0.04,0.02,0.01,0.005$ recovers the absolute Born normalisation at all four angles to approximately one part in a thousand. For each quantity, the quadratic fit is an unweighted least-squares fit to four points; the cubic fit is an exact four-point interpolation with no residual degrees of freedom. Their difference measures fit sensitivity and is not a statistical uncertainty. Figure~\ref{fig:BHPT} shows the finite-frequency approach of the helicity asymmetry. This solver tests axial incidence and does not check the transverse-spin term in \cref{eq:P}.

The on-axis exponential tree amplitude \eqref{eq:axial_tree_exponential} is an established analytic result \cite{Bautista2023}. To compare the two source prescriptions with the wave calculation, define
\begin{equation}
 E_2(\theta,\omega)=
 \frac{\sigma(a,\omega)+\sigma(-a,\omega)-2\sigma(0,\omega)}
 {2\sigma(0,\omega)(a\omega)^2}.
 \label{eq:wave_spin_even}
\end{equation}
Its one-exchange limit at fixed angle is
\begin{equation}
 E_{2,\rm V}=8\sin^4\frac\theta2,\qquad
 E_{2,\rm B}=4\sin^4\frac\theta2-\sin^2\theta.
 \label{eq:wave_spin_even_predictions}
\end{equation}
The first expression follows by expanding the known exponential in $a\omega\ll1$; the second contains the disk contact contribution. The purpose of this comparison is to identify the tree contact entering the loop calculation, rather than to establish a new classical Kerr coefficient.

The spin-even extrapolations use the four frequencies of the zero-spin calculation. Writing $E_2(\theta,0)$ for the fitted zero-frequency intercept, the quadratic and cubic fits, including refits with only the lowest-frequency datum replaced by the two independently varied integrations, give
\begin{equation}
 \begin{aligned}
 E_2(60^\circ,0)&\in[0.49,0.51],\\
 E_2(90^\circ,0)&\in[1.99,2.01],\\
 E_2(120^\circ,0)&\in[4.49,4.50].
 \end{aligned}
 \label{eq:wave_spin_even_diagnostics}
\end{equation}
These outward-rounded envelopes describe the tested fit and integration variants, not confidence intervals or a fully refined four-frequency dataset. They contain the harmonic predictions and exclude the disk values $(-0.50,0,1.5)$ at the same angles, supporting source discrimination. The $30^\circ$ spin-even subtraction is excluded from the source-matching evidence. The $30^\circ$ curve in \cref{fig:BHPT} tests the distinct tree helicity asymmetry, not this unstable spin-even quantity. At the smallest frequency its denominator contains $(a\omega)^2\sim10^{-5}$, strongly amplifying small integration and partial-wave residuals. Increasing the multipole cutoff and varying the radial and boundary data changes this small coefficient by an amount comparable to its expected limit. A cubic extrapolation can therefore worsen agreement by giving the least stable low-frequency point greater weight. In addition, a polynomial in $x$ omits possible higher-order terms of the form $x^n\log x$ from long-range tails \cite{Bjerrum2016,Bai2017}. The refinement study and fit definitions are specified in Appendix~\ref{app:classical}. The analytic matching, supported by the stable angular channels, is the basis for using the harmonic source. The loop consequence of its quadratic-spin contact difference from the disk is the nonlocal mixing correction in \cref{eq:harmonic_massless_mix,eq:massive_Laplacian}.

The equatorial ray check uses the fixed-impact-parameter convention of \cref{fig:eikonal_plane}: $\ve b=b\hat x$, the incoming ray lies at $\ve r_\perp=-\ve b$, and positive spin along $\hat y$ is prograde. Set $G=M=1$ and $a=0.5$. With $b=L/E>0$, the radial potential and deflection are
\begin{align}
 \mathcal R(r)&=[r^2+a^2-ab]^2-(r^2-2r+a^2)(b-a)^2,\nonumber\\
 \Theta(a,b)&=2\int_{r_0}^{\infty}\dd r\,
 \frac{(b-a)+a(r^2+a^2-ab)/\Delta}{\sqrt{\mathcal R(r)}}-\pi,
 \label{eq:geodesic_check}
\end{align}
where $r_0$ is the largest positive turning point. At fixed $a$, the limits as $\varepsilon_g\to0$ isolate the leading dipole and quadrupole:
\begin{align}
 \frac{b^2}{2a}[\Theta(a,b)-\Theta(-a,b)]&\longrightarrow-4,\nonumber\\
 \frac{b^3}{2a^2}[\Theta(a,b)+\Theta(-a,b)-2\Theta(0,b)]&\longrightarrow4.
 \label{eq:geodesic_limits}
\end{align}
Quadratic least-squares and cubic interpolation fits in $\varepsilon_g$ to $b=40,80,160,320$ give intercepts within $0.01$ of $(-4,+4)$ for both fit orders. Their difference estimates extrapolation sensitivity, not a statistical uncertainty. Figure~\ref{fig:BHPT} displays the approach. The coefficients agree with the known weak-deflection expansion \cite{Sereno2006,Iyer2009}. For the leading one-exchange term the associated spin series is an expansion in $a/b\ll1$,
\begin{equation}
 \frac{4GM}{b+a}=\frac{4GM}{b}
 \left[1-\frac ab+\left(\frac ab\right)^2
       +\Ord\!\left((a/b)^3\right)\right].
\end{equation}
Both sources share this exterior limit. The geodesic test therefore checks the impact-parameter sign and displacement, while finite-angle scattering can additionally resolve their contact difference. At fixed black-hole spin $j$, the higher-exchange limitations in \cref{eq:BH_spin_counting} still apply.

These classical checks are independent of the charged-matter approximation. The local effective-action derivation in \cref{sec:DH_matching} separately checks the leading inverse-mass loop coefficient. A full nonlocal wave comparison would require the QED propagation operator on Kerr with its boundary conditions.

\section{Discussion}\label{sec:discussion}

The finite-angle result is a theoretical coefficient of the coherent elastic response for the reference monopole/dipole source. It comes from tree--loop interference with two possible placements of the spin current, leaving $r_{\rm M}-r_{\rm J}$. Its mass-transition maximum and one-loop massless cancellation are supported by the known form factors, spectral/tensor contractions and the tidal limit. They are not predictions with a calculated higher-order error. The electromagnetic diagnostic concerns the invariant combination $F_1-8F_3$ after its angular factor has been removed. Lowering $GM\omega$ reduces only the gravitational power-counting scale; spin-odd two-exchange terms, including any projected pair-channel cut, remain uncomputed. The normalisation of the truncated amplitude is separate from these missing radiative terms.

Source matching is equally important to that interpretation. Tree-invisible stresses preserve the leading eikonal kernel but need not preserve a finite-angle coefficient: a spin-independent improvement changes $r_{\rm M}$ and hence the linear-spin response in \cref{eq:finite_angle_improvement}. The particular quadratic-spin improvement affects this projection only at higher spin order. The new source comparison shows that a tree contact can generate an exterior $1/b^2$ mixing difference in the one-loop massless sector; its massive continuation persists through the transition and becomes exponentially suppressed only in the exterior large-mass-distance regime. The common tidal power tail remains. This separates the matching-sensitive conformal correction from the massive long-distance QED limit.

For stellar or heavier black holes the charged-particle Compton scale suppresses the tidal response. Light PBHs avoid that mass hierarchy, but the high-frequency estimate still needs a nonlocal propagation treatment and an evaporating-hole state. At finite angle the more conservative gravitational benchmark makes the elastic counting requirement still less accessible, while real-pair final states enter an inclusive flux calculation. No realistic polarimetry or analogue measurement is established here. A complete Kerr prediction requires source or horizon matching, the missing gravitational and electromagnetic orders, and specified preparation and detector frames.

\appendix
\crefalias{section}{appendix}

\section{Contractions and polarisation normalisation}\label{app:algebra}

The reduction of the on-shell pole sector follows directly from the relations between its form factors. Factoring out $F_1u^{\alpha\beta}$, one obtains
\begin{align}
 \frac{\Gamma_{\rm pole}^{\mu\nu\alpha\beta}}{F_1u^{\alpha\beta}}
 &=t\eta^{\mu\nu}-k^\mu k^\nu
    -\frac12(p^\mu p^\nu+\bar p^\mu\bar p^\nu)
    -\frac t4\eta^{\mu\nu}
    +(p^\mu\bar p^\nu+\bar p^\mu p^\nu)\nonumber\\
 &=\frac34\left[t\eta^{\mu\nu}
              -2(p^\mu p^\nu+\bar p^\mu\bar p^\nu)\right].
\end{align}
The first line denotes the tensor coefficient of the common factor $F_1u^{\alpha\beta}$. Trace reversal changes \cref{eq:pole_vertex} to
\begin{equation}
 (P\Gamma_{\rm pole})_{\mu\nu}{}^{\alpha\beta}
 =\frac{e^2}{24\pi^2}u^{\alpha\beta}
      \left[\eta_{\mu\nu}
               +\frac2t(p_{2\mu}p_{2\nu}+p_{4\mu}p_{4\nu})\right],
\end{equation}
which gives \cref{eq:loop_contraction} with the same sign convention as the Maxwell tree vertex.

For the heavy source, $v\cdot p_2=v\cdot p_4=\omega$ and
\begin{align}
 \mathcal S_{\mu\nu}(p_2^\mu p_2^\nu+p_4^\mu p_4^\nu)
 &=M^2\left[4\omega^2+2\omega\,w\cdot(p_2+p_4)\right],\nonumber\\
 w\cdot(p_2+p_4)&=-2i a_y\omega^2\sin\theta.
\end{align}
Using $t=-4\omega^2\sin^2(\theta/2)$ then gives
\begin{equation}
 \mathcal S^\mu{}_{\mu}
 +\frac2t\mathcal S_{\mu\nu}(p_2^\mu p_2^\nu+p_4^\mu p_4^\nu)
 =-2M^2\cot^2\frac\theta2(1-i\eta_y).
\end{equation}
Together with \cref{eq:u_helicity}, this establishes the flip amplitude in \cref{eq:full_helicity}. For the trace pole alone, source conservation removes the $k_\mu k_\nu$ term after trace reversal, leaving $\mathcal S^\mu{}_{\mu}/2$. This yields \cref{eq:trace_amplitude} and shows that it has no term linear in $\ve a$.

The normalisation of circular polarisation can be checked before any loop expansion. Put $c_\psi=\cos2\psi$ and take real $F,r_{\rm c}$. To first order in $\ve a$, the intensities of \cref{eq:Vdefinition} obtained from \cref{eq:Jones} are
\begin{align}
 I_+/A^2&=\tfrac12(F^2+r_{\rm c}^2)-F^2\delta_h+r_{\rm c}F(1-\delta_h)c_\psi,\nonumber\\
 I_-/A^2&=\tfrac12(F^2+r_{\rm c}^2)+F^2\delta_h+r_{\rm c}F(1+\delta_h)c_\psi.
\end{align}
Their ratio is
\begin{equation}
 \mathcal V=\Pol\,
       \frac{F^2+r_{\rm c}Fc_\psi}{F^2+r_{\rm c}^2+2r_{\rm c}Fc_\psi}
       =\Pol(1-r_{\rm c}c_\psi)+\Ord(\alpha^2a\omega,(a\omega)^2).
\end{equation}
The numerator interference alone would give a different correction. The change in the denominator is of the same order and must be retained.

\section{Off-shell tensor basis and its on-shell reduction}\label{app:TJJ_basis}

For completeness, the thirteen-tensor basis used in the loop reduction is given here in the momentum convention of the main text. It is the basis of Refs.~\cite{Armillis2010,CorianoAnomaly2026}, with the second incoming photon denoted by $\bar p$. The kinematic invariants and the second transverse photon tensor are
\begin{align}
 c&=p\cdot\bar p,\qquad k=p+\bar p,\qquad t=k^2,\nonumber\\
 w^{\alpha\beta}
   &=p^2\bar p^2\eta^{\alpha\beta}
      +c\,p^\alpha\bar p^\beta
      -\bar p^2p^\alpha p^\beta-p^2\bar p^\alpha\bar p^\beta.
 \label{eq:TJJ_w}
\end{align}
Both $u,w$ are transverse on the photon indices and Bose symmetric. Define the symmetric stress-index tensors
\begin{align}
 A^{\mu\nu}&=t\eta^{\mu\nu}-k^\mu k^\nu,
 &B_p^{\mu\nu}&=p^2\eta^{\mu\nu}-4p^\mu p^\nu,\nonumber\\
 B_{\bar p}^{\mu\nu}&=\bar p^2\eta^{\mu\nu}-4\bar p^\mu\bar p^\nu,
 &C^{\mu\nu}&=c\eta^{\mu\nu}
                   -2(p^\mu\bar p^\nu+\bar p^\mu p^\nu).
\end{align}
The first eight structures can then be written without repeating their photon factors:
\begin{align}
 t_1&=A u,&t_2&=A w,&t_3&=B_pu,&t_4&=B_pw,\nonumber\\
 t_5&=B_{\bar p}u,&t_6&=B_{\bar p}w,&t_7&=C u,&t_8&=C w.
 \label{eq:TJJ_basis_first_eight}
\end{align}
The products in this equation carry the index order $\mu\nu\alpha\beta$. With
\begin{equation}
 X^\alpha=c\,p^\alpha-p^2\bar p^\alpha,\qquad
 Y^\beta=c\,\bar p^\beta-\bar p^2p^\beta,
\end{equation}
the remaining four non-Maxwell structures are
\begin{align}
 t_9^{\mu\nu\alpha\beta}
  &=X^\alpha\left[
       p^\beta(p^\mu\bar p^\nu+\bar p^\mu p^\nu)
               -c(\eta^{\beta\nu}p^\mu+\eta^{\beta\mu}p^\nu)\right],\nonumber\\
 t_{10}^{\mu\nu\alpha\beta}
  &=Y^\beta\left[
       \bar p^\alpha(p^\mu\bar p^\nu+\bar p^\mu p^\nu)
               -c(\eta^{\alpha\nu}\bar p^\mu+\eta^{\alpha\mu}\bar p^\nu)\right],
 \nonumber\\
 t_{11}^{\mu\nu\alpha\beta}
  &=X^\alpha\left[2\bar p^\beta\bar p^\mu\bar p^\nu
       -\bar p^2(\eta^{\beta\nu}\bar p^\mu+\eta^{\beta\mu}\bar p^\nu)\right],\nonumber\\
 t_{12}^{\mu\nu\alpha\beta}
  &=Y^\beta\left[2p^\alpha p^\mu p^\nu
       -p^2(\eta^{\alpha\nu}p^\mu+\eta^{\alpha\mu}p^\nu)\right].
 \label{eq:TJJ_basis_last_four}
\end{align}
The final tensor $t_{13}$ is the Maxwell structure in \cref{eq:maxwell}. Every displayed tensor satisfies the two vector Ward identities. Under photon exchange $t_1,t_2,t_7,t_8,t_{13}$ are invariant, while $(t_3,t_5)$, $(t_4,t_6)$, $(t_9,t_{10})$ and $(t_{11},t_{12})$ are exchanged. Together with $t_{13}$ these tensors form the off-shell decomposition \eqref{eq:TJJ_thirteen}. The stress Ward identity relates these functions to the vacuum polarisation; the individual basis tensors need not be conserved on their stress indices.

For on-shell photons, these tensors reduce to
\begin{equation}
 w^{\alpha\beta}=c\,p^\alpha\bar p^\beta,\qquad
 X^\alpha=c\,p^\alpha,\qquad Y^\beta=c\,\bar p^\beta.
\end{equation}
Each is annihilated by the transverse external states, removing the structures that contain $w$ and $t_9$ through $t_{12}$. The physical tensor space is therefore generated by $t_1,t_3,t_5,t_7,t_{13}$. Bose symmetry gives $F_5=F_3$, and the homogeneous stress identity gives $F_7=-4F_3$. Thus
\begin{equation}
 \Gamma_R\doteq F_1t_1+F_3(t_3+t_5-4t_7)+F_{13,R}t_{13}.
\end{equation}
This reduction explains why three scalar functions suffice for the on-shell scattering amplitude although the generic off-shell correlator requires thirteen. It also identifies exactly which terms have been removed by physical-state projection.

The scalar integrals required after the Dirac algebra may be defined by
\begin{align}
 A_0(m^2)&=\frac{(2\pi\mu)^{4-d}}{i\pi^2}
                   \int\frac{\dd^dl}{l^2-m^2+i0},\nonumber\\
 B_0(s;m^2)&=\frac{(2\pi\mu)^{4-d}}{i\pi^2}
       \int\frac{\dd^dl}{(l^2-m^2+i0)((l+k)^2-m^2+i0)},\nonumber\\
 C_0(t;m^2)&=\frac{1}{i\pi^2}\int\frac{\dd^4l}
       {(l^2-m^2+i0)((l+p)^2-m^2+i0)((l-\bar p)^2-m^2+i0)}.
 \label{eq:TJJ_scalar_masters}
\end{align}
Here $s=k^2$ in $B_0$, and $p^2=\bar p^2=0$ in $C_0$. In these conventions the finite two-point difference used in \cref{eq:massive_integrals} is
\begin{equation}
 D_0(t)=B_0(t;m^2)-B_0(0;m^2).
\end{equation}
The triangle integral obeys
\begin{equation}
 C_0(t;m^2)=-\int_0^1\dd x\int_0^{1-x}\dd y\,
                  \frac{1}{m^2-txy-i0}.
 \label{eq:C0_parameter}
\end{equation}
Together with \cref{eq:TJJ_on_shell_projectors}, these definitions specify the reduction from the regulated graph integrals to the scalar functions displayed in the main text.

\section{Spectral relations and threshold tails}\label{app:spectral}

The spectral functions in \cref{eq:rho3,eq:rho13} follow by continuation of the same scalar integrals used at spacelike transfer. For $s>4m^2$,
\begin{equation}
 \operatorname{Im}C_0(s+i0)=-\frac{\pi L_\beta}{s},\qquad
 \operatorname{Im}D_0(s+i0)=\pi\beta.
\end{equation}
Taking $\rho_i=\operatorname{Im}F_i/\pi$ gives the displayed densities. $F_3$ needs no subtraction, whereas $f_m$ requires the subtraction at zero transfer. The finite-mass mixing tail follows from the spectral moment $\int\rho_3(s)\dd s/s$ and the second azimuthal harmonic $e^{\pm2i\varphi_Q}$ of the flip kernel, not from a residual massless pole of the massive correlator.

The scalar form factor that remains in \cref{eq:stress_contact_flip} also has an unsubtracted representation. The same continuation gives
\begin{align}
 F_1(-Q^2,m)&=\int_{4m^2}^{\infty}
                  \frac{\rho_1(s)\,\dd s}{s+Q^2},\nonumber\\
 \rho_1(s)&=\frac{e^2m^2}{6\pi^2s^2}\beta^2 L_\beta,
 \qquad \beta=\sqrt{1-\frac{4m^2}{s}},\qquad
 L_\beta=\log\frac{1+\beta}{1-\beta}.
 \label{eq:rho1_stress}
\end{align}
The density is positive and its first two relevant moments are
\begin{equation}
 \int_{4m^2}^{\infty}\rho_1(s)\,\dd s=\frac{e^2}{18\pi^2},
 \qquad
 \int_{4m^2}^{\infty}\frac{\rho_1(s)}s\,\dd s
       =\frac{7e^2}{2160\pi^2m^2}.
 \label{eq:rho1_moments}
\end{equation}
They recover the conformal pole normalisation and the zero-transfer coefficient in \cref{eq:massive_low}. Decomposing $Q^2/(Q^2+s)=1-s/(Q^2+s)$ separates the source contact from the exterior scalar profile:
\begin{equation}
 \int\frac{\dd^2Q}{(2\pi)^2}e^{i\ve Q\cdot\ve b}
                 Q^2F_1(-Q^2,m)
 =-\frac1{2\pi}\int_{4m^2}^{\infty}
           s\rho_1(s)K_0(\sqrt{s}\,b)\,\dd s,
 \qquad b>0.
 \label{eq:stress_threshold_profile}
\end{equation}
Multiplication by $(Q_x+i\lambda Q_y)^2P$ in \cref{eq:stress_contact_flip} differentiates this profile and, for an extended source, convolves it with the projected source distribution. The threshold at $\sqrt{s}=2m$ gives an $e^{-2mb}$ tail multiplied by powers of $mb$. Compact support within radius $R$ replaces the asymptotic separation by at least $b-R$. A finite local expansion of $F_1$ gives only source contacts, while its exact spectral transform retains this exponentially small exterior remainder. This distinguishes the absence of an exterior conformal stress term from the finite, subleading massive contribution at intermediate distance.

An independent numerical check of the normal-spin amplitude uses these spectral densities to evaluate $F_1,F_3$ and the subtracted $f_m$, with a separate two-parameter integral for $F_1$. The Maxwell tensor is constructed directly from photon field strengths, and the four-index loop basis is contracted with the conserved source and trace-reversed propagator. Prepared linear-state amplitudes are then squared before taking the spin- and polarisation-angle-odd projection. This route does not use the reduced response functions or Jones formula. A scan over $Q_t/m$ from $0.05$ to $100$, four finite scattering angles and three incident linear polarisations reproduces the sign and coefficient in \cref{eq:spin_odd_stokes}, as well as the Ward and trace identities. Reducing the electric coupling tests the order of the normalisation remainder in \cref{eq:normalised_truncated_vertex}. The same contractions check the tree-invisible improvement in \cref{eq:finite_angle_improvement}.

Table~\ref{tab:massive_vertex_routes} gives a reproducible comparison at the reference point \eqref{eq:finite_mass_benchmark}. Dividing out $\alpha$ separates the coupling convention from the tensor test; multiplying the scalar form factors by $m^2$ makes every entry dimensionless. The full-tensor route extracts the two responses from the mass-density and spin-current contractions, using the same spectral scalar inputs. Only $F_1$ has the additional two-parameter-integral comparison.

\begin{table}[t]
\centering
\small
\setlength{\tabcolsep}{4pt}
\begin{tabular}{lrrrrc}
\hline
Route & $m^2F_1/\alpha$ & $m^2F_3/\alpha$ & $r_{\rm M}/\alpha$ & $r_{\rm J}/\alpha$ & Residual\\
\hline
Closed scalar & $9.6335\times10^{-4}$ & $9.2440\times10^{-5}$ & $0.022331$ & $0.023941$ & reference\\
Spectral scalar & $9.6335\times10^{-4}$ & $9.2440\times10^{-5}$ & $0.022331$ & $0.023941$ & $<10^{-14}$\\
Full tensor & --- & --- & $0.022331$ & $0.023941$ & $<10^{-14}$\\
$F_1$ parameter integral & $9.6335\times10^{-4}$ & --- & --- & --- & $<10^{-14}$\\
\hline
\end{tabular}
\caption{Massive-vertex comparison at $Q_t/m=\omega/m=6.57$, $\theta=60^\circ$ and $\psi=\pi/4$. The last column is the largest relative residual among the quantities independently compared in that row, evaluated before rounding against the closed-scalar reference. Dashes denote quantities not independently evaluated in that route. These are implementation residuals, not physical uncertainties.}
\label{tab:massive_vertex_routes}
\end{table}

The benchmark residuals are smaller than those of the full scan, whose largest coherent-response relative residual is about $3\times10^{-12}$. A separate variation of the local curvature--photon action \eqref{eq:DH_action}, sewn to the same trace-reversed source, tests the low-transfer limit of both responses. For $Q_t/m=10^{-2}$ at $30^\circ$ and $60^\circ$, the full and local results satisfy
\begin{equation}
 \max_{i={\rm M,J}}\left|\frac{r_i^{\rm full}}{r_i^{\rm local}}-1\right|
 <8\times10^{-6}.
 \label{eq:local_response_check}
\end{equation}
Varying $Q_t/m$ confirms the expected relative truncation order $Q_t^2/m^2\ll1$. Relative tests are restricted away from zeros of the leading local response.

These checks use the known one-loop correlator in independent representations and implementations. They do not constitute a new evaluation of the renormalised loop graphs, a derivation of the source convention, or a determination of higher loops, multiple exchanges or the horizon state. A direct numerical evaluation of the renormalised loop graphs would provide a further independent test of the vertex itself. The parameter and spectral relations, the local-action limit and the coherent-intensity test support the retained coefficient; the classical checks in \cref{sec:bhpt} test different limits.

\section{Classical wave and ray methods}\label{app:classical}

Analytic low-frequency Teukolsky solutions can be constructed from hypergeometric and Coulomb series \cite{Mano1996}. The wave comparison uses direct radial integration. Near $r_+$ the ingoing solution is specified by a Frobenius series with exponent $1-i[(r_+^2+a^2)\omega-a]/(r_+-r_-)$. At infinity the two bases have leading powers $e^{-i\omega r}r^{-1-2i\omega}$ and $e^{i\omega r}r^{1+2i\omega}$, including their inverse-radius series. Each basis is integrated to a common matching radius; the horizon solution fixes the ratio of reflected to incident amplitudes.

The horizon series is local in $(r-r_+)/GM\ll1$. At large radius the controlling parameter for a multipole is $\ell(\ell+1)/(\omega r)$, rather than only $1/(\omega r)$. These are boundary-data expansions; the radial equation is then integrated without a weak-field expansion between the boundaries and the matching point.

The cutoff $L_{\max}$ denotes the largest spheroidal multipole for which a radial scattering coefficient is computed. The angular basis is padded by ten modes. Three series reductions treat the long-range angular tail, after which an additional five-mode guard band is discarded, leaving spherical coefficients through $L_{\max}-8$. Thus increasing the cutoff changes both the computed scattering data and the safe angular summation range. The spin-odd checks compare cutoffs 24 and 32. The spin-even checks use 36 and compare it with 40 and 44. At the smallest spin-even frequency, $GM\omega=0.005$, the latter runs also vary the radial relative tolerance between $10^{-12}$ and $4\times10^{-13}$, the boundary-series order between 24 and 26, and the large-radius and horizon starting data. This tests the subtraction itself, not just the accuracy of the separate cross sections. The small $30^\circ$ coefficient is not stable enough to support a precision intercept; the larger-angle source discrimination is much less sensitive.

The fit conventions are defined in \cref{sec:bhpt}. The frequency variable is $GM\omega$ at fixed $a/(GM)$ and angle; the ray variable is $GM/b$ at fixed spin length. Finite-frequency tail terms need not be polynomial in the first variable.

The geodesic integral is regularised with $u=r_0/r=1-x^2$. Its radial polynomial becomes $(1-u)(1+u-c_3u^2)$, where $c_3=2(b-a)^2/r_0^3$, and the square-root endpoint is removed analytically before quadrature. This endpoint change is exact and introduces no additional expansion.

\section{Frame changes and packet observables}\label{app:frames}

Invariance here means equality of matrix elements between the same prepared and detected photon packets when momentum coordinates and transverse bases are changed together. Individual symbol entries need not be equal. The subleading symbol in \cref{eq:exact_Weyl} is specified in a common bisector frame at zero mean transverse momentum; its physical meaning follows from constructing the full scattering operator in that representation.

The transverse unit-flux normalisation can be seen directly on the photon energy shell. With the longitudinal component measured along the bisector $\hat n$, the invariant measure reduces to $\dd^2p_\perp/(2k_\parallel)$ at fixed energy. Rescaling the incoming and outgoing states to a common transverse measure supplies the geometric mean $\sqrt{k_{\parallel,\rm in}k_{\parallel,\rm out}}$ in \cref{eq:subleading_flux}. In the symmetric frame it is $\omega c_Q$. Consequently the first monopole correction is $-1/(8\omega^2)$ inside \cref{eq:subleading_Weyl}; using the leading flux unchanged would give a different coefficient and a different radiative exterior term. This fixes the scattering-operator convention employed for the subleading results.

For a reference axis $\hat n$, write $k_n=\ve p\cdot\hat n>0$. Changing it to $\hat n\prime$ has Jacobian
\begin{equation}
 \mathcal J(\ve p)=\left|\frac{\partial\ve p'_{\perp}}{\partial\ve p_\perp}\right|
          =\frac{k_{n'}}{k_n}.
 \label{eq:frame_Jacobian}
\end{equation}
Let $U(\ve p)$ be the unitary transformation between the two physical transverse polarisation bases, including their helicity phases. Flat-measure wavefunctions transform as
\begin{equation}
 \Psi'(\ve p'_\perp)=\mathcal J(\ve p)^{-1/2}U(\ve p)\Psi(\ve p_\perp).
 \label{eq:frame_states}
\end{equation}
The full one-exchange transverse kernel therefore obeys
\begin{equation}
 K'(p'_o,p'_i)
 =\mathcal J_o^{-1/2}U_o K(p_o,p_i)U_i^\dagger \mathcal J_i^{-1/2}.
 \label{eq:frame_kernel_covariance}
\end{equation}
The Jacobian factors follow equivalently from the longitudinal flux denominator in \cref{eq:subleading_flux}. This identity preserves matrix elements and is the appropriate covariance statement at subleading order.

The physical comparison can now be stated operationally: with transverse measure understood, construct $\widehat\chi$ from $K(p_o,p_i)$ and propagate
\begin{equation}
 \Psi_{\rm out}=(1+i\widehat\chi)\Psi_{\rm in}+\text{higher gravitational orders},
 \qquad
 \delta\langle O\rangle=i\langle[O,\widehat\chi]\rangle
 \label{eq:packet_observable}
\end{equation}
for a Hermitian detector observable $O$, retaining the first term in the gravitational coupling at fixed $M,\omega,\ve a$ and packet geometry. The omitted generator corrections are ordered by $GM/b$; the displayed state expansion is additionally a first-order response in $\widehat\chi$. The preparation, analyser and $O$ transform with \cref{eq:frame_states}, making \cref{eq:packet_observable} invariant. Position observables acquire the polarisation connection when $U$ is momentum dependent, as in covariant spin-optical propagation \cite{Oancea2020,Frolov2011}.

Expand in $\epsilon_Q=Q/\omega\ll1$ at fixed $Q,m,\ve a$, using the common bisector axes in \cref{eq:bisector_axes}. The spin projection is related to the incident-axis one by \cref{eq:spin_frame_rotation}; replacing it by $a_{\rm in}$ alone discards the wavelength corrections displayed there. There is also a flux change. With the incident axis as reference, $k_{n_i,i}=\omega$ and $k_{n_i,o}=\omega\cos\theta$, so for $\theta<\pi/2$
\begin{equation}
 K_i=\frac{c_Q}{\sqrt{\cos\theta}}\,U_oK_nU_i^\dagger,
 \qquad \cos\theta=1-\frac{Q^2}{2\omega^2}.
 \label{eq:frame_pair_flux}
\end{equation}
For example the spin-independent Maxwell coefficient $c_Q/Q^2$ in $K_n$ becomes $c_Q^2/(Q^2\sqrt{\cos\theta})$ before changing the transfer coordinate. The former contains $-1/(8\omega^2)$, whereas the latter has no term of that order. Individual Fourier coefficients therefore do change representation. In the incident frame the transverse transfer is $Q_i=Qc_Q$ and the mean transverse photon momentum is $-\ve Q_i/2$, not zero. Both facts, together with the endpoint matrices in \cref{eq:frame_kernel_covariance}, are needed when comparing Weyl symbols. A fixed rotation is made for a chosen packet; applying a different bisector rotation independently to every Fourier component is not a single coordinate transformation of that packet.

The scalar and mixing entries of \cref{eq:subleading_phases} consequently depend on the representation at relative order $(\omega b)^{-2}$. The leading spin-linear helicity coefficient is more stable. To see the distinction, use transverse bases obtained by smooth geometric transport from the same fixed Cartesian axes. In this common-axis convention their endpoint helicity-phase difference is $\Delta\beta=\Ord(\epsilon_Q^2)$. The relevant factors obey
\begin{equation}
 \frac{c_Q}{\sqrt{\cos\theta}}=1+\frac{\epsilon_Q^2}{8}+\Ord(\epsilon_Q^4),\qquad
 Q_i=Q[1-\epsilon_Q^2/8+\Ord(\epsilon_Q^4)].
 \label{eq:leading_helicity_frame_counting}
\end{equation}
The leading helicity kernel is
\begin{equation}
 K_{\rm hel}^{\rm lead}=-\frac{\kappa^2Ma_{\rm in}f_m}{8}\sigma_3.
\end{equation}
 Flux and coordinate factors multiply it only at relative $\epsilon_Q^2$, and the spin-axis correction is of relative order $\epsilon_Q$. Nor can the endpoint phases turn the spin-current scalar kernel, proportional to $i\kappa^2M\omega\xi f_m/(4Q^2)$, into an additional helicity term at this order: multiplying by $\Delta\beta=\Ord(Q^2/\omega^2)$ gives a coefficient of order $\kappa^2MaQf_m/\omega$. Thus the leading $a_{\rm in}f_m\sigma_3$ coefficient, and its exterior transform \eqref{eq:leading_helicity_coefficient}, survive these transformations. Smoothness alone would not exclude a freely chosen helicity phase linear in transverse momentum; the common transported axes are part of this statement. More general phase gauges redistribute symbol and connection terms while preserving packet matrix elements through \cref{eq:frame_kernel_covariance}.

For a packet sufficiently narrow in phase space that the leading symbol can be evaluated at its central ray, an internal polarisation vector $c$ obeys
\begin{equation}
 \delta\langle\sigma_A\rangle
       =ic^\dagger[\sigma_A,\chi]c,
 \qquad A=1,2,3.
 \label{eq:packet_stokes}
\end{equation}
A term $h\sigma_3$ leaves circular intensity unchanged and rotates the linear-polarisation angle by $-h$ in the stated circular basis. This is how the subleading helicity entry contributes for a specified preparation and matching endpoint axes. It is not the finite-angle circular asymmetry of \cref{eq:massive_stokes}. Spatial separation and diffraction require the full momentum dependence in \cref{eq:packet_observable}, rather than only its zero-mean symbol.

\clearpage
\begingroup
\small
\interlinepenalty=10000
\setlength{\bibsep}{3pt}
\bibliographystyle{kerrunsrtnat}
\bibliography{references}
\endgroup
\end{document}